\documentclass[11pt,a4paper]{article}
\usepackage[margin=23mm]{geometry}
\usepackage{amsmath,amssymb,graphicx,float,booktabs,tabularx,caption}
\usepackage{cite}
\usepackage[hidelinks,unicode]{hyperref}
\hypersetup{pdftitle={Model-Independent Approaches to Gamma-Ray Burst Cosmology: Progress and Prospects},pdfauthor={Wen-Tao Jiang, Xiu-Juan Li, Yan-Kun Qu, Yu-Peng Yang and Shuang-Xi Yi}}
\newcolumntype{L}{>{\raggedright\arraybackslash}X}
\title{\bfseries Model-Independent Approaches to Gamma-Ray Burst Cosmology: Progress and Prospects}
\author{\normalsize {Wen-Tao Jiang} $^{1}$, {Xiu-Juan Li} $^{2}$, {Yan-Kun Qu} $^{1,*}$, Yu-Peng Yang $^{1}$, {Shuang-Xi Yi} $^{1}$\\[5pt]
\small $^{1}$School of Physics and Physical Engineering, Qufu Normal University,\\
\small Qufu 273165, China\\
\small $^{2}$School of Cyber Science and Engineering, Qufu Normal University,\\
\small Qufu 273165, China\\[4pt]
\footnotesize jwt2026@qfnu.edu.cn (W.-T.J.), lxj@qfnu.edu.cn (X.-J.L.),\\
\footnotesize ypyang@qfnu.edu.cn (Y.-P.Y.), yisx2015@qfnu.edu.cn (S.-X.Y.)\\[3pt]
\small $^{*}$Correspondence: \href{mailto:quyk@qfnu.edu.cn}{quyk@qfnu.edu.cn}}
\date{}
\begin{document}
\maketitle
\begin{abstract}
{Gamma-ray
 bursts (GRBs) probe the early universe, with a photometric redshift estimate of \(z\simeq9.4\) for GRB~090429B and a spectroscopic measurement of \(z\simeq8.2\) for GRB~090423.} However, GRBs are not natural standard candles, and the calibration of their luminosity correlations has long faced fundamental difficulties due to the ``circularity problem''---that is, the calculation of the relevant energy variables itself depends on cosmological model assumptions. {The review compares three calibration routes: simultaneous fitting, low-redshift calibration with Type Ia supernovae, and calibration with observational \(H(z)\) data from cosmic chronometers. It also examines machine learning as a reconstruction tool across these routes. We trace representative cosmological constraints to their burst samples, calibration data, and cosmological assumptions. Published analyses show how GRBs extend the redshift coverage of the Hubble diagram and provide consistency tests with supernovae, baryon acoustic oscillations, and measurements of the expansion rate. In the A118 and X-ray Platinum examples, adding GRBs did not reduce the reported uncertainty in the matter density parameter. Examples based on the Amati and Dainotti relations illustrate how sample selection, intrinsic scatter, and the geometry used in distance calibration shape these tests.}
\end{abstract}

\section{Introduction}
\subsection{Properties and Cosmological Significance of GRBs}
{Gamma-ray bursts (GRBs) are among the most energetic electromagnetic transients in the universe. For example, GRB 080916C had an isotropic-equivalent gamma-ray energy of approximately $8.8\times10^{54}$ erg~\cite{ref0}. Their high luminosities make GRBs observable at cosmological distances, where their afterglows can be used to study the environments of early stellar explosions. This section briefly reviews the history of GRB discovery and discusses their classification, physical origins, and unique value as cosmological probes.}
\subsubsection{Discovery and Classification of GRBs}
{The discovery of gamma-ray bursts was an unexpected outcome of the Vela satellite program~\cite{ref3}. Originally designed to monitor compliance with the nuclear test ban treaty, the Vela satellites recorded the first known GRB in 1967~\cite{ref2}. In their 1973 discovery report, Klebesadel et al. analyzed 16 bursts observed between July 1969 and July 1972. Four spacecraft operated simultaneously at a geocentric orbital radius of approximately 120,000 km. Differences in the arrival times at the satellites constrained the directions of the bursts and provided evidence for their cosmic origin~\cite{ref94}. The distance scale of these sources remained an open question.}\par
{For nearly three decades, the debate centered on whether GRBs originated in the Milky Way or at cosmological distances~\cite{ref3,ref2}. In 1997 the BeppoSAX Wide Field Cameras localized GRB~970228, enabling ground-based searches for an optical counterpart. Follow-up observations with BeppoSAX revealed a fading X-ray afterglow~\cite{ref95}. Using ground-based telescopes, van Paradijs et al. identified a fading optical transient in the X-ray error box~\cite{refn150}. Spectroscopy of a second event, GRB~970508, revealed an absorption system at $z=0.835$, setting a lower limit on the source redshift~\cite{ref96}. These observations established the importance of rapid localization and follow-up spectroscopy for measuring GRB distances. The Compton Gamma Ray Observatory and subsequent missions, including HETE-2, Swift and Fermi, have extended the observational basis for studies of GRB populations~\cite{ref3}.}\par
\begin{figure}[htbp]

    \includegraphics[width=0.90\linewidth,height=0.67\textheight,keepaspectratio]{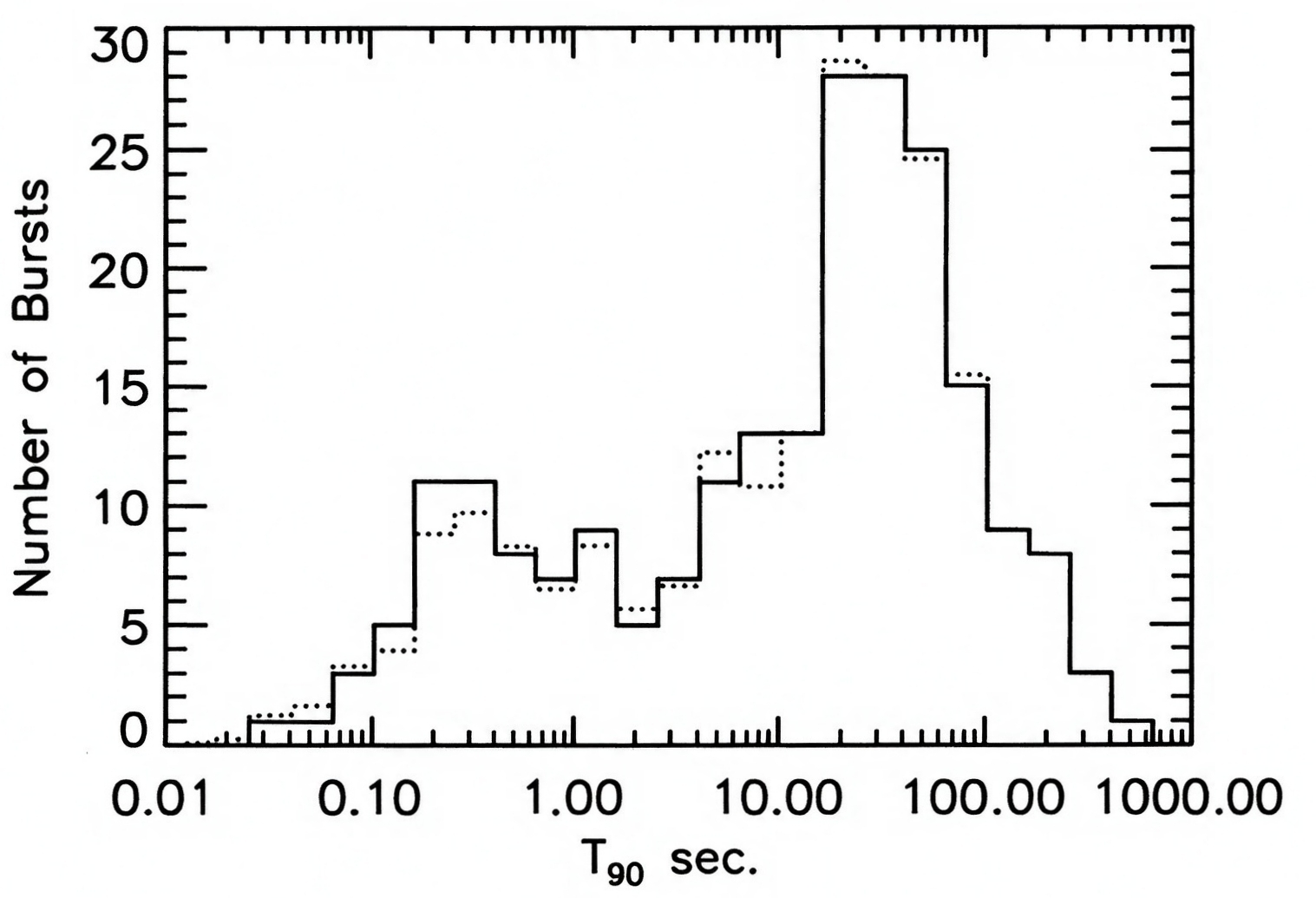}
    \caption{{Distribution
 of GRB durations $T_{90}$ detected by BATSE, showing bimodality with a conventional empirical division near $T_{90}=2$ s~\cite{ref4}. {The solid histogram shows the observed counts per duration bin. The dotted histogram incorporates the uncertainties in the measured durations.}}}
    \label{fig:batse_duration}
\end{figure}

Based on $T_{90}$, {the interval over which the cumulative background-subtracted counts rise from} 5\% to 95\% of the total, GRBs are conventionally classified as long ($T_{90}>2$~s) or short ($T_{90}<2$~s). Using the first Burst and Transient Source Experiment (BATSE) catalog, {Kouveliotou et al. (1993)}~\cite{ref4}
 identified two modes in the duration distribution (Figure~\ref{fig:batse_duration}). Short bursts typically have harder spectra than long bursts.\par
\subsubsection{The Connection Between Long Bursts and the Collapse of Massive Stars}
{The association of some long GRBs with broad-lined Type Ic supernovae provides direct evidence for a connection with massive-star core collapse, as reviewed by Woosley and Bloom~\cite{ref5}. Two important examples are the spatial and temporal association of GRB~980425 with SN~1998bw~\cite{ref99} and the spectroscopic identification of SN~2003dh in the afterglow of GRB~030329~\cite{ref100}.}\par
{In the collapsar model, the rapidly rotating core of a massive star collapses to a black hole surrounded by an accretion disk. The release of energy through a relativistic jet can then power a long GRB~\cite{ref97,ref98}. A key requirement is that the progenitor retain sufficient angular momentum to form the disk. Lower metallicity can help satisfy this condition by reducing mass and angular momentum loss through stellar winds. The outcome depends on the star's rotational and mass-loss history as well as its initial mass.}\par
{The detectability of an accompanying supernova depends on its intrinsic luminosity, host-galaxy extinction, redshift and the depth and timing of follow-up observations. A bright afterglow can also make a faint supernova difficult to isolate. The connection between a subset of long GRBs and stripped-envelope supernovae~\cite{ref5} makes long bursts potential tracers of star formation. Inferring a star formation rate from the burst rate requires assumptions about how the production efficiency of observable GRBs varies with redshift~\cite{ref63}.}
\subsubsection{GRBs as New Probes of Cosmology}
{High-redshift GRBs provide bright, transient background sources for studying the early Universe. GRB090429B has a photometric redshift estimate of \(z\simeq9.4\)~\cite{ref7}, and independent spectra of GRB 090423 yielded \(z\simeq8.1\) and \(z\simeq8.2\)~\cite{ref101,ref102}. JWST/NIRSpec spectroscopy has confirmed galaxies at still higher redshifts, including MoM-z14 at \mbox{\(z_{\mathrm{spec}}=14.44\)~\cite{refNaidu2026MoMz14}}. GRB afterglow spectroscopy complements galaxy surveys by probing gas in the host and along the line of sight to the burst~\cite{ref12}.}\par
{For studies of cosmic expansion, calibrated GRB luminosity relations can extend the Hubble diagram to redshifts sparsely sampled by Type Ia supernovae~\cite{ref6,refn110}. The redshift coverage of a GRB Hubble diagram depends on which bursts have measured redshifts and sufficient data to apply the adopted luminosity relation.}\par
{The Sino-French Space-based multi-band astronomical Variable Objects Monitor (SVOM) was designed to detect GRBs and coordinate rapid follow-up~\cite{ref8}. Its ECLAIRs imaging camera and Gamma-Ray Monitor (GRM) cover the prompt emission, while the Microchannel X-ray Telescope (MXT) and Visible Telescope (VT) observe afterglows~\cite{ref78}. Simulations show how the low-energy threshold of ECLAIRs (4--150 keV) affects sensitivity to high-redshift bursts as their spectra shift toward lower observed energies~\cite{ref9}. Rapid repointing and ground-based alerts facilitate spectroscopic redshift measurements~\cite{ref78}. During its first year in orbit, from 22 June 2024 to 22 June 2025, SVOM observed 132 GRBs. GRM detected 111 and ECLAIRs detected and localized 47, with some events observed by both instruments~\cite{SVOMyearOne}.}\par
{THESEUS was studied as a candidate for ESA's M7 opportunity. ESA selected Plasma Observatory for M7 in November 2026~\cite{ESAMseven}. The proposed observing capabilities of THESEUS are discussed in Section \ref{section 7.2}.}\par
{SVOM detections and localizations provide targets for follow-up spectroscopy. Bursts with measured redshifts and the observables needed for calibration can extend the GRB Hubble diagram beyond the range densely sampled by SNe Ia.}\par
\subsection{Unique Advantages of GRBs as Cosmological Probes}\label{section 1.2}
{Calibrated GRBs complement Type Ia supernovae by extending the Hubble diagram to higher redshifts~\cite{refn110}. Their afterglows also provide bright background continua for absorption spectroscopy of the host galaxy and the intervening medium~\cite{ref12}.}\par
{At a fixed time after the trigger in the observer frame, higher-redshift bursts are seen at earlier times in their rest frame. For a fading afterglow, this time-dilation effect can partly offset cosmological dimming. Follow-up detectability also depends on the observing band, the afterglow spectrum, and the sensitivity of the instrument~\cite{ref11}.}\par
{Ordinary dust extinction has little effect on prompt gamma-ray detection, allowing GRB searches to identify dusty hosts that optical surveys may miss~\cite{refPerley2013}. Host-galaxy extinction can dim the optical afterglow and reduce the probability of a spectroscopic redshift, while high redshift also contributes to optical faintness in some bursts~\cite{refGreiner2011}.}\par
{GRB afterglows provide a smooth, approximately power-law continuum against which absorption by the host interstellar medium (ISM) and the intergalactic medium (IGM) can be measured. Compared with quasar spectra, afterglow spectra are less affected by strong intrinsic Ly$\alpha$ emission and quasar-like proximity effects~\cite{ref11}. Absorption lines of carbon, oxygen, silicon and iron in low ionization states can be used to investigate chemical enrichment in the host. For GRB~130606A at $z=5.913$, Hartoog et al. derived the chemical abundances of the absorbing gas from metal lines~\cite{refHartoog2015}. The Ly$\alpha$ damping wing in the same sightline provides a separate probe of intergalactic neutral hydrogen~\cite{ref12}.}\par
{During reionization, neutral hydrogen outside the host can contribute absorption redward of Ly$\alpha$. The resulting damping wing depends on the distribution of neutral material along the line of sight. Its interpretation requires a joint treatment of the afterglow continuum, the host hydrogen column density and intergalactic absorption. For GRB~130606A, fits under different assumptions about the continuum and the host provide model-dependent upper limits on the neutral fraction along this sightline~\cite{ref12}. The afterglow of GRB~050904, with a spectroscopic redshift of $z=6.295$~\cite{refKawai2006}, illustrates the reach of such observations. A sample of independent sightlines can probe spatial variations in the ionization state of the high-redshift IGM.}\par
{In summary, calibrated GRBs extend the redshift range of the Hubble diagram beyond the redshift range densely sampled by SNe Ia. Their prompt gamma rays are largely insensitive to ordinary dust extinction, while the afterglow power-law continuum facilitates absorption spectroscopy and Ly$\alpha$ damping-wing measurements.} {These properties motivate studies of the expansion history~\cite{ref14}, star formation subject to the assumed GRB production efficiency~\cite{ref63}, and the ionization state of the early universe~\cite{ref12}.}\par
\subsection{Structure and Scope of This Review}
The advantages described in the previous section indicate that GRBs possess the physical qualifications to serve as probes of the high-redshift universe. However, there remains a methodological challenge between having observational advantages and being able to provide cosmological constraints. {GRBs span a wide intrinsic luminosity range and require empirical calibration for use as distance indicators~\cite{ref10}.} To “standardize” GRBs as cosmological tools, researchers have established various empirical correlations based on statistical analysis methods, linking observable GRB parameters to their intrinsic luminosity or energy~\cite{ref10}. {In many calibrations, energies or luminosities depend on the assumed distance scale. Using such calibrated GRBs to constrain the same cosmology can introduce circularity~\cite{ref10}. Graziani showed how a likelihood formulated in terms of observables can avoid this dependence on a prior calibration~\cite{ref39}.}

The central focus of this review is how to calibrate GRB correlations and extract cosmological information while reducing dependence on a fixed fiducial cosmological parameter set. Centered on this theme, this paper will present a systematic discussion from the following perspectives.\par
First, Section \ref{section 2} will systematically review the major luminosity correlations for GRBs. From the classic Amati relation ($E_\mathrm{iso}$--$E_\mathrm{p,i}$) and Yonetoku relation ($L_\mathrm{iso}$--$E_\mathrm{p,i}$) to the Ghirlanda relation, and on to the Dainotti relation based on the afterglow phase (including both 2D and 3D forms), this section will introduce the definitions, applicability, and physical interpretations of these correlations one by one. In particular, we will focus on the differences in the behavior of various correlations within a model-independent framework, as well as controversial issues such as the redshift evolution of correlations and selection effects.\par
{Section \ref{section 3} examines three approaches to the circularity problem. Simultaneous fitting treats the correlation and cosmological parameters in one likelihood. Low-redshift calibration with Type Ia supernovae uses interpolation or Gaussian processes to estimate distances at GRB redshifts within the supernova sample. Calibration with observational Hubble data (OHD) uses measurements from cosmic chronometers (CCH) to reconstruct $H(z)$ and convert the expansion history into distances under specified geometric assumptions. We then discuss how machine learning can be used within these approaches. For example, nearest-neighbor methods, random forests and neural networks can reconstruct calibration observables from supernova data~\cite{ref15,ref87} or expansion-rate measurements~\cite{ref88}. We compare the data requirements and uncertainty propagation of these approaches.}\par
Section \ref{section 4} presents specific application results of model-independent methods in constraining cosmological parameters. These applications cover multiple levels: constraints on the matter density parameter $\Omega_{m,0}$ and the Hubble constant $H_0$ {within the $\Lambda$CDM framework, including the Pantheon+-calibrated GRBs jointly fitted with $H(z)$ data~\cite{ref14}}; constraints on the dark energy equation of state parameters $w$ and $w_a$ within the $w$CDM and CPL model frameworks; and independent tests of the curvature of the universe. We will also introduce information criteria such as the AIC and BIC to evaluate the relative performance of different cosmological models in light of GRB data.\par
Section \ref{section 5} examines the GRB rate and its connection to star formation, emphasizing how population evolution and selection effects affect the transfer of low-redshift calibrations to high redshift. Section \ref{section 6} conducts a systematic cross-comparison of different calibration methods, GRB samples, and types of correlations. {Section \ref{section 7} reviews current challenges and discusses ongoing observations with SVOM and JWST, together with opportunities for joint gravitational-wave and GRB observations.}\par
This review adopts a “model-independent” methodological perspective and unfolds across three levels: (1) the physical reliability and redshift stability of the correlations themselves; (2) the statistical efficiency of different calibration methods and sources of systematic errors; and (3) the unique positioning and future path of GRB cosmology in the current multi-messenger and multi-wavelength era. From correlations to calibration, from parameter constraints to model comparisons, and from current achievements to future prospects, this paper aims to provide a well-structured, focused, and comprehensive overview of this rapidly evolving field.
\subsection{The Multiple Meanings and Methodological Aspects of “Model-Independent”}
Before systematically presenting model-independent methods in GRB cosmology, it is necessary to first clarify a core yet often ambiguous concept—“model-independence.” This term appears with extreme frequency in the GRB cosmology literature, but its scope varies significantly among different authors and in different contexts. Without a layered analysis of its multiple meanings, readers may easily confuse concepts with vastly different properties—such as “not presupposing a cosmological model” and “not presupposing the form of the correlation function”—which could in turn impair their understanding of the methodological logic of the entire paper. This section categorizes “model-independence” into four distinct aspects and clarifies the scope of focus for this review.\par
First aspect: Independence from Cosmological Parameters—This is the most straightforward, intuitive understanding of “model-independence,” meaning that no specific values for cosmological parameters such as $\Omega_{m,0}$, $w$, or $H_0$ are assumed when calibrating GRB correlations. For example, while the simultaneous fitting method fits cosmological parameters alongside correlation parameters, it still requires assuming the FLRW metric and the form of a specific dark energy model (such as $\Lambda$CDM or $w$CDM). Therefore, it achieves independence only at the “parameter value” level, not at the “model form” level. This aspect serves as the common baseline for all model-independent methods, but it is merely the starting point.\par
Second aspect: Independence from the form of the dark energy model—that is, making no assumption that the equation of state for dark energy follows a specific form such as $\Lambda$CDM ($w=-1$), $w$CDM, or CPL. Representative methods include: a redshift Taylor expansion of the luminosity distance $d_L$(z) (with deceleration parameter $q_0$, jerk parameter $j_0$, etc., as free parameters), or the direct reconstruction of the function $d_L$(z) from the data using Gaussian processes (GP). These methods reconstruct the expansion history without imposing a specified dark-energy equation of state. The trade-off is that if there are too many non-parametric degrees of freedom, the constraining power will be significantly weaker than that of parametric methods.\par
Third aspect: Cosmological Framework-Independent—refers to methods that do not presuppose the FLRW metric or the validity of general relativity on cosmological scales. Currently, the vast majority of “model-independent” methods in the literature still implicitly assume the FLRW framework, remaining open only regarding the specific form of Einstein’s field equations. Strictly speaking, cosmologically framework-independent methods are extremely rare; they typically require parallel parametric comparisons of gravitational theories (such as f(R) or DGP), which falls outside the scope of the vast majority of GRB cosmological studies.\par
Fourth aspect: Form-Independent Correlation—refers to making no assumptions about the specific functional form of the GRB luminosity correlation (e.g., whether the relationship between $E_\mathrm{iso}$ and $E_\mathrm{p,i}$ in the Amati relation is strictly linear). Traditional methods typically assume a linear form of $\log E_\mathrm{p,i}=a+b\log E_\mathrm{iso}$, whereas Machine Learning methods (such as artificial neural networks and random forests) allow for the automatic discovery of flexible functional relationships from the data, without the need to specify power-law or linear relationships a priori. The cost of it is a significant reduction in interpretability.\par
It should be explicitly noted that the “model-independence” discussed in this review primarily concerns the first aspect (independence of cosmological parameters) and the second aspect (independence of dark energy model forms), and partially extends to the fourth aspect (when discussing Machine Learning methods) in the context of correlation calibration. The third aspect (independence of cosmological frameworks) is not addressed in this paper unless otherwise specified.\par
{Throughout this review, model independence is specified for each step of the analysis. An empirical reconstruction of \(H(z)\) can be obtained without selecting a dark-energy parameterization. Converting that reconstruction into luminosity distances requires a geometric prescription. Within FLRW geometry, this includes specifying how spatial curvature enters the distance calculation.}\par

\section{GRB Luminosity Correlations: From Standard Candles to Model-Independent Calibration}\label{section 2}
\subsection{Major Luminosity Correlations of GRBs}
{GRBs span a wide range of isotropic-equivalent energies~\cite{ref19,refAmati2006}.} However, numerous observations indicate that certain observable parameters of GRBs (such as spectral peak energy and light curve timescales) exhibit empirical correlations with their intrinsic luminosity or energy. These correlations make it possible to “standardize” GRBs as cosmological probes~\cite{ref17}. {Since the early 21st century, various GRB correlations have been studied, including the lag--luminosity correlation in the Swift/BAT sample~\cite{ref130}.} This section will introduce the most representative of these in turn.
\subsubsection{The Amati Relationship: The Most Widely Used Correlation}
\begin{figure}[htbp]
    \centering
    \includegraphics[width=0.90\linewidth,height=0.67\textheight,keepaspectratio]{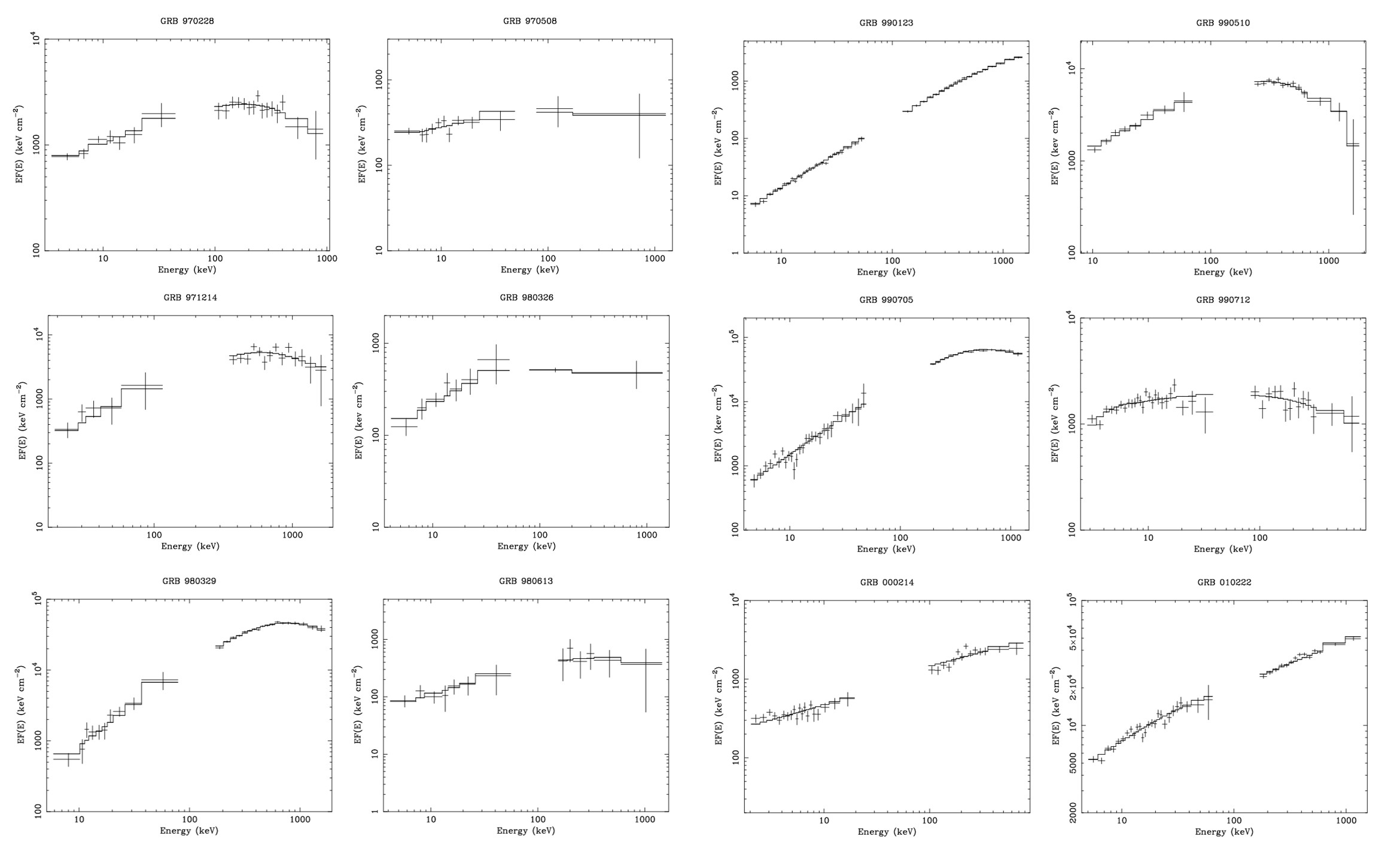}
    \caption{{Time-integrated
 \(E F(E)\) spectra of GRBs in the BeppoSAX sample of Amati et al.\ (Figure~1
 in Ref.~\cite{ref19}). The lower-energy data are from the Wide Field Cameras (WFC), and the higher-energy data are from the Gamma-Ray Burst Monitor (GRBM). {Horizontal bars span the energy bins, and vertical bars indicate the spectral uncertainties.} Solid curves show the best-fitting Band functions.}}
    \label{fig:amati_bepposax}
\end{figure}

{Using time-integrated spectra from a 12-event BeppoSAX sample and the nine events with reliable redshifts for the correlation, Amati et al.\ (2002) identified a correlation between the rest-frame spectral peak energy \(E_{\mathrm{p,i}}\) and the isotropic-equivalent radiated energy \(E_{\mathrm{iso}}\). They computed \(E_{\mathrm{iso}}\) from the measured fluences using luminosity distances in a spatially flat \(\Lambda\)CDM cosmology with \(H_0=65\,\mathrm{km\,s^{-1}\,Mpc^{-1}}\), \(\Omega_{m,0}=0.30\), and \(\Omega_\Lambda=0.70\)~\cite{ref19}. Their power-law fit gives} 
\begin{equation}
    E_\mathrm{p,i}\propto E^{0.52\pm0.06}_{\mathrm{iso}}.
\end{equation}
{The Amati
 relation was identified using BeppoSAX data and extended to X-ray-rich GRBs and X-ray flashes (XRFs), with further evidence from HETE-2 observations~\cite{ref18,refAmati2006}.} {Amati (2006) reanalyzed an updated sample of 41 long GRBs and XRFs with redshift and spectral peak-energy estimates~\cite{refAmati2006}.} {The correlation provides empirical information for testing emission and jet models, and has been used to investigate cosmological parameters~\cite{refAmati2006,ref103}.} {Figure~\ref{fig:amati_bepposax} shows the time-integrated BeppoSAX spectra used by Amati et al.\ to estimate the spectral peak energies entering the correlation~\cite{ref19}.}\par
{The cosmological use of the Amati relation depends on how the sample was selected. Collazzi et al. examined how detector thresholds can shape the observed correlation~\cite{ref151}. Huang et al. found compatible low- and high-redshift coefficients after matching the energy distributions of their samples~\cite{ref33}. In simulations for a different sample, Singh et al. found that the observed differences might have an intrinsic component~\cite{ref37}. These results motivate the comparisons of selection and redshift evolution in Section \ref{section 2.3}.}
\subsubsection{The Yonetoku Relation}
{Yonetoku et al.\ (2004) found a correlation between the rest-frame spectral peak energy \(E_{\mathrm{p,i}}\) and the isotropic-equivalent peak luminosity \(L_{\mathrm{iso}}\). They calculated the peak luminosities using a spatially flat \(\Lambda\)CDM cosmology with \(H_0=72\,\mathrm{km\,s^{-1}\,Mpc^{-1}}\), \(\Omega_{m,0}=0.32\), and \(\Omega_\Lambda=0.68\)~\cite{ref16}.
The relation is approximately}: 
\begin{equation}
    L_\mathrm{iso}\propto E_{\mathrm{p,i}}^2.
\end{equation}
{{The} Yonetoku relation connects the spectral peak energy to isotropic-equivalent peak luminosity, whereas the Amati relation connects it to isotropic-equivalent radiated energy~\cite{ref16,ref19}.} {Yonetoku et al. reported a tight relationship for the sample considered in their analysis~\cite{ref16}.}\par
{Photospheric emission and viewing-angle effects have been investigated as a possible physical origin of the Yonetoku relation~\cite{ref27}.} {Joint Fermi/GBM and LAT spectral studies have also examined phenomenological prompt-emission correlations~\cite{ref20}. Time-resolved tests and population-level correlations involve distinct samples and fitting choices.} {Selection effects and redshift evolution should be assessed for the adopted peak-\mbox{luminosity~sample}.}\par
\subsubsection{The Ghirlanda Relationship}
The Amati and Yonetoku relationships use isotropic energy or luminosity and do not account for the jet collimation effect of GRB radiation~\cite{ref19,ref16}. However, observations indicate that GRB radiation is not isotropic but is collimated within a finite beam angle~\cite{ref21}. The true energy obtained after accounting for jet collimation may be several orders of magnitude smaller than the isotropic energy.\par
{Ghirlanda et al. examined 24 bursts with jet opening-angle estimates or limits. After excluding eight events with upper or lower limits, they fitted the relation between the collimation-corrected energy $E_\gamma$ and the source-frame spectral peak energy $E_{\rm peak}$. The inverse fit gave an exponent of $1.416\pm0.09$~\cite{ref21}, corresponding approximately to}
\begin{equation}
     E_\gamma \propto E_{\rm peak}^{1.42}.
\end{equation}
Here, $E_{\gamma} = (1 - \cos \theta_{\mathrm{jet}}) E_{\mathrm{iso}}$, where $\theta_{\mathrm{jet}}$ is the jet opening angle, typically estimated from the time of the achromatic break in the afterglow light curve~\cite{ref21}. {Ghirlanda et al. reported small scatter for their selected sample with jet-angle estimates, under the adopted fitting and jet model~\cite{ref21}.} {This motivated using the relation as a potential cosmological distance indicator~\cite{ref106}. Its use for standardization is sensitive to the assumptions entering the jet-angle estimate, the treatment of outliers and systematic uncertainties~\cite{ref107}.}\par
{However, the Ghirlanda relation also faces challenges. Its application requires a well-measured afterglow break and an adopted circumburst-medium model to infer the jet opening angle. Nava et al. (2006) considered a wind-like environment and found a similarly tight relation for the selected GRBs~\cite{ref28}.} The cosmological applications of these relations depend on calibration,
intrinsic scatter, and the treatment of circularity and selection effects. {The Combo and Liang--Zhang relations provide additional multivariate approaches}~\cite{ref50,refn114}.\par
\subsubsection{The Dainotti Relation}
Unlike the first three correlations based on prompt emission, the Dainotti relation is based on the plateau phase of the GRB afterglow (i.e., an approximately flat emission phase in the afterglow light curve). This phase {may be powered by} continuous energy injection by the central engine (such as a rapidly rotating magnetar)~\cite{ref114}.\par
{Two-dimensional Dainotti relation: Dainotti et al.\ (2008) found an anticorrelation between the rest-frame X-ray plateau-end time and the luminosity at that time. They calculated the plateau luminosities in a flat \(\Lambda\)CDM cosmology with \(\Omega_{m,0}=0.291\) and \(H_0=69.7\,\mathrm{km\,s^{-1}\,Mpc^{-1}}\)~\cite{ref22}. The relation takes the form}:  
\begin{equation}
     \log_{10}L_X=a+b\log_{10}T_X^*,\qquad T_X^*=\frac{T_{a,\mathrm{obs}}}{1+z},
\end{equation}
{where $T_{a,\mathrm{obs}}$ is the observer-frame plateau-end time, $T_X^*$ is the corresponding rest-frame time and $L_X$ is the X-ray luminosity at the end of the plateau. The fit to this sample gave an intrinsic scatter of $0.33$ dex~\cite{ref22}. In the literature, $L_a$ and $L_X(T_a)$ also denote the plateau-end luminosity, and $T_a^*$ denotes the rest-frame time. We use $L_X$ and $T_X^*$ throughout the comparison below. Testing the stability of the coefficients across cosmologies addresses a separate question from the choice of a calibration procedure. The empirical anticorrelation~\cite{ref123,ref124} has motivated physical interpretations involving energy injection into the afterglow shock by a spinning-down magnetar~\cite{ref114}.}\par
\begin{figure}[htbp]

     \includegraphics[width=0.90\linewidth,height=0.67\textheight,keepaspectratio]{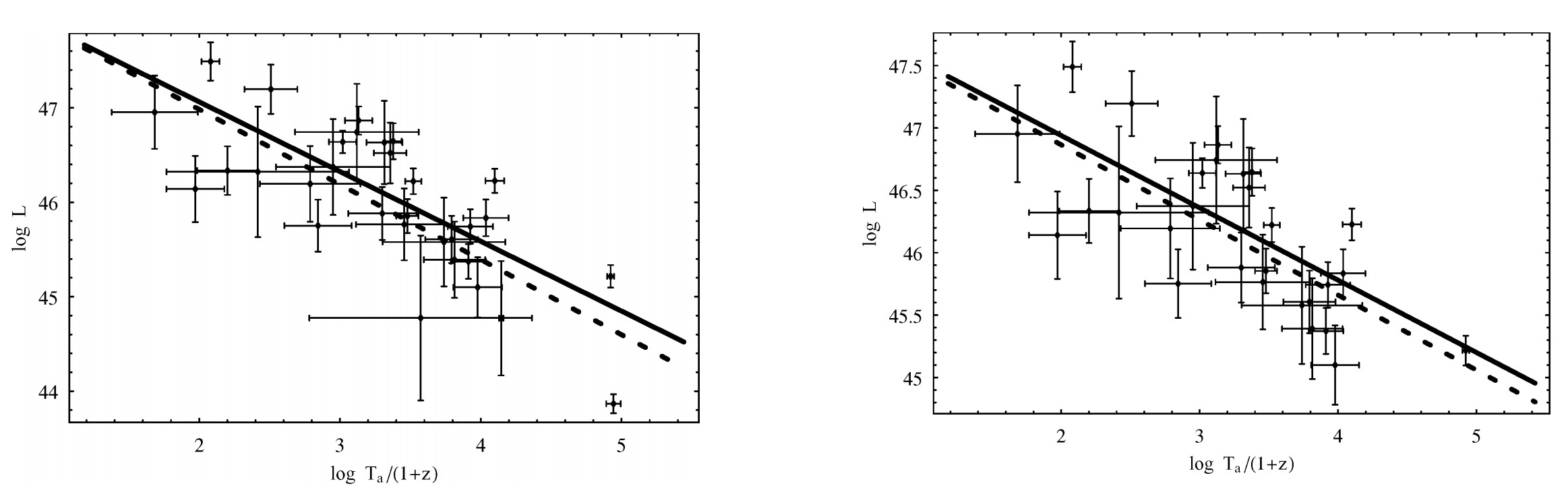}
     \caption{{X-ray
 plateau luminosity versus rest-frame plateau-end time for the sample studied by Dainotti et al. (2008)~\cite{ref22}. {Each cross represents a GRB, with horizontal and vertical bars indicating uncertainties in time and luminosity, respectively.} The solid and dashed lines indicate fits in the original analysis.}}
     \label{fig:Dainotti2D}
 \end{figure}

Figure~\ref{fig:Dainotti2D} shows the relation between $T_X^*$ and $L_X$.

\begin{figure}[htbp]
    \centering
    \includegraphics[width=0.90\linewidth,height=0.67\textheight,keepaspectratio]{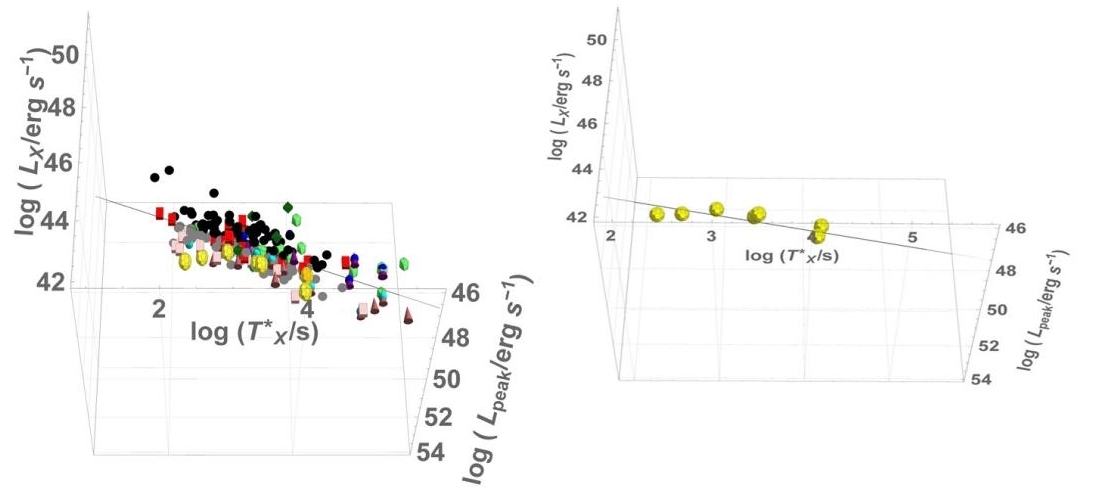}
    \caption{{X-ray fundamental plane for multiple GRB classes}~\cite{ref25}. The asterisk in $T_X^*$ denotes the rest frame. {Left panel.} Black circles, red cuboids, and green dodecahedra denote long, short, and ultralong GRBs, respectively. Purple cones indicate supernova associations, blue spheres indicate X-ray flashes, and dark green diamonds mark internal plateaus. {Yellow polyhedra denote short GRBs associated with kilonovae.} Darker and lighter shades indicate locations above and below the plane, respectively. {Right panel. Only the kilonova-associated short bursts are shown against the same plane.}}
    \label{fig:Dainotti3D}
\end{figure}

Three-Dimensional Dainotti Relation: Dainotti et al. (2016) extended the two-dimensional Dainotti relation to a three-dimensional form, introducing a third parameter—the peak luminosity of prompt emission, $L_{\mathrm{peak}}$—in addition to the plateau end time, $T^*_X$, and the X-ray luminosity, $L_X$~\cite{ref23}: 
\begin{equation}
    \log L_X=C_0+a\log T^*_X+b\log L_{\mathrm{peak}}.
\end{equation}
{In matched samples, the three-dimensional relation can have smaller fitted vertical scatter than the two-dimensional relation.} {For their 2016 fundamental-plane analysis, Dainotti et al.\ computed
the X-ray plateau luminosities in a flat \(\Lambda\)CDM cosmology with \(\Omega_{m,0}=0.30\) and
\(H_0=70\,\mathrm{km\,s^{-1}\,Mpc^{-1}}\)~\cite{ref23}.} {For the 40 Gold bursts with well-sampled, nearly flat plateaus, the three-dimensional fit yielded an intrinsic scatter of $0.27\pm0.04$ dex. This is about 36\% below the two-dimensional scatter for the same 40 events. The larger reduction of about 54\% uses the two-dimensional fit to 122 bursts as its baseline and thus includes the effect of sample selection~\cite{ref23}. The matched comparison isolates the change associated with including peak luminosity. A subsequent study tested the relation using Fermi/GBM peak luminosities~\cite{ref24}. Figure~\ref{fig:Dainotti3D} {shows several GRB classes relative to a common plane. The separate Platinum selection comprises} 50 bursts selected with additional light-curve quality criteria~\cite{ref25}. Comparisons of the two fits should keep the burst sample fixed~\cite{ref58}.}\par
In recent years, research on the Dainotti relation has expanded from the X-ray band to the optical and radio bands. {Radio plateaus are less frequently observed than X-ray afterglows.} {Tian et al. (2023) investigated the Dainotti relation using a sample of 27 GRBs with radio plateaus, with redshifts from 0.0368 to 5.283~\cite{ref26}.} They found that the two-dimensional Dainotti relation in the radio band is: 
\begin{equation}
    L_{b,z}\propto T^{-1.20\pm0.24}_{b,z}.
\end{equation} 
{The radio slope} is similar to that in the X-ray band ($L_{b,z}\propto T^{-1.06\pm0.27}_{b,z}$), but the end time of the radio plateau generally occurs later than that of the X-ray and optical plateaus, with the corresponding break luminosity being several orders of magnitude lower. After incorporating the isotropic energy $E_{\gamma,\mathrm{iso}}$, the resulting three-dimensional relationship is: \begin{equation}
    L_{b,z}\propto T^{-1.01\pm0.24}_{b,z}E^{0.18\pm0.09}_{\gamma,\mathrm{iso}}.
\end{equation} 
The three-dimensional relationship obtained by including the peak energy $E_\mathrm{p,i}$ is 
\begin{equation}
    L_{b,z}\propto T^{-1.18\pm0.27}_{b,z}E_\mathrm{p,i}^{0.05\pm0.28}.
\end{equation}
These results do not fully align with the Dainotti relations in the X-ray and optical bands, suggesting that the radio plateau may have a different physical origin—since the radio plateau appears later, when the surrounding medium is more complex, it may result from the interaction between the jet and a more complex medium~\cite{ref26}.\par
\begin{figure}[htbp]

    \includegraphics[width=0.90\linewidth,height=0.67\textheight,keepaspectratio]{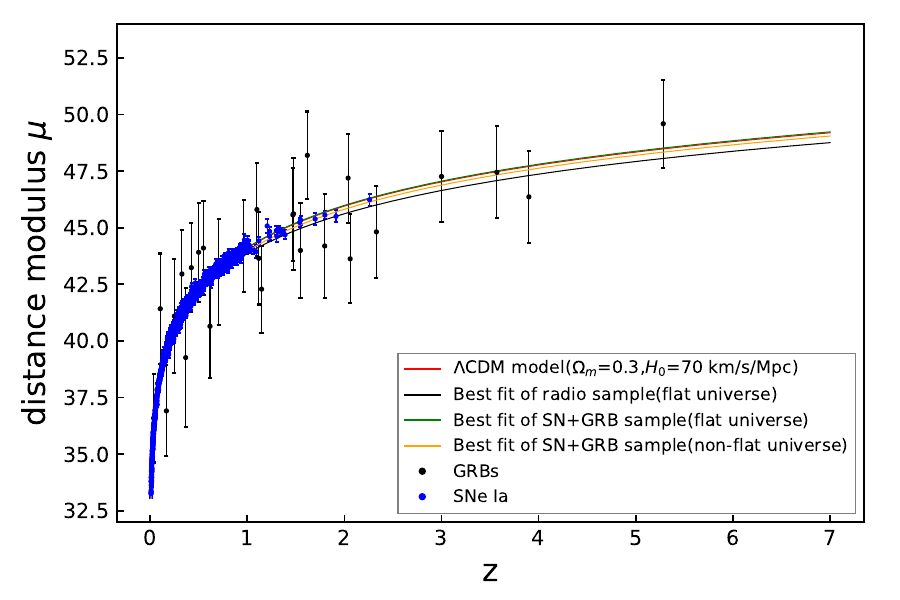}
    \caption{{Hubble diagram of calibrated radio GRBs and SNe Ia from Tian et al. (2023)~\cite{ref26}.}}
    \label{fig:Hubble}
\end{figure}

{Tian et al. (2023) reconstructed $H(z)$ from OHD using Gaussian processes (GPs) and assumed spatial flatness in the distance conversion. This allowed the radio plateau correlations to be calibrated with 23 low-redshift bursts without specifying a dark-energy model~\cite{ref26}. Figure~\ref{fig:Hubble} shows the resulting GRB Hubble diagram together with Type Ia supernovae and the best-fitting curves for flat and non-flat cosmologies. The radio sample reaches $z\simeq5.28$. Section \ref{section 4.3} discusses the implications of using a flat distance conversion in the calibration before varying curvature in the cosmological fit.}\par

The four correlations mentioned above—Amati, Yonetoku, Ghirlanda, and Dainotti—provide approaches to standardizing GRBs from different perspectives, including the prompt emission spectrum, prompt emission luminosity, and afterglow plateau, respectively. Each has its own strengths and weaknesses in terms of intrinsic scatter, physical basis, and cosmological applicability. The central question to be addressed in the next section is how to identify, among these correlations, those that truly possess an intrinsic physical basis and are unaffected by selection effects and redshift evolution, and how to achieve model-independent calibration based on them.\par

\subsection{Physical Origins and Theoretical Explanations of Correlations}
Although GRB luminosity correlations have been confirmed by a large number of observations, their physical origin remains an active topic of debate in astrophysics~\cite{ref10}. {The impact of observational selection effects on the Amati relation has been debated~\cite{ref151}.} {Discussions of the physical origin include synchrotron and photospheric emission models, jet collimation, and models of plateau energy injection~\cite{ref153,ref27,ref28,ref114}.}\par
\subsubsection{The Physical Origin of the Correlations}
{Synchrotron emission is a major candidate for explaining GRB prompt and afterglow radiation.} Within this framework, the radiation from a GRB originates from synchrotron radiation emitted by relativistic electrons in a magnetic field. {For GRB 190530A, Liu et al. modeled the precursor and main emission with synchrotron radiation and the afterglow with an external forward shock~\cite{ref1}.} In the internal shock synchrotron model, the relationship between the spectral peak energy $E_\mathrm{p,i}$ and the isotropic energy $E_\mathrm{iso}$ can be satisfied under certain conditions~\cite{ref153}. {For example, the internal-shock model gives $E_{\mathrm{p,i}}\propto\bar{\Gamma}^{-2}$ when the injected power, variability timescale, Lorentz-factor contrast and microphysical parameters are held fixed~\cite{ref153}. Here $\bar{\Gamma}$ is the mean Lorentz factor of the outflow. Variations in these quantities across a burst population affect the predicted slope and dispersion, so this conditional scaling alone does not determine the population relation.}\par

The photospheric emission model provides another physical interpretation of the Yonetoku relation. {The Yonetoku relation provides an observational test of candidate radiation mechanisms.} {Three-dimensional relativistic hydrodynamic simulations combined with radiative transfer calculations} have shown that photospheric emission can naturally produce the Yonetoku relation~\cite{ref27}. In this scenario, the correlation stems from the observational viewpoint effect: photospheric emission observed from different viewpoints exhibits different spectral peak energies and luminosities~\cite{ref27}. {These simulations support a possible photospheric origin of the prompt emission~\cite{ref27}.}\par
Relativistic jet models provide the theoretical foundation for the Ghirlanda relation. The Ghirlanda relation links the collimation-corrected energy $E_{\gamma}$ to the source-frame spectral peak energy $E'_p$~\cite{ref21}. {The jet opening angle can be inferred from the time of an achromatic afterglow break under an adopted external density profile and jet model~\cite{ref28}.} After correcting $E_{\gamma,iso}$ for the jet opening angle, the Ghirlanda relation is obtained~\cite{ref21}. The study by Nava et al. (2006) further demonstrated that, for a stellar wind-type interstellar medium, the Ghirlanda relation is as tight as, or even better than, that for a homogeneous medium~\cite{ref28}. {For a wind-like medium and the adopted transformations to the comoving frame, Nava et al. interpreted the near-linear relation in terms of roughly comparable photon numbers. In the homogeneous-medium case, the interpretation depends on the assumed relation between Lorentz factor and total energy~\cite{ref28}.}\par
The magnetar model provides another important physical explanation for the sustained energy injection and long-timescale radiation of GRBs. {The fraction of bursts that can be explained by this mechanism depends on the assumed energy budget, observing sample and geometry of the magnetar wind.} {In this model, the central engine is a rapidly rotating, strongly magnetized neutron star, which supplies additional energy over its spin-down timescale.} {Magnetic dipole losses can continuously supply rotational energy to the outer shock, providing one interpretation of a shallow X-ray afterglow phase~\cite{ref114}. Models with multipolar electromagnetic emission modify the spin-down evolution and therefore the predicted plateau properties~\cite{ref29}.} {An implication of this mechanism is that an observed GRB duration may depend on the activity of the central engine rather than only on the accretion or free-fall timescale associated with its progenitor. This is relevant to the relationship between the phenomenological division into long and short GRBs and their physical origins~\cite{ref31}.}\par
\subsubsection{The Magnetar Interpretation of the Dainotti Relationship}
{The magnetar central-engine model provides a proposed physical interpretation of the Dainotti relation~\cite{ref29,ref114}.} {The inverse correlation of plateau luminosity with plateau-end time is an empirical property of the selected X-ray light curves~\cite{ref22,ref123,ref124}.} {In the magnetar framework, sustained injection of rotational energy by a rapidly rotating millisecond neutron star can modify the afterglow evolution~\cite{ref114}.} This magnetar continuously loses rotational energy through magnetic dipole radiation and injects energy into an outer shock. {In a specified spin-down and energy-injection model, the plateau duration and luminosity can be used to constrain physical parameters such as the spin period and dipole field strength, with the inferred values depending on radiative efficiency and the external shock model.} {The observed anticorrelation, approximately expressed as $L_X\propto T_a^{*-1}$, is compatible with the expectation that more luminous magnetar-powered plateaus can have shorter spin-down times under the adopted model. Rowlinson et al. investigated such central-engine signatures in short GRB light curves~\cite{ref113}; Dall'Osso et al. modeled spin-down energy injection into the external shock~\cite{ref114}.} {The upper envelope of the plateau luminosity can be investigated through spin-down models whose predictions depend on the assumed initial period, magnetic-field geometry, and multipolar energy-loss channels~\cite{ref29}.}\par
It is worth noting that a magnetar is not the only possible central engine during the plateau phase. {An alternative mechanism involves extraction of the rotational energy of a black hole in a magnetically arrested accretion disk (MAD) configuration~\cite{ref73}.} {The multiwavelength plateau correlations for long and short GRBs have been examined by Lenart et al. in the context of both black-hole and magnetar spin-down models~\cite{ref73}.} {Li et al. analyzed the Swift/XRT light curves of 101 GRBs with plateaus and measured redshifts, reporting that a magnetar engine was energetically possible for about 20\% of their sample if the magnetar wind was isotropic~\cite{refLiEngine2018}.} Therefore, although the Dainotti relation is highly consistent with the magnetar model, it does not constitute exclusive evidence for a magnetar central engine.\par
{Zhang (2025) examined the physical factors that shape GRB durations~\cite{ref31}. This framework also offers a perspective on the interpretation of duration-selected samples and their afterglow plateau relations.} {The study distinguishes four factors governing an observed duration: the progenitor, the central engine, the emitter and geometrical effects.} {In an accretion-powered model, the accretion timescale can be associated with progenitor properties when additional emission and geometric timescales do not dominate. In a magnetar-powered model, the central-engine activity or spin-down timescale can influence the duration, which is then not uniquely determined by progenitor type~\cite{ref31}.}\par
{Zhang (2025) also discussed the two long-duration merger-associated events GRB 211211A and GRB 230307A, illustrating how distinct radiation timescales might arise in a single system.} {The prompt emission of GRB 211211A contains a hard main-emission component of about 13 s and a softer extended component of about 55 s. Its X-ray afterglow also exhibits a plateau lasting approximately $10^4$ s~\cite{ref31}.} {Zhang discussed an interpretation in which the three components could correspond to distinct physical processes: accretion onto a magnetar during the main emission, magnetic-bubble activity contributing to the extended emission, and magnetar spin-down power supplying the prolonged X-ray plateau~\cite{ref31}. These are candidate physical identifications of the different time intervals.}\par
\begin{figure}[htbp]

    \includegraphics[width=0.90\linewidth,height=0.67\textheight,keepaspectratio]{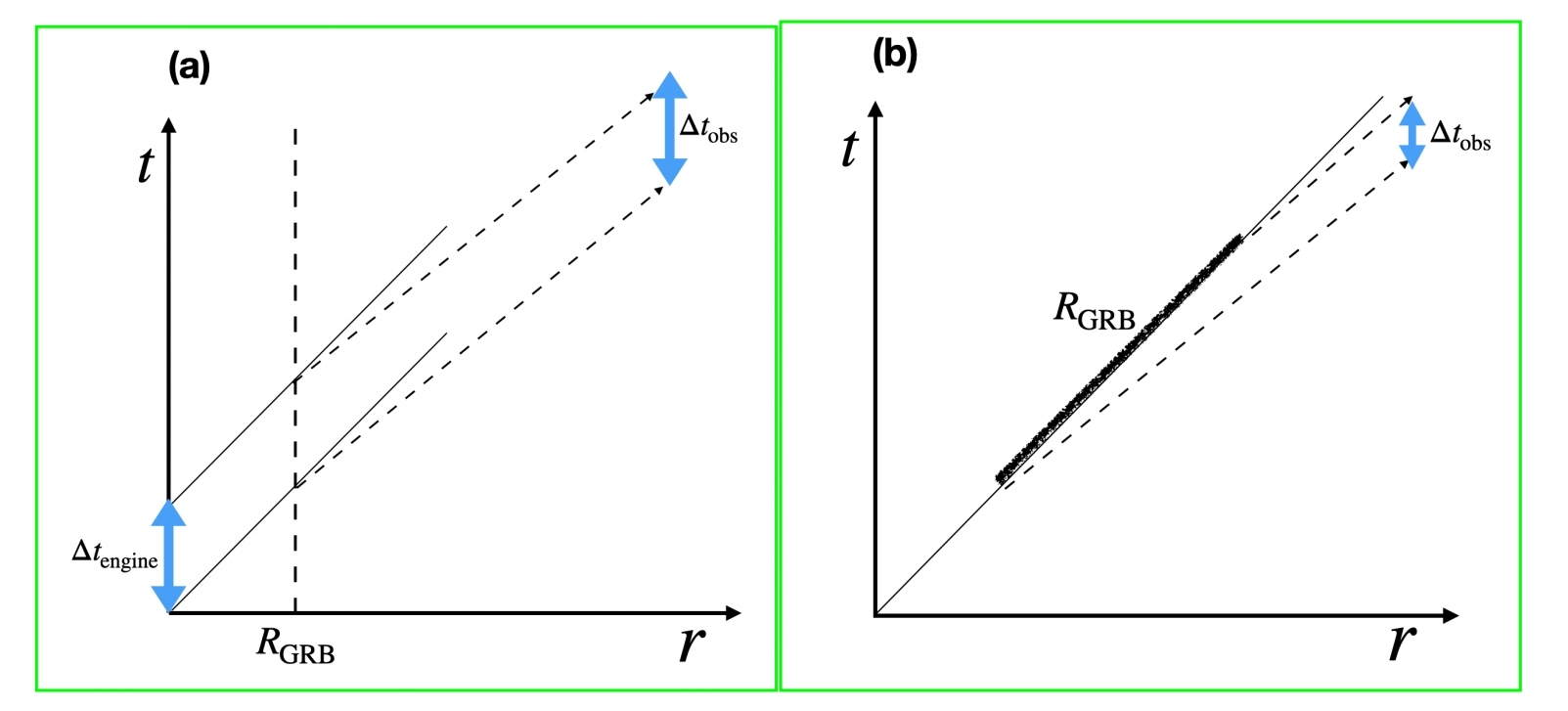}
    \caption{{Spatiotemporal
 diagram illustrating two emission scenarios that can affect observed prompt duration. Solid lines indicate emitter motion and dashed lines the emitted rays. (\textbf{a}) {The vertical dashed line marks the fixed emission radius} $R_{\mathrm{GRB}}$. (\textbf{b}) Emission across an extended range of radii~\cite{ref31}.}}
    \label{fig:Duration}
\end{figure}

{For GRB 230307A, its broad pulse and energy-dependent behavior motivated an emitter-defined long duration. Zhang discussed a possible binary-neutron-star merger scenario involving a magnetar engine~\cite{ref31}. Figure \ref{fig:Duration} illustrates how both engine activity and the radial extent of prompt emission can set the observed duration. This distinction matters when prompt duration is used to select bursts for plateau-based calibration. The Dainotti relation uses the rest-frame plateau-end time, $T_X^*$.}\par

{Zhang (2025) emphasizes the need to distinguish the timescales associated with the progenitor, central engine, emitter and geometry. This distinction is important for studies of plateau correlations because an engine may continue injecting energy long after the prompt emission has ended.} {When the duration is defined in part by central-engine activity or radiation geometry, the observed duration need not determine the progenitor type uniquely~\cite{ref31}.} {Evidence for a massive-star origin of the short-duration GRB~200826A~\cite{refZhang200826} and the association of two long-duration bursts with kilonovae (GRB~211211A~\cite{refRastinejad2022} and GRB~230307A~\cite{refLevan230307}) illustrate these complications for duration-based classification. For GRB cosmology, this motivates examining the prompt and plateau observables in physically comparable samples.}\par
In summary, although various theoretical frameworks-- including synchrotron radiation, photospheric emission, jet collimation, and magnetar spin-down have been proposed to explain the physical origin of GRB luminosity correlations, these models differ significantly in their theoretical predictions regarding whether such correlations should evolve with redshift. Specifically, if the Amati/Yonetoku relation arises from the dependence of microscopic physical parameters (such as magnetic field amplification efficiency or electron acceleration index) in relativistic shock waves on the ambient metallicity, then the low-metallicity environments at high redshifts will systematically alter its slope and intercept, suggesting a significant evolutionary signal; conversely, if this relation originates from a universal perspective effect in photospheric emission, its form should remain virtually unchanged with redshift. Similarly, for the Dainotti relation, if its plateau phase is indeed powered by the spin-down of a magnetar, its apparent parameters will be sensitive to the initial spin period of the magnetar and the cosmological evolution of the mass-magnetic field distribution, thereby producing a specific redshift dependence; whereas if the plateau phase merely reflects the late-- stage viscous evolution of a black hole accretion disk, the correlation may be more stable.\par
It is thus evident that whether the correlation evolves with redshift is not merely a matter of observational statistics, but a key discriminator between the aforementioned physical models-- it directly determines the validity of extrapolating low-redshift calibration results to high redshifts. However, determining whether evolution occurs based on observations becomes complicated by selection effects such as detection thresholds and imperfections in redshift measurements. Armed with the theoretical expectations derived from the different physical models described above, we move on to the next section to examine the observational debates and statistical tests regarding the redshift evolution of the Amati, Yonetoku, and Dainotti relations over the past two decades.\par
\subsection{The Problem of Redshift Evolution of Correlation}\label{section 2.3}
The issue of redshift evolution of GRB luminosity correlations is a long-standing and highly controversial central topic in GRB cosmology. Observed redshift evolution can arise from intrinsic population evolution, detector thresholds, redshift-dependent measurement errors, incomplete redshift follow-up, or truncation of the observable parameter space. The significance of this issue lies in the fact that if correlations evolve significantly with redshift, the practice of extrapolating low-redshift calibration results to high redshifts would lose its legitimacy, and the reliability of GRBs as standard candles would be fundamentally called into question. More crucially, the answer to whether the correlation evolves directly impacts our understanding of the physical nature of GRBs-- does this evolution reflect an intrinsic property of GRBs, or is it an artifact of observational selection effects? This distinction holds fundamental methodological significance for using GRBs to constrain cosmological parameters.\par
\subsubsection{Does Correlation Evolve with Redshift?}
{Tests of redshift evolution depend on both the burst compilation and the way the luminosity relation is calibrated~\cite{ref6}. Two complementary approaches are to match energy distributions across redshift bins~\cite{ref33} and to simulate selection under an assumed population model~\cite{ref37}. The distinction matters because a flux limit changes which bursts enter a redshift bin.}\par
From a physical perspective, there are at least two possible pathways for the evolution of GRB correlations with redshift. First, if the properties of GRB progenitor stars (such as metallicity, mass, and rotation) evolve over cosmic time, then the correlation parameters determined by these properties may also change accordingly. For example, stars at high redshifts have lower average metallicities, and low metallicity is thought to favor the production of high-luminosity GRBs; this could lead to a systematic shift in the correlation at high redshifts. Second, if the GRB radiation mechanism itself exhibits an intrinsic redshift dependence-- for example, if the jet’s Lorentz factor or microscopic physical parameters vary with the environment—then the correlation may similarly exhibit evolutionary characteristics.\par
However, distinguishing between these two types of “physical evolution” and the “apparent evolution” caused by observational selection effects is no easy task. {Bargiacchi et al. discuss the importance of evaluating selection effects and possible redshift evolution before interpreting fitted correlation parameters~\cite{ref6}.} {Observed parameters can reflect both the properties of the burst population and the sample-selection process.}\par
\subsubsection{Controversies Among Different Studies}
In recent years, several representative large-sample studies on the redshift evolution of the Amati relation have ultimately reached differing conclusions.\par
{The work of Khadka and Ratra provides a test of dependence on the cosmological model.} Khadka and Ratra (2020) utilized a sample of 119 GRBs (redshift range \mbox{$0.3399\le z\le8.2$}) to simultaneously fit the Amati relation parameters and cosmological parameters across six different cosmological models~\cite{ref43}. {The fitted slope and intercept were compatible across the six cosmological models within the reported uncertainties~\cite{ref43}.} {This result supports stability of the fitted Amati parameters within the model set considered~\cite{ref43}.} Redshift invariance requires a separate test.\par
\begin{figure}[htbp]

     \includegraphics[width=\linewidth]{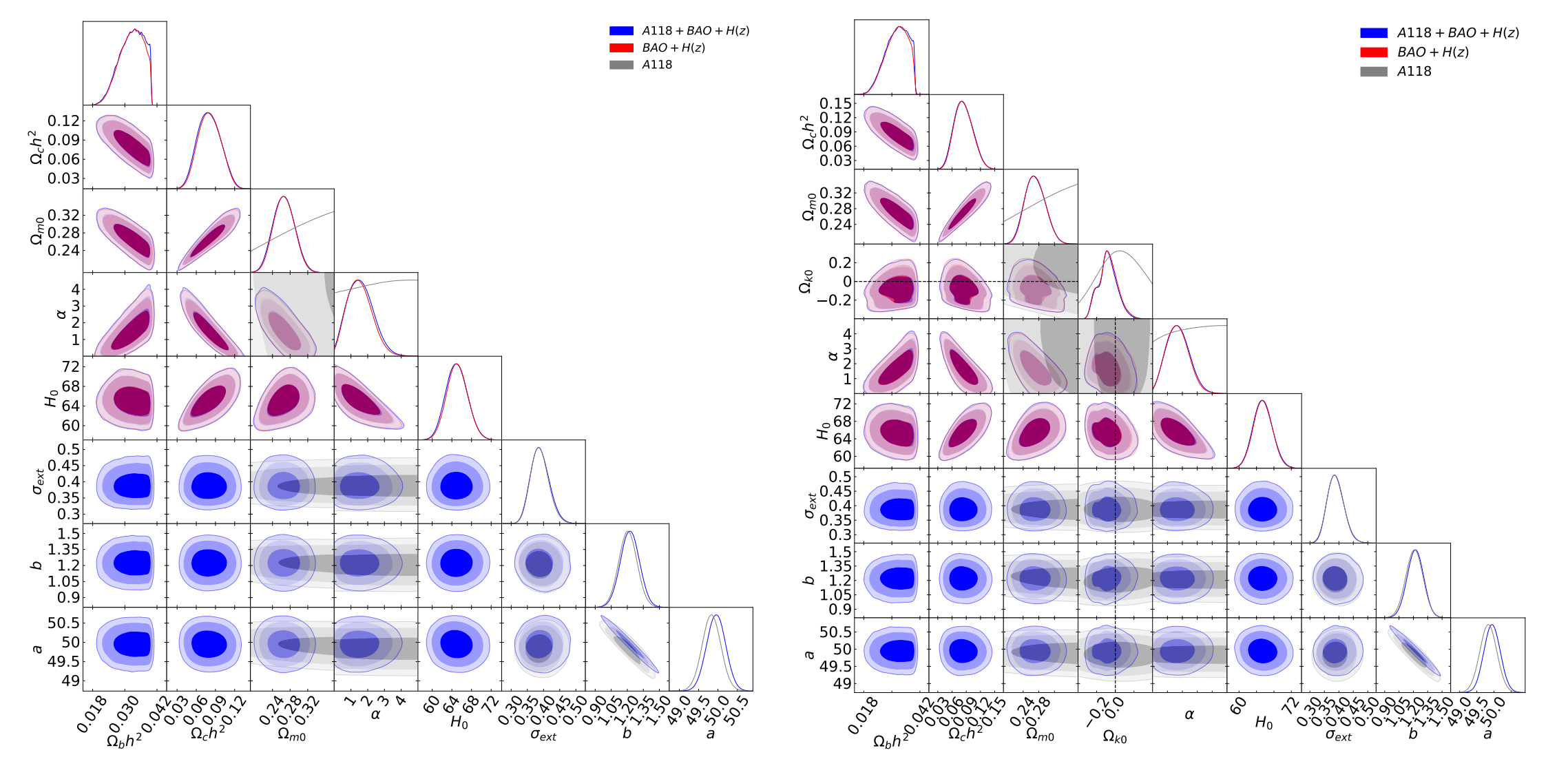}
     \par\smallskip{\centering\footnotesize{Right-hand matrix: $\Omega_{k,0}=0$ is marked by the dashed guides in the fourth row and fourth column.}\par}
     \caption{One-dimensional likelihoods and two-dimensional contours at $1\sigma$, $2\sigma$, and $3\sigma$ for A118 (gray), BAO + $H(z)$ (red), and A118 + BAO + $H(z)$ (blue)~\cite{ref34}.
 {In the Amati relation plotted here,} $a$ {is the intercept and} $b$ {is the slope of} $\log_{10} E_{\mathrm{iso}}$ {versus} $\log_{10} E_{\mathrm{p,i}}$.
 The \textbf{left panel} shows flat $\phi$CDM and the \textbf{right panel} shows non-flat $\phi$CDM.
 The limit $\alpha=0$ corresponds to $\Lambda$CDM. Black dashed lines in the right panel mark $\Omega_{k,0}=0$.}
     \label{fig:dainotti_2d}
 \end{figure}

{Khadka et al. (2021) compared eight GRB datasets, including the A118 sample of 118 Amati-correlated bursts~\cite{ref34}.} {A118 had the smallest scatter among A118, A102 and A220; its cosmological constraints were compatible with $H(z)$ +
 BAO data in the reported comparisons~\cite{ref34}.} {Redshift dependence should be tested with the selected sample, redshift partitions, and their parameter uncertainties.} Figure \ref{fig:dainotti_2d} shows the one-dimensional likelihood distributions and two-dimensional confidence contours obtained using the A118, BAO + $H(z)$, and A118 + BAO + $H(z)$ data sets in spatially flat and non-flat $\phi$CDM models. These results are used to assess the consistency of the Amati-relation parameters and cosmological parameters.\par

{Liu et al. (2022) developed two modified Amati relations using a Gaussian copula~\cite{refLiuCopula}.} {The first form (copula1) uses a theoretical redshift distribution and introduces an additional redshift-dependent term~\cite{refLiuCopula}:}
\begin{equation}
     y_{\mathrm{copula}}=a+bx+c\,\mathrm{erfc}^{-1}[2W(z)],
\end{equation}
{where $W(z)=1-e^{-z}(1+z)$ is the assumed redshift CDF and $\mathrm{erfc}^{-1}$ is the inverse complementary error function. The second form uses the empirical cumulative distribution $W_N(z)$ in place of $W(z)$~\cite{refLiuCopula}.} They found that the coefficient c deviates from zero at the 1$\sigma$ confidence level, indicating a weak preference for redshift-dependent correlations~\cite{ref35}. {Liu et al. calibrated the improved and standard Amati relations from Pantheon SNe Ia. At $z>1.4$, they obtained larger distance moduli using the improved relation~\cite{ref35}.} {This relative distance difference depends on the adopted calibration, relation form and sample.}\par
{Jia et al. presented another large Amati compilation.} Jia et al. compiled the J221 sample, consisting of 221 long bursts (with redshifts ranging from 0.03 to 8.20), including 49 GRBs added from the Fermi catalog~\cite{ref152}. {Their redshift-partition tests did not give statistically significant evidence for evolution in that sample~\cite{ref152}.} {Cao and Ratra (2024) used the updated set of 220 GRBs (J220) to simultaneously constrain the Amati correlation parameters and cosmological parameters across six flat and non-flat dark energy cosmological models. The Amati relation was standardizable, but the GRB-only $\Omega_{m,0}$ constraints differed from $H(z)$ +
 BAO by more than $2\sigma$ in flat and non-flat $\Lambda$CDM and $\phi$CDM~\cite{ref36}.} {These results motivate assessing external-data compatibility separately from the stability of the calibration parameters.} Notably, the constraints on the Amati correlation slope and intercept from the J220 sample differ significantly from those of the A118 sample, with differences reaching up to 2.07$\sigma$ (slope) and 2.51$\sigma$ (intercept)~\cite{ref36}. {The comparison highlights the importance of consistent sample construction when assessing redshift dependence.}\par

{Singh et al. divided 162 long GRBs into low- and high-redshift groups and found differences in the fitted Amati coefficients. Their simulations suggested that the differences could be intrinsic to the burst population~\cite{ref37}. Huang et al. found that matching the energy distributions could account for the discrepancy in their sample~\cite{ref33}. The two studies test different assumptions about which events enter the observed samples.}\par
{The studies reviewed here illustrate how the inferred redshift dependence of the Amati relation can vary with sample selection and calibration method~\cite{ref33,ref37}.} {For plateau correlations the relevant selection can depend on both flux and the time coverage of the afterglow.} {The Efron--Petrosian method offers a way to assess truncation and possible evolution under a specified selection function~\cite{ref127}; the method has been applied to X-ray plateau data~\cite{ref110}.}\par
\subsubsection{The Impact of Selection Effects on Correlations}
Selection effects are likely the most significant factor causing GRB correlations to exhibit apparent redshift evolution. Both GRB detection and redshift measurements are strongly influenced by instrument sensitivity and observational strategies; these effects operate differently at various redshifts and may artificially alter the apparent parameters of the correlations.\par
{The first and third Swift/BAT catalogs document the spectral and temporal measurements available for detector-selected bursts~\cite{ref135,ref131}. The Fermi/GBM spectral catalog provides a complementary sample~\cite{ref133}.} {Swift/BAT and Fermi/GBM have different trigger thresholds and spectral coverage~\cite{refBarthelmy2005,refMeegan2009}; at higher distances, a flux- or fluence-limited sample generally favors intrinsically brighter events.} {This flux-limited selection, commonly discussed as a form of Malmquist bias, can affect the isotropic-equivalent energy distributions of the low- and high-redshift samples~\cite{ref33}.} {Huang et al. tested the discrepancy across the Parametrization Based on the Age of the Universe (PAge), a phenomenological framework for tracing the history of cosmic expansion, finding that the discrepancy between the low-redshift and high-redshift Amati coefficients remained similar across the models they considered~\cite{ref33}.} {They subsequently selected subsamples with matched $E_{\rm iso}$ distributions at low and high redshifts~\cite{ref33}.} {The fitted Amati parameters became compatible after the matching~\cite{ref33}.} {This comparison illustrates a possible selection-bias explanation for the differences in that sample. Additional tests are needed to distinguish selection from physical evolution.}\par
Biases in redshift measurements must also be taken into account. The sample of GRBs with redshift measurements is itself a highly filtered subset—only GRBs that are sufficiently bright, well-positioned, and promptly followed up with observations can have their redshifts determined. {Dust-obscured and faint afterglows can affect the sample for which subsequent redshift measurements are possible~\cite{refPerley2013,refGreiner2011}.} This suggests that the selectivity of the redshift measurement itself may influence the apparent form of the~correlation.\par
Systematic differences between detectors may also be misinterpreted as redshift evolution. {Cao and Ratra reported comparable intrinsic scatter near 0.39 for J220 and A118~\cite{ref36}, whereas the fitted scatter for A102 was approximately 0.52~\cite{ref34}.} Although the $\Omega_{m,0}$ constraints provided by A118 and A102 individually are consistent with the $H(z)$ + BAO data, their combination (A220) yields inconsistent results. {These comparisons indicate that sample composition and spectral-fit quality can affect the cosmological inference~\cite{ref34,ref36}.}\par
In recent years, researchers have placed increasing emphasis on systematically correcting for selection effects. {Bargiacchi et al. discuss the need to evaluate selection bias and possible redshift evolution of the relations and to correct for them when supported by the data~\cite{ref6}.} {Dainotti et al. applied corrections for selection and redshift evolution to X-ray plateau data, reporting the scatter of the selected fundamental-plane fits~\cite{ref51}. The Efron--Petrosian test provides a framework for this type of investigation of truncated samples~\cite{ref127}.} {These results indicate how observational selection and physical evolution can affect inferred correlation coefficients. The distinction depends on the relation, sample and truncation assumptions.}\par
In summary, the issue of redshift evolution in GRB correlations is far from settled. {Khadka et al. examined the Amati parameters for different samples and cosmological models~\cite{ref34}; Liu et al. reported weak evidence for a redshift term in their calibration~\cite{ref35}. Cao and Ratra showed that the updated J220 sample can yield model-stable Amati parameters while differing from external matter-density constraints in four of six models~\cite{ref36}.} Meanwhile, studies on selection effects suggest that at least part of the observed “evolution” may stem from observational biases such as detection thresholds and sample selection~\cite{ref33}. {A direct test requires a well-characterized selection function~\cite{ref6}. The low-energy response and follow-up capabilities of SVOM~\cite{ref78,ref9} offer an opportunity to compare samples selected under different observing conditions. Table~\ref{tab:grb_relations} summarizes the observable requirements of the relations discussed above.}\par

\begin{table}[htbp]\centering\footnotesize\setlength{\tabcolsep}{3pt}
\footnotesize
\caption{GRB
 relations and properties.}
\label{tab:grb_relations}

\begin{tabularx}{\linewidth}{llLLLL}
\toprule

\textbf{Relation} & \textbf{Defining} \newline \textbf{relation} & \textbf{Typical Sample Size} & \textbf{Intrinsic Scatter} &
\textbf{Main} \newline \textbf{Advantages} & \textbf{Main} \newline \textbf{Limitations} \\
\midrule
Amati & $E_{\mathrm{p,i}}\propto E_{\rm iso}^{0.52}$ & A118; J221 & $0.39$--$0.52$ &
Large samples; widely used & Substantial scatter; \newline selection \newline effects \\\midrule
Yonetoku & $L_{\rm iso}\propto E_{\mathrm{p,i}}^{2}$ & $\sim$100 & $\sim$0.40 &
{Uses peak flux} & Possible \newline redshift \newline evolution \\\midrule
Ghir\-landa & $E_\gamma\propto E_{\rm peak}^{1.42}$ & $\sim$15--30 & $\sim$0.10 &
{Low scatter} & {Needs jet angles} \\\midrule
Dainotti 2D & $L_X\propto (T_X^*)^{-1.1}$ & {Original fit~\cite{ref22}} & $0.33$ &
{Uses plateau data alone} & Small sample \\\midrule
Dainotti 3D & $\log L_X=C_0+a\log T_X^*+b\log L_{\rm peak}$ & Platinum $N=50$ &
{$\sim$0.18 dex~$^{a}$~\cite{ref51}} & {Includes peak luminosity} & {Requires a measured peak flux} \\
\bottomrule
\end{tabularx}

\noindent{\footnotesize{$^{a}$ For the evolution-corrected X-ray Platinum fit, Dainotti et al.\ quote a scatter of $0.18\pm0.07$ dex in the abstract and conclusions and $0.18\pm0.09$ dex in the description of the evolution fit~\cite{ref51}. We use the common central value in the comparisons below.}}
\end{table}

\section{Methodology for Model-Independent Calibration of the Circularity~Problem}\label{section 3}
\subsection{The Nature of the Circularity Problem}
The discovery of GRB luminosity correlations has opened the door to using GRBs as cosmological probes. However, just as researchers sought to translate these correlations into cosmological constraints, a fundamental methodological obstacle gradually came to light the so-called “circularity problem” in GRB cosmology. This section introduces the underlying principles of various calibration methods solely from logical and operational perspectives; their respective statistical performance, applicability limits, and empirical performance across different datasets will be systematically compared and critically evaluated in Section \ref{section 6}.\par
\subsubsection{Identification of the Circularity Problem: From Correlations to Methodological~Dilemmas}
{The early applications of GRB correlations to cosmology illustrate how the choice of distance scale enters calibration~\cite{ref89}. Amati et al. analyzed time-integrated spectra for 12 BeppoSAX events and used the nine with reliable redshifts to fit the relation between $E_{\rm iso}$ and $E_{\rm p,i}$~\cite{ref19}. This discovery motivated studies of GRBs as distance indicators~\cite{ref106,ref103}. The spectral peak can be transformed to the source frame using the redshift, whereas the conversion of the observed fluence to radiated energy also requires a luminosity distance. The choice of distance model therefore affects the input to the regression~\cite{ref39}.}\par
This dilemma became increasingly apparent in the following years as more correlations were discovered. Ghirlanda et al. (2004) discovered a close correlation between the collimation-corrected energy $E_\gamma$ and $E_\mathrm{peak}$~\cite{ref21}. However, the calculation of   $E_\gamma=(1-\cos \theta_{\mathrm{jet}})E_\mathrm{iso}$ not only depends on $E_\mathrm{iso}$ (which itself depends on cosmological models) but also on the jet opening angle $\theta_{\mathrm{jet}}$ --estimated from the achromatic break time in the afterglow light curve-- an estimate that likewise involves assumptions about the history of cosmic expansion. In other words, with each additional “normalization” step in the correlation, the dependence on cosmological models deepens.\par
{The circularity issue motivated early proposals for alternative calibration and fitting procedures~\cite{ref40,ref45}.} {Graziani later discussed how the cosmological dependence of source-frame quantities enters the statistical formulation of the GRB calibration problem~\cite{ref39}.} {This motivates treating the calibration and cosmological assumptions explicitly in the likelihood.}\par
\subsubsection{The Nature of the Circularity Problem: “Cosmological Contamination” of Data~Variables}
The essence of this circularity problem lies in the fact that the key physical quantities involved in GRB correlations—particularly the isotropic energy $E_\mathrm{iso}$ and the collimation-corrected energy $E_\gamma$-- are themselves “constructed” from raw observational data via cosmological models, rather than being direct observational quantities~\cite{ref39}. Specifically, the formula for $E_\mathrm{iso}$ is 
\begin{equation}
    E_\mathrm{iso}=4\pi d^2_L(z)S_{\mathrm{bolo}}(1+z)^{-1},
\end{equation} 
{where $S_{\rm bolo}$ is the bolometric fluence inferred from the measured spectrum after a bandpass correction~\cite{ref40}. The luminosity distance $d_L(z)$ depends on the assumed expansion history and geometry, including parameters such as $H_0$ and $\Omega_{m,0}$~\cite{ref10}. If one adopts a fixed cosmology to estimate $E_{\rm iso}$ and fits $\log E_{\rm p,i}=a+b\log E_{\rm iso}$, the fitted coefficients inherit that distance prescription. Treating them as independent of cosmology in a subsequent fit can bias the inferred distances.}\par
{Graziani attributed the apparent circularity to the use of cosmology-dependent source-frame variables in the calibration. One can instead predict the measured fluence or peak flux at each trial cosmology and evaluate the likelihood in the space of observables~\cite{ref39}. This formulation keeps the distance dependence explicit throughout the inference and allows the observational errors to be applied to the quantities actually measured.}\par
However, in practice, mapping correlations from the source-frame variables back to the observational variable space is no easy task. {GRB observations involve multiple energy bands, detector responses, and $K$-corrections; constructing a likelihood in observed variables therefore requires an explicit treatment of the measurement and selection model.} {A consistent likelihood can address the logical circularity, while the measurement and selection functions still require appropriate treatment.}\par
\subsubsection{Implications of the Circularity Problem}
The impact of the circularity problem on GRB cosmology is far-reaching and multifaceted. {First, calibration with a fixed fiducial cosmology introduces dependence on the adopted distance scale.} {Cosmological constraints from such calibrated GRB correlations should propagate the calibration assumptions and uncertainty~\cite{ref10}.} {Deng et al. discuss the scarcity of nearby GRBs as one motivation for alternative calibration methods~\cite{ref10}.} {GRBs can extend the redshift coverage of joint analyses with SNe Ia, BAO and CMB data. The contribution of the GRBs can be assessed by comparing fits with matched calibration and external data.}\par
Second, this leads to issues with the comparability of results across different studies. Different researchers may use different fiducial cosmological models to calibrate correlations, making it difficult to directly compare the resulting correlation parameters and subsequent cosmological constraints. {Li et al. (2008) addressed this dependence using a global fit of relation and cosmological parameters~\cite{ref40}.} This issue was particularly pronounced in the early stages of GRB cosmology-different research groups used different fiducial model parameters (e.g., $\Omega_{m,0}=0.3$ or 0.27, $H_0=70$ or $67.4 \mathrm{km\,s^{-1}\,Mpc^{-1}}$, etc.), resulting in a lack of a unified reference frame for calibration results.\par
Furthermore, it affects the physical understanding of the nature of GRB correlations. If the calibration of correlations depends on cosmological models, do correlation parameters (such as the slope b and intercept a of the Amati relation) truly reflect the intrinsic physical properties of GRBs, or do they stem in part from assumptions made by the cosmological models? The answer to this question directly determines whether we can use these correlations to understand the radiation mechanisms and central engine physics of GRBs. {Khadka and Ratra (2020) found that the Amati slope and intercept for their 119-GRB compilation were compatible across the six cosmological models considered~\cite{ref43}.} However, whether this conclusion applies to all correlations remains to be tested on a case-by-case basis.\par
Finally, the circularity problem has also spurred a wealth of methodological research. {Examples include the supernova interpolation of Liang et al. (2008)~\cite{ref45}, B\'ezier calibration of Amati et al. (2019)~\cite{ref41}, and joint fitting applied by Khadka and Ratra (2020)~\cite{ref43}.} The circularity problem remains a major methodological limitation and has motivated the development of alternative calibration strategies.\par
It is worth noting that there are differing views within the academic community regarding the severity of the circularity problem. {Graziani (2011) argued that the circularity issue can be addressed by a consistent statistical formulation~\cite{ref39}.} {In this formulation the observed quantities and the model dependence of the derived source-frame variables enter the likelihood explicitly~\cite{ref39}.} {The calibration, selection function and treatment of uncertainties remain important in practical analyses~\cite{ref10}.}\par
{Reducing the dependence on a fixed background model motivates empirical distance calibration using external observations. H II galaxy distances provide another example used to test the Amati relation~\cite{ref42}.} This issue profoundly affects the reliability of GRBs as independent cosmological probes, the comparability of different research results, and our understanding of the physical nature of GRB correlations. It is precisely to overcome this obstacle that researchers have developed various model-independent calibration methods which form the core of the subsequent sections of this paper.\par
\subsection{Simultaneous Fitting}
\subsubsection{Principle
}
The core concept of the simultaneous fitting method is straightforward: since the circularity problem stems from the interdependence of correlation parameters and cosmological parameters, both should simply be treated as free parameters and determined simultaneously in a single fitting process. {Li et al. used a global fitting procedure to infer the relation coefficients and cosmological parameters jointly~\cite{ref40}.}\par
{In a simultaneous fit, the parameters of a GRB relation enter the likelihood alongside the cosmological parameters. For example, Li et al. fitted the coefficients $A$ and $C$ of the Ghirlanda relation $E_\gamma\propto C E_{\rm peak}^A$~\cite{ref40}. In an Amati fit the corresponding nuisance parameters include the intercept $a$, slope $b$ and intrinsic scatter $\sigma_{\rm int}$~\cite{ref34}. At each step of a Markov chain Monte Carlo analysis, the trial cosmology supplies the distances used to evaluate the relation. Combining the GRB likelihood with external observations can help constrain parameters such as $\Omega_{m,0}$ and $w$. This procedure avoids pre-calibrating the coefficients in a single fiducial cosmology. The posterior remains conditional on the chosen expansion model, likelihood and priors.}\par
This joint likelihood avoids fixing the correlation parameters using one cosmology before testing that same cosmology~\cite{ref40}.\par
\subsubsection{Application of the Method}
Since its introduction, the simultaneous fitting method has been widely applied to studies of various GRB correlations and different cosmological models. {Li et al. (2008) presented an early implementation of this method~\cite{ref40}.} {Using the Ghirlanda relation, they fitted 27 GRBs with SNe Ia, WMAP and SDSS data in four configurations: $\Lambda$CDM, flat and non-flat versions of their parameterization I, and flat parameterization II~\cite{ref40}.} {For the combined CMB + LSS + SNe + GRB fits, the posterior means of the correlation parameters were approximately $A=1.53\pm0.08$, with $C$ ranging from 0.94 to 0.98~\cite{ref40}.} {This comparison illustrates the parameter stability across the model configurations tested.}\par
{Khadka and Ratra (2020) used 119 GRBs spanning $0.3399\leq z\leq8.2$ to fit the Amati coefficients and cosmological parameters jointly in six models, comprising flat and non-flat versions of $\Lambda$CDM, XCDM and $\phi$CDM~\cite{ref43}. The slope and intercept were compatible within their reported uncertainties across these models. This comparison tests coefficient stability with the same burst compilation. The subsequent A118 sample incorporates changes to the membership and quality cuts~\cite{ref34}, which must be taken into account when comparing its fitted parameters with those of the earlier compilation.}\par
Khadka et al. (2021) further extended their study to eight different GRB datasets, including three Amati correlation samples and five Combo correlation samples~\cite{ref34}. {They included the selected A118 compilation of 118 bursts.} {Using simultaneous fitting, they found that A118 yielded matter-density estimates compatible with BAO and $H(z)$ in the reported comparisons and had the smallest fitted intrinsic scatter among A118, A102 and A220~\cite{ref34}.}\par
{Cao et al. (2022) compared the two- and three-parameter Dainotti relations using simultaneous fits across six cosmological models~\cite{ref58}.} {The model-selection statistics favored the three-parameter relation for the samples studied. The cosmological comparison depends on the sample and external data combination.}
\subsubsection{Advantages and Disadvantages}
The core advantage of the simultaneous fitting method lies in its logical consistency: {it avoids fixing relation coefficients under one fiducial cosmology before the joint fit}, thereby reducing the circularity associated with fixing the correlation parameters under a fiducial cosmology. Second, this method fully leverages the constraints inherent in the GRB data itself, while quantifying the uncertainties of both correlation parameters and cosmological parameters, thereby allowing joint propagation of the uncertainties represented in the adopted likelihood. Furthermore, the study by Khadka and Ratra (2020) demonstrates that this method can also be used to test whether the correlation itself is truly “normalizable”-{compatibility of the correlation parameters across the models tested provides evidence of their stability within that model set~\cite{ref43}}.\par
However, this method also has obvious limitations. It relies entirely on data to determine the correlation parameters, thus placing high demands on the quality and quantity of the GRB sample when the sample is insufficient, the high dimensionality of the parameter space may lead to difficulties in converging the posterior distribution or result in overly weak constraints.\par
\subsection{Low-Redshift Calibration}
\subsubsection{Principle}
The low-redshift calibration method is based on a simple cosmological principle: at the same redshift, the luminosity distance of celestial objects should be the same regardless of the cosmological model. Therefore, if the luminosity distance at low redshifts can be obtained through other independent means, the GRB correlation can be calibrated without presupposing a specific cosmological model.\par 
Type Ia supernovae (SNe Ia) are the most natural calibrators for this method. {The standardized SNe Ia distance moduli can be reconstructed without fixing a particular background expansion law for the interpolation, conditional on their calibration and standardization~\cite{ref45}.} {Interpolating or reconstructing these distances at the redshifts of nearby GRBs allows the GRB relation coefficients to be calibrated empirically within the supernova redshift range.} {The calibrated coefficients can be applied to high-redshift bursts to construct an extended Hubble diagram under assumptions about the evolution of the relation~\cite{ref45}.}\par
\subsubsection{Interpolation Methods}
Interpolation is the most straightforward method for low-redshift calibration. Liang et al. (2008) proposed this method~\cite{ref45}. The core steps are as follows: using the Hubble diagram for Type Ia supernovae (where the distance modulus $\mu$ is a function of redshift z), linear interpolation (or other interpolation methods) is employed to obtain the distance modulus of a GRB {within the redshift range of the calibration observations~\cite{ref45}}. {The standardized SNe Ia distance moduli used for this interpolation can be obtained without fixing a particular background expansion law. They remain dependent on the light-curve standardization, distance-scale calibration, host-galaxy corrections, extinction treatment, and sample selection, and the calibrated GRB distances inherit these dependencies~\cite{refScolnic2018,refBrout2022}.}\par
The advantage of the interpolation method lies in its simplicity and intuitive computation. However, its limitations are also evident: this method is quite sensitive to the density of the Type Ia supernova sample in redshift space-- if a GRB is located in a region where Type Ia supernova data are sparse, the uncertainty of the interpolation will increase significantly. Furthermore, the interpolation method inherently assumes that the distance modulus of Type Ia supernovae varies smoothly across redshift space; this assumption may introduce systematic biases in regions with insufficient data coverage.\par
\subsubsection{Gaussian Process Method}
{Gaussian processes (GPs) provide a flexible alternative to interpolation.} {A GP provides a conditional posterior mean and covariance for the reconstructed function given the input data, kernel and hyperparameters~\cite{ref140}. This has been applied to supernova-based GRB calibration~\cite{ref46}.}\par
{Liang et al. (2022) used GPs to reconstruct the luminosity-distance relation from the Pantheon SNe Ia sample (1,048 events) and calibrated the Amati relation~\cite{ref46}.} {They examined the Amati-correlated GRB compilations, including A118 and A220; the sample definitions and selection procedures are discussed by Khadka et al.~\cite{ref34}.} {For the 98 GRBs in the A118 sample with $1.4<z\leq8.2$ combined with OHD, the flat $\Lambda$CDM fit gave $\Omega_{m,0}=0.346^{+0.048}_{-0.069}$ and $H_0=67.7\pm2.9~\mathrm{km\,s^{-1}\,Mpc^{-1}}$~\cite{ref46}.}\par
{The GP reconstruction provides a conditional covariance matrix under the adopted kernel and hyperparameters, allowing propagation of the corresponding reconstruction uncertainty~\cite{ref140}.} {In a GRB application such as the Pantheon reconstruction of \mbox{Liang et al.~\cite{ref46}}, distances evaluated at different burst redshifts can share information from the same supernovae. Propagating this dependence requires the off-diagonal entries of the reconstruction covariance. Uncertainty usually increases in sparsely sampled regions, particularly outside the training range.} However, the computational results of the GP method are somewhat dependent on the choice of kernel; different kernels may lead to slightly different reconstruction results.\par
\subsubsection{Cosmological Parameter Expansion Method}
The cosmological parameter expansion method provides another model-independent calibration approach. The core idea of this method is to make no specific assumptions about cosmological models (such as $\Lambda$CDM or $w$CDM), but rather to perform a Taylor expansion of the luminosity distance in redshift space, where the expansion coefficients are the so-called “cosmological parameters” such as the deceleration parameter $q_0$, the jerk parameter $j_0$, and the snap parameter $s_0$,among others~\cite{refVisser2004}.\par
{The cosmographic parameters can be constrained using SNe Ia distance data without directly choosing an equation-of-state parameterization. The constrained expansion can then be used to calculate GRB luminosity distances for calibration over a redshift interval where the truncated series is appropriate.} {The advantage of this approach is that it describes kinematic properties of the expansion history through a specified expansion variable and order rather than fixing a parametric form of the dark-energy equation of state.} {However, the conventional Taylor expansion in $z$ is restricted by its convergence properties, particularly near and beyond $z=1$. Higher-order terms and alternative variables such as $y=z/(1+z)$ affect extrapolation to GRB redshifts and should be considered when applying cosmographic calibration~\cite{refCattoen2007}.}\par
\subsubsection{Advantages and Disadvantages}
{At the same redshift, supernova distances provide empirical calibration for GRBs conditional on the adopted distance relation and supernova standardization~\cite{ref45}.} Furthermore, this method fully leverages the advantage of SNe Ia as a well-established standard candle, grounding GRB calibration on a thoroughly validated observational foundation.\par
{Applying a low-redshift calibration at higher redshifts assumes that the relation is stable or that its evolution has been modeled. A second consideration arises when the same SNe Ia supply interpolated distances~\cite{ref45} and subsequently enter the cosmological likelihood. The shared observations correlate the supernova and GRB distances. \mbox{Liang et al}. excluded the supernovae used in calibration from the subsequent supernova fit~\cite{LiangShared}. A joint analysis that retains the shared observations must account for their covariance.}\par
\subsection{OHD/CCH Calibration}
\subsubsection{Principle}
The principle of the OHD/CCH calibration method is similar to that of the low-redshift SNe Ia calibration, but the calibrator is replaced from SNe Ia to observational Hubble data (OHD), which is primarily obtained through the cosmic chronometer (CCH) method. {The cosmic-chronometer method infers $H(z)=-(1+z)^{-1}dz/dt$ from differential ages of passively evolving galaxies~\cite{ref144,ref146,ref147}.} {These estimates rely on stellar-population models and galaxy selection while avoiding a specified dark-energy parameterization. Conversion of $H(z)$ to a luminosity distance additionally requires a geometric prescription.}\par
{For a spatially flat FLRW geometry, the luminosity distance inferred from a reconstructed expansion history is
\begin{equation}
  d_L(z)=c(1+z)\int_0^z \frac{\mathrm{d}z'}{H(z')}.
  \label{eq:dl_flat_cch}
\end{equation}
The reconstruction of \(H(z)\) can be performed without a specified dark-energy parameterization. Equation~\eqref{eq:dl_flat_cch} uses spatial flatness in the conversion to distance. If curvature
is allowed to vary at calibration, the transverse distance must be evaluated using the corresponding curved FLRW geometry.}\par
\subsubsection{Bézier Parametrization Method}
{B\'ezier parametrization has been used in OHD-based GRB calibration~\cite{ref41,ref44}.} Its core idea is to fit Bézier polynomial curves to the OHD data points to obtain a smooth $H(z)$ function~\cite{ref44}. {The polynomial form fits the expansion history without imposing a specific dark-energy parameterization~\cite{ref41,ref44}; numerical performance depends on polynomial order and input coverage.}\par
{Amati et al. (2019) proposed using B\'ezier-parametrized OHD for GRB calibration~\cite{ref41}.} They constructed a Hubble diagram containing 193 GRBs and used the calibrated GRBs to constrain cosmological parameters. {Luongo and Muccino subsequently investigated machine-learning-assisted reconstruction and calibration of GRB relations~\cite{refn1}.} {The precision of the intermediate-redshift calibration and its cosmological constraints depends on the input OHD and GRB selection, and requires a comparison at matched model and data~conditions.}\par
The advantage of the Bézier method lies in its simplicity and computational efficiency. However, its limitations include the fact that the quality of the Bézier curve fit depends on the choice of the polynomial order—an order that is too low may fail to capture the true structure of the OHD, while an order that is too high may lead to overfitting. {Correlations between the OHD points and between the fitted polynomial coefficients should be propagated when estimating uncertainties in the reconstructed distances.}\par
\subsubsection{Gaussian Process Method}
{GP reconstruction can also be used to reconstruct $H(z)$ from observational expansion-rate data~\cite{ref139}.} {Li et al. (2023) reconstructed the expansion history using OHD to calibrate the Amati relation and infer cosmological parameters~\cite{ref139}.} {The fitted relation depends on the calibration and geometric conversion; a comparison with SNe Ia calibration should use matched GRB samples and cosmological models.}\par
The advantages of the GP method in OHD calibration are similar to those in SNe Ia calibration: it can fully utilize all information in the data, provide a complete covariance structure, and is less sensitive to sparse regions in the data. Its limitations also lie in its dependence on the choice of kernel functions and its relatively high \mbox{computational~complexity}.\par
{In OHD-based calibration, an artificial neural network (ANN) can reconstruct a continuous \(H(z)\) curve from discrete measurements. The reconstructed expansion history is then converted into luminosity distances under the adopted geometric assumptions and used to calibrate a GRB relation~\cite{ref88}.}\par
\subsubsection{Advantages and Disadvantages}
{Cosmic chronometers estimate $H(z)$ from differential galaxy ages without using the supernova distance ladder. The useful redshift range for GRB calibration depends on the coverage and precision of the adopted measurements. Li et al. assembled 32 observational $H(z)$ measurements, of which 28 entered the Gaussian-process reconstruction up to $z=1.4$. They used the reconstructed distances to calibrate the Amati relation with 20 low-redshift bursts from A118~\cite{ref139}. This distinction between the available expansion-rate data and the calibration subset is important when estimating reconstruction uncertainties.}\par
However, this method also has significant limitations. First, the current OHD sample size remains limited (approximately 30–40 data points) and is primarily concentrated in the redshift range z < 2, resulting in high reconstruction uncertainty in sparsely populated regions. Second, the CCH method itself relies on assumptions regarding stellar population synthesis models; different models may yield slightly different values for $H(z)$, and this systematic error may be carried over into the GRB calibration. Finally, similar to low-redshift SNe Ia calibration, OHD calibration also assumes that GRB correlations do not evolve with redshift-- the validity of this assumption requires further testing.\par
\subsection{Machine Learning Methods}
{Machine learning can support each of the three calibration strategies. In externally calibrated analyses, a regressor can estimate apparent magnitude, luminosity distance or expansion rate as a function of redshift. The fitted function, its training range and the treatment of measurement errors determine which distances enter the GRB calibration. Once these distances have been reconstructed, the analysis may still adopt a specified Amati or Dainotti relation. The freedom in the reconstruction and the assumed form of the burst correlation are therefore separate choices. Machine learning also has applications to redshift estimation and light-curve reconstruction, discussed in Section \ref{section 7.3}.}
\subsubsection{K-Nearest Neighbors and Random Forests}
K-nearest neighbors (KNN) and Random Forests (RF) were among the first Machine Learning algorithms to be systematically applied in GRB cosmology. The principle of KNN is straightforward: to predict a redshift or distance modulus, the algorithm identifies the $k$ most similar samples in the training data and uses their mean as the prediction. RF produces predictions by combining a large ensemble of decision trees through voting or averaging, with an inherent resistance to overfitting as a key advantage.\par
{{Zhang et al. (2025)}~\cite{ref15}
 trained KNN and RF regressors to reconstruct the apparent-magnitude--redshift relation from Pantheon+. {The full Pantheon+ compilation contains 1701 supernova light curves}~\cite{refBrout2022}. Removing a duplicate entry for GRB~051109A from A220 left 219 distinct GRBs. Of these, the 37 bursts at $z<0.8$ calibrated the Amati relation. The authors combined the other 182 bursts with 32 $H(z)$ measurements in the cosmological fit and compared the resulting flat $\Lambda$CDM constraints with those from GP reconstruction~\cite{ref15}. The split at $z=0.8$ separates the calibration and cosmological GRB samples. The training and validation of the supernova regressors are separate steps.}\par
Luongo and Muccino (2021) adopted a somewhat different strategy. They used linear regression (LR), neural networks (NN), and RF to generate synthetic $H(z)$ data points statistically from OHD. The generated points were then combined with the observed OHD and fitted with a second-order Bézier polynomial to reconstruct $H(z)$, which was subsequently used to calibrate the Amati and Combo relations~\cite{refn1}. {They compared the calibrations obtained with these reconstruction approaches~\cite{refn1}. Comparisons depend on the redshift range and relation coefficients assessed.} {This reconstruction route uses OHD directly and inherits its data and geometric assumptions.}
\subsubsection{Artificial Neural Networks}
Artificial neural networks (ANNs) are the most widely used Machine Learning approach in GRB cosmology. Unlike KNN and RF, ANNs approximate complex functional mappings through multiple layers of nonlinear transformations, offering substantially greater representational flexibility than conventional parametric models.\par
{Huang et al. trained an ANN on Pantheon+ data to calibrate the Amati relation for A219. For the flat CPL fit to 140 GRBs at $z>1.4$ and 32 OHD measurements, the ANN row of their Table~3 gives $\Omega_{m,0}=0.317^{+0.082}_{-0.072}$, $h=0.652^{+0.053}_{-0.072}$, $w_0=-0.99^{+0.71}_{-0.45}$ and $w_a=-0.96\pm0.58$~\cite{ref87}, where $h=H_0/(100~\mathrm{km\,s^{-1}\,Mpc^{-1}})$. In a separate analysis, Huang et al. reconstructed $H(z)$ from OHD using an ANN with covariance information and a Kullback--Leibler term in the loss function. They calibrated the A219 and J220 samples and compared cosmological models using information criteria~\cite{ref88}.}\par
{Mukherjee et al. used ANNs to calibrate the two- and three-dimensional Dainotti relations for selected Platinum bursts~\cite{ref69}. Here the reconstructed distance enters the plateau luminosity and, in the three-dimensional relation, the prompt peak luminosity. The uncertainty in a single reconstructed distance is consequently shared by both luminosity terms for a given burst.}\par
\subsubsection{Bayesian Neural Networks}
{Bayesian neural networks (BNNs) assign prior distributions to network weights and infer their posterior distributions from the training data. Averaging predictions over those weights provides a distribution for the reconstructed observable. For GRB calibration this allows uncertainty in the learned mapping to be propagated into distances, subject to the network architecture, priors and measurement-error model.}\par
{Aurpa, Habib and Rani compared ANNs and BNNs in an OHD-based reconstruction of $H(z)$ for the Amati relation. They calibrated the A220 and J220 samples and obtained low-redshift coefficients compatible with earlier calibrations~\cite{refn2}. In a separate study, the same authors used BNNs to reconstruct luminosity distances from Pantheon+ and OHD for the two- and three-dimensional Dainotti relations. Their comparison of the Platinum and Narendra samples yielded tighter parameter constraints with Pantheon+ as the calibration dataset~\cite{ref47}. The choice of external observations thus affects the precision achieved with a given network method.}\par
\subsubsection{Deep Learning and Light-Curve Reconstruction}
Machine Learning applications have expanded from correlation calibration to light-curve reconstruction. Gaps in GRB afterglow observations, arising from satellite orbital visibility constraints, Earth occultation, and instrumental conditions, have long limited precise measurements of plateau parameters. {The Swift XRT online repository provides systematically processed light curves and related data products for these studies~\cite{ref134}.} Traditional approaches generally rely on parametric light-curve fitting, but such models have limited flexibility in describing complex light-curve morphologies.\par
{Gupta et al. investigated statistical and machine-learning methods for GRB afterglow light-curve reconstruction~\cite{refn3}.} {The methods examined include cubic smoothing splines (CSS), kernel ridge regression (KRR), ANNs and other flexible reconstruction models.} {Parameter-uncertainty reductions depend on the light-curve sample and method.} {CSS, KRR and ANN were reported to achieve zero outliers within the Good GRBs subset~\cite{refn3}.}\par
\subsubsection{Method Comparison and Applicability}
The strengths and limitations of Machine Learning in GRB cosmology can be assessed along several dimensions. In terms of representational capacity, KNN and RF have limited ability to capture high-dimensional nonlinear relationships, and their performance is sensitive to hyperparameters such as k in KNN and the number and depth of trees in RF. Nevertheless, they perform consistently in low-dimensional settings with moderate sample sizes. ANNs and BNNs offer substantially greater representational capacity and can learn complex nonlinear mappings automatically. Their black-box nature, however, reduces interpretability: the physical meaning of a correlation is difficult to extract directly from a trained network. For uncertainty quantification, assigning probability distributions to weights allows BNNs to provide more reliable uncertainty estimates than conventional ANNs, a crucial consideration for cosmological parameter inference. In terms of computational cost, KNN and RF generally train and generate predictions faster than ANNs and BNNs, which require extensive hyperparameter tuning and longer training times.\par
For practical applications in GRB cosmology, Machine Learning is particularly suitable in several situations. When correlations may exhibit redshift evolution or nonlinear features that parametric models fail to capture, ANNs and BNNs can approximate the underlying relationships more flexibly. When multiple sources of uncertainty must be treated systematically, the Bayesian framework of BNNs offers a natural approach. When light curves contain extensive observational gaps, deep learning can provide superior reconstruction performance compared with conventional parametric fits. Nevertheless, Machine Learning cannot fully replace traditional approaches. For high-signal-to-noise data, sufficiently large samples, and well-defined physical models, conventional methods such as GPs and Bézier parameterizations retain advantages in computational efficiency and interpretability.\par
\subsubsection{Advantages and Limitations}
{Neural networks can learn a nonlinear mapping without fixing a particular functional form for the GRB correlation. The architecture, regularization and training sample still influence the result. Validation on independent data helps quantify the sensitivity to these choices.} ANNs and BNNs are naturally suited to high-dimensional inputs, such as jointly incorporating $E_\mathrm{p,i}$, $T_{90}$, redshift, and spectral indices, opening new possibilities for exploring multiparameter correlations.\par
The limitations of Machine Learning are equally significant. First, performance depends strongly on the quality and quantity of the training data. High-quality training samples remain scarce in GRB cosmology, particularly low-redshift GRBs with reliable redshift measurements. Second, the black-box nature of ANNs and BNNs complicates physical interpretation. When Machine Learning calibrations differ from conventional results, it can be difficult to determine whether the discrepancy reflects improved performance or overfitting. Third, computational costs are generally higher than for traditional methods, particularly in global fits using Markov chain Monte Carlo (MCMC), where each parameter update requires network retraining or inference.\par
Finally, the reliability of extrapolating low-redshift calibrations to high redshift using Machine Learning has not yet been fully established. This is fundamentally the same issue as the assumption concerning redshift evolution encountered by all calibration approaches.\par
Overall, Machine Learning represents an important direction in the development of cosmological-model-independent calibration for GRB cosmology. It complements and extends conventional approaches beyond their existing capabilities. In practice, cross-validation against methods such as GPs and Bézier parameterizations provides an effective strategy for improving the reliability of the results.

\section{Application of Model-Independent Methods in Constraining Cosmological Parameters}\label{section 4}

\subsection{Constraints on \texorpdfstring{$\Lambda$}{Lambda}CDM Model Parameters}
{Section \ref{section 3} discusses simultaneous fitting, low-redshift calibration with SNe Ia and OHD/CCH calibration. Machine learning can support reconstruction within these approaches.} External calibration can reconstruct a GRB Hubble diagram without specifying a dark energy model, whereas simultaneous fitting constrains correlation and cosmological parameters within each tested model.\par
Among the many cosmological models, the flat $\Lambda$CDM model has consistently served as the “benchmark model” for testing any new cosmological probe due to its simplicity (requiring only two free parameters—the matter density parameter $\Omega_{m,0}$ and the Hubble constant $H_0$) and its high consistency with the vast majority of observational data. GRB cosmology is no exception-- nearly all model-independent studies first turn to the flat $\Lambda$CDM model to test whether GRB data can provide parameter constraints consistent with those from established probes such as SNe Ia, BAO, and the CMB. Agreement with established probes provides a useful consistency check, but does not by itself establish the absence of calibration or selection biases.\par
\subsubsection{Constraints on the Matter Density Parameter \texorpdfstring{$\Omega_{m,0}$}{Omegam,0}}
{Published matter-density constraints depend on the GRB sample, the calibration inputs, and the data entering the cosmological likelihood. Comparisons within the same model and analysis show what changes when GRBs are added to a given data set.}\par
{In flat \(\Lambda\)CDM, Khadka et al.\ obtained a \(2\sigma\) lower bound of \(\Omega_{m,0}>0.230\) from A118 alone. The BAO+\(H(z)\) fit yielded \(\Omega_{m,0}=0.299^{+0.015}_{-0.017}\), and the fit including
A118 yielded \(\Omega_{m,0}=0.300^{+0.015}_{-0.017}\). The reported uncertainty interval has the same width in the two fits that include BAO and \(H(z)\)~\cite{ref34}.}\par
{Liu et al.\ used Pantheon supernovae to calibrate the improved Amati relation. In flat \(\Lambda\)CDM, the calibrated A220 Hubble diagram gave \(\Omega_{m,0}=0.308^{+0.066}_{-0.230}\) at 68\% confidence~\cite{ref35}. Xie et al.\ used Pantheon+ for the Amati calibration. Their joint fit of 182 GRBs from J221 at \(0.8\le z\le8.2\) and 32 \(H(z)\) measurements gave \(\Omega_{m,0}=0.348^{+0.048}_{-0.066}\) in flat \(\Lambda\)CDM~\cite{ref14}.}\par
{For the 3D X-ray Dainotti analysis of Dainotti et al., the flat \(\Lambda\)CDM fit gave   \(\Omega_{m,0}=0.299\pm0.008\) from SNe Ia alone and \(\Omega_{m,0}=0.299\pm0.009\) from the full Platinum sample combined with SNe Ia~\cite{ref48}. The addition of Platinum bursts extends the redshift coverage of the distance data, while the matter-density uncertainty in this example is set mainly by the supernova data.}\par
\subsubsection{Constraints on the Hubble Constant \texorpdfstring{$H_0$}{H0}}
Compared to the constraints on $\Omega_{m,0}$, independently measuring $H_0$ from GRB data poses greater challenges. This is because in the expression for the GRB distance modulus $\mu(z)=25+5\log d_L(z)$, $d_L\propto H^{-1}_0$; therefore, the dependence of $\mu$ on $H_0$ is degenerate with its dependence on the absolute magnitude calibration—a dilemma that is essentially similar to the “distance ladder” problem in SNe Ia.\par
{The absolute normalization of a GRB correlation is degenerate with the distance scale. Xie et al. calibrated GRBs using Pantheon+ supernovae and fixed $h=0.7$ when fitting the calibrated GRB distances alone. In their joint GRB+$H(z)$ fits they allowed $h$ to vary~\cite{ref14}. The expansion-rate measurements supply information on the absolute scale. The GRB-only designation here refers to the data entering the final likelihood, with the supernova calibration retained.}\par
{A joint fit with observational \(H(z)\) data can constrain the absolute expansion scale. Xie et al.\ calibrated the Amati relation with Pantheon+ SNe Ia and jointly fitted the distances of 182 GRBs and 32 \(H(z)\) measurements. Their flat \(\Lambda\)CDM fit gave \(H_0=68.0\pm2.9~\mathrm{km\,s^{-1}\,Mpc^{-1}}\)~\cite{ref14}. Cao and Ratra reported the summary values \(H_0=69.8\pm1.3~\mathrm{km\,s^{-1}\,Mpc^{-1}}\) and \(\Omega_{m,0}=0.288\pm0.017\) from an analysis across six flat and non-flat cosmological models. Their data included Pantheon+ SNe Ia, BAO, \(H(z)\), quasar measurements, H\,II starburst galaxies, and Amati-correlated GRBs~\cite{refCR}.}\par
Different correlations yield varying constraints on $H_0$. {Liu et al. (2022) calibrated the standard and improved Amati relations using low-redshift Pantheon SNe Ia, and reported somewhat different inferred cosmological parameters~\cite{ref35}.} {For their sample, the improved relation yielded larger distance moduli than the standard relation at $z>1.4$~\cite{ref35}.} {The result illustrates the dependence of inferred high-redshift distances and expansion parameters on the assumed evolution form.}\par
\subsubsection{Comparison with Planck and SH0ES Results}
{Planck inferred \(H_0=67.4\pm0.5~\mathrm{km\,s^{-1}\,Mpc^{-1}}\) from CMB data in flat \(\Lambda\)CDM~\cite{ref148}, while SH0ES obtained \(H_0=73.04\pm1.04~\mathrm{km\,s^{-1}\,Mpc^{-1}}\) from the local distance ladder~\cite{ref149}. The central value from the flat \(\Lambda\)CDM fit of Xie et al.\ is closer to the Planck value. Its uncertainty reflects the joint GRB+\(H(z)\) fit after Pantheon+ calibration~\cite{ref14}.}\par
{{The GRB samples in Table}~\ref{tab:grb_data} {and the joint fits in Table}~\ref{tab:constraints_summary} show how burst distances extend the redshift coverage of joint analyses. Assessing the contribution of the bursts to a given parameter requires fits with and without the GRB data under the same cosmological model, priors, and external-data selection.}\par
\subsection{Constraints on the Equation of State of Dark Energy}\label{section 4.2}
In the previous section, we saw that model-independent GRB methods provide constraints on the two fundamental parameters of the flat $\Lambda$CDM model—the matter density $\Omega_{m,0}$ and the Hubble constant $H_0$-- that are broadly consistent with the Planck CMB data. However, the $\Lambda$CDM model is ultimately only the simplest hypothesis in the spectrum of dark energy theories—it assumes that dark energy is the cosmological constant $\Lambda$ in Einstein’s field equations of gravity, with an equation of state parameter $w=p/\rho$ strictly equal to -1 and unchanged over time.\par
{Two questions motivate alternatives to a constant vacuum energy. In the fine-tuning problem, a naive Planck-scale estimate of the vacuum energy density exceeds the inferred dark-energy density by roughly $10^{120}$, or 120 orders of magnitude~\cite{CarrollVacuum}. The coincidence problem concerns why the matter and dark-energy densities are comparable at the present epoch despite their different evolution. Recent DESI BAO analyses with CMB and supernova data have renewed interest in testing time-dependent equations of state~\cite{DESI}.}\par
Therefore, extending the analysis of GRB data from the $\Lambda$CDM model to more general dark energy models is not only a methodological extension but also a necessary step in testing the robustness of the $\Lambda$CDM model. Precise measurements of the equation-of-state parameter $w$ are directly related to our understanding of the nature of dark energy-- if $w$ is found to deviate from $-1$, it implies that dark energy may be some kind of dynamical scalar field (such as quintessence or phantom) rather than the cosmological constant; conversely, if $w$ consistently agrees with $-1$, the $\Lambda$CDM model will receive stronger support.\par
{Calibrated GRBs extend the Hubble diagram beyond the redshift range densely sampled by SNe Ia. Combining GRB and supernova distances provides a longer redshift baseline for testing the expansion histories predicted by different dark-energy models~\cite{ref6,refn113}.}\par
\subsubsection{\texorpdfstring{$w$}{w}CDM Model: Joint Constraints on \texorpdfstring{$\Omega_{m,0}$}{Omegam,0}, \texorpdfstring{$w$}{w}, and \texorpdfstring{$H_0$}{H0}}
The $w$CDM model is the simplest generalization of the $\Lambda$CDM model. It assumes that the dark energy equation of state parameter $w$ is constant but not necessarily equal to $-1$, with the corresponding Hubble parameter given by 
\begin{equation}
    H(z)=H_0\sqrt{\Omega_{m,0}(1+z)^3+(1-\Omega_{m,0})(1+z)^{3(1+w)}}.
\end{equation}
In a flat universe, the $w$CDM model contains three free parameters: $\Omega_{m,0}$, $w$, and $H_0$. Due to the degeneracy in the GRB distance modulus between $H_0$ and absolute magnitude calibration, using GRB data alone typically requires fixing $H_0$ or combining it with other~probes.\par
{{The Dainotti relation in
 $w$CDM.} Dainotti et al. calibrated the three-dimensional X-ray fundamental plane using the 50 Platinum GRBs. Their evolution-corrected fit has a vertical scatter of approximately $0.18$ dex~\cite{ref51}. In the comparison reported in their Table~5, 
 $\Omega_{m,0}=0.30$ and $H_0=70~\mathrm{km\,s^{-1}\,Mpc^{-1}}$ were fixed. SNe Ia and BAO gave $w=-1.017\pm0.014$. Adding the evolution-corrected GRBs gave $w=-1.017\pm0.015$~\cite{ref51}. Both estimates are compatible with $w=-1$ within $2\sigma$. The GRBs extend the redshift coverage to $z=5$ while leaving the central value unchanged and the uncertainty slightly~larger.}\par
Tracking the History of Dark Energy Using the Combo Relation. {Muccino et al. analyzed 174 GRBs with the Combo relation, combining prompt and afterglow observables to construct a Hubble diagram. They investigated $w(z)$ using both a Planck-based $H_0$ prior ($67.4\pm0.5~\mathrm{km\,s^{-1}\,Mpc^{-1}}$) and a SH0ES-based prior ($74.03\pm1.42~\mathrm{km\,s^{-1}\,Mpc^{-1}}$)~\cite{ref50}.} {For their redshift-binned analysis, they reported compatibility with $w=-1$ within $1\sigma$ at $z\lesssim1.2$ and possible deviations at the $2$--$4\sigma$ level in higher-redshift bins, depending on the bin and adopted prior~\cite{ref50}.} {These results illustrate the potential of GRB distances for testing the redshift dependence of the equation of state within a specified model and calibration.}\par
{{Forecasts for optical plateaus.} Dainotti et al. used simulated samples based on the two-dimensional X-ray and optical plateau relations to study $w$CDM and $w_0w_a$CDM~\cite{ref49}. For a target uncertainty of $\sigma_w\simeq0.47$ in $w$CDM, their forecasts require approximately 723 optical bursts when the correlation parameters are free, 80 when only the normalization is fixed and 66 when all correlation parameters are fixed~\cite{ref49}. The spread in these sample sizes illustrates how the assumed knowledge of the calibration affects the projected precision. In an observational application, uncertainty in the externally determined coefficients must also be propagated.}
\subsubsection{CPL Model: Constraints on \texorpdfstring{$w_0$}{w0} and \texorpdfstring{$w_a$}{wa}}
Although the $w$CDM model is simple, it assumes that the dark energy equation of state does not evolve with redshift—an assumption that itself is a proposition requiring verification. The CPL (Chevallier-Polarski-Linder) parameterization is {a widely used description of a redshift-dependent dark-energy equation of state}, and its form is given by $w(z)=w_0+w_a\frac{z}{1+z}$~\cite{refChevallier2001,refLinder2003}, where $w_0$ is the value of the dark energy equation of state in the present-day universe, and $w_a$ describes its evolution rate with redshift. When $w_a=0$, the CPL model reduces to the $w$CDM model; when $w_0=-1$ and $w_a=0$, it reduces to the $\Lambda$CDM model.\par
{CPL constraints from Xie et al. (2025). Xie et al. calibrated the Amati relation for the J221 GRB sample using Gaussian process reconstruction based on the Pantheon+ SNe Ia sample. Within the flat CPL model, the joint analysis of 182 GRBs at \(z\geq0.8\) and 32 OHD measurements yielded \(w_a=-1.42\pm0.87\), while the analysis using 131 GRBs at \(z\geq1.4\) and the same OHD measurements yielded \(w_a=-1.38^{+1.40}_{-0.68}\). For comparison, the OHD-only analysis yielded \(w_a=-1.46\pm0.87\). The first joint result differs from \(w_a=0\) by approximately \(1.63\sigma\), while the second includes \(w_a=0\) within its reported \(1\sigma\) interval. These comparisons illustrate how the inferred dark energy evolution depends on the redshift selection of the GRB sample and the external expansion-rate data~\cite{ref14}.} {Hong et al. anchored their neural-network distance reconstruction to Pantheon+ and SH0ES. They used the Amati sample for their main cosmological analysis. The Combo/C174 sample served as an exploratory check because its inferred matter density was inconsistent with external constraints~\cite{ref52}.}\par
Comparison of the CPL model with $\Lambda$CDM. {Information criteria can compare the fit quality and parameter count of the CPL and $\Lambda$CDM models.} {Xie et al. found that the BIC prefers flat $\Lambda$CDM over flat $w$CDM and CPL for the model set and GRB + OHD fits considered~\cite{ref14}.} {This preference depends on the data, parameter uncertainties, likelihood and model set.}\par
{The DESI DR2 analysis quantified the preference for $w_0w_a$CDM relative to $\Lambda$CDM using the change in the best-fit statistic $\Delta\chi^2_{\rm MAP}$. For DESI BAO combined with CMB data, the corresponding significance was approximately $3.1\sigma$. Adding Pantheon+, Union3 or DESY5 gave $2.8\sigma$, $3.8\sigma$ or $4.2\sigma$, respectively, with the preferred solutions in the region $w_0>-1$ and $w_a<0$~\cite{DESI}. The dependence on the supernova compilation motivates comparisons with distance measurements over a wider redshift range.}\par 
{Zhu et al. combined Fermi GRBs with DESI DR2 BAO and adopted a prior   $r_d=147.05\pm0.30$ Mpc on the sound horizon. Their marginal $1\sigma$ interval for $w$ in $w$CDM includes $-1$, and the corresponding interval for $w_a$ in CPL includes zero~\cite{ref60}. Assessing the full CPL point $(-1,0)$ requires the joint distribution. Model selection also depends on the criterion used. For example, Paliathanasis compared power-law non-coincident $f(Q)$ gravity with $\Lambda$CDM using supernovae without Cepheid calibration, OHD, DESI BAO and GRBs. Taking the extended model minus $\Lambda$CDM, the reported differences were $\Delta\mathrm{AIC}=-1.9$ and $\Delta\mathrm{BIC}=+3.7$~\cite{palia}. The AIC slightly favors the extension, whereas the BIC favors $\Lambda$CDM for this data combination.}
\subsubsection{The Role of GRB Data in Resolving Parameter Degeneracy}
A core challenge in constraining the dark energy equation of state is the degeneracy among parameters. In the $w$CDM model, the joint constraint on $\Omega_{m,0}$ and $w$ typically forms a “degeneracy curve”-- different ($\Omega_{m,0}$, $w$) combinations can yield nearly identical distance moduli. Breaking this degeneracy requires data covering a sufficiently wide redshift range.\par
{{Redshift coverage of calibrated GRBs.} GRB distances add high-redshift measurements to the Hubble diagram. For example, the calibrated sample of 182 GRBs used by Xie et al.\ spans \(0.8\leq z\leq8.2\)~\cite{ref14}. Its contribution to dark-energy constraints depends on the distance uncertainties and the model fitted to the joint data.}\par
{{Complementarity with the CMB.} The angular scale measured by the CMB constrains an integral of the expansion history to last scattering. Plateau distances sample the intervening redshift range. Dainotti et al. compared simulated GRB-only constraints with joint GRB and CMB constraints on $w$ in $w$CDM and on $(w_0,w_a)$ in the evolving model~\cite{ref49}. For each comparison the assumed calibration must be matched, whether the plateau coefficients are free, the normalization alone is fixed or the entire relation is fixed. Comparing these forecasts measures the effect of adding CMB information to a simulated GRB sample. The converse question requires a CMB-only baseline.}\par
{Larger GRB samples can support consistency tests of dark-energy models by extending distance measurements into redshift ranges sparsely sampled by SNe Ia. The contribution of these samples will depend on redshift completeness, the treatment of selection effects and redshift evolution, and the propagation of calibration uncertainties into the joint cosmological fit.}\par
\subsection{Cosmic Curvature Constraints}\label{section 4.3}
{The preceding sections discuss several fits that assume spatial flatness. This section considers fits in which the spatial curvature density parameter \(\Omega_k\) is allowed to vary. In the convention used here, \(\Omega_k>0\) corresponds to an open universe, \(\Omega_k=0\) to a spatially flat universe, and \(\Omega_k<0\) to a closed universe. In the FLRW expansion equation, the curvature contribution to \(H^2(z)/H_0^2\) is \(\Omega_k(1+z)^2\). For \(\Lambda\)CDM, the expansion rate is given by} 
\begin{equation}
    H(z)=H_0\sqrt{\Omega_{m,0}(1+z)^3+\Omega_k(1+z)^2+\Omega_{\Lambda}}.
\end{equation}
It is worth noting that the evolution of the curvature term with redshift lies between that of the matter term ($(1+z)^3$) and the cosmological constant term. This implies that the curvature effect is most pronounced in the intermediate redshift range ($z\sim1-3$) which happens to be the redshift range most thoroughly covered by GRB data. Therefore, GRBs possess a natural advantage in constraining cosmic curvature.\par
Precise measurements of curvature also have deeper cosmological implications. First, inflationary theories predict that the universe should be extremely flat ($|\Omega_k| \ll 1$); any significant deviation from zero curvature would impose strict constraints on inflationary models. Second, there is a complex degeneracy between the curvature parameter and the dark energy equation of state. A nonzero $\Omega_k$ may be misinterpreted as a signal of dynamical dark energy, and vice versa. Therefore, curvature measurements independent of the CMB are crucial for distinguishing between the two distinct physical origins of “cosmic non-flatness” and “dynamical dark energy.”
\subsubsection{Testing Non-Flat Universe Models}
Extending the analysis of GRB data from flat universe models to non-flat models provides a direct means of testing the geometric properties of the universe. This extension is relatively straightforward methodologically-- it simply requires adding a curvature term $(1+z)^2$ to the Hubble parameter and modifying the expression for luminosity distance accordingly:

\begin{equation}
    d_L(z) = \frac{c(1+z)}{H_0\sqrt{|\Omega_k|}} 
\begin{cases} 
\sinh \left( \sqrt{|\Omega_k|} \int_0^z \frac{dz'}{E(z')} \right), & \Omega_k > 0, \\[10pt]
\sin \left( \sqrt{|\Omega_k|} \int_0^z \frac{dz'}{E(z')} \right), & \Omega_k < 0,
\end{cases}
\end{equation}
where $E(z)=\sqrt{\Omega_{m,0}(1+z)^3+\Omega_k(1+z)^2+\Omega_{\Lambda}}$. However, in practice, the parameter space of non-flat models gains an additional dimension ($\Omega_k$), which places higher demands on the constraining power of GRB data.\par
Cao et al.\ fitted the 3D Dainotti relation and the cosmological parameters simultaneously for the LGRB145 sample. The luminosity distances entering the relation were evaluated at each trial cosmology. In the non-flat \(\Lambda\)CDM analysis, curvature varied in the same fit as the relation parameters~\cite{ref58}.\par
Tian et al.\ reconstructed \(H(z)\) from OHD and used the spatially flat distance conversion in their calibration (Equation (14) of Ref.~\cite{ref26}). They subsequently fitted both flat and non-flat \(\Lambda\)CDM models to the calibrated radio GRB distances. The non-flat likelihood varied the cosmological curvature while using the distances from the flat calibration.\par
Luongo and Muccino used OHD and BAO to reconstruct distances for the Amati calibration with B\'ezier curves. Their reconstruction allowed geometric information to enter through the BAO and OHD data without fixing \(\Omega_k=0\) in the distance conversion. They then compared cosmological fits with fixed and free curvature~\cite{ref44}.\par
\begin{figure}[htbp]

  \includegraphics[width=\textwidth,height=0.4\textheight,keepaspectratio,page=1]{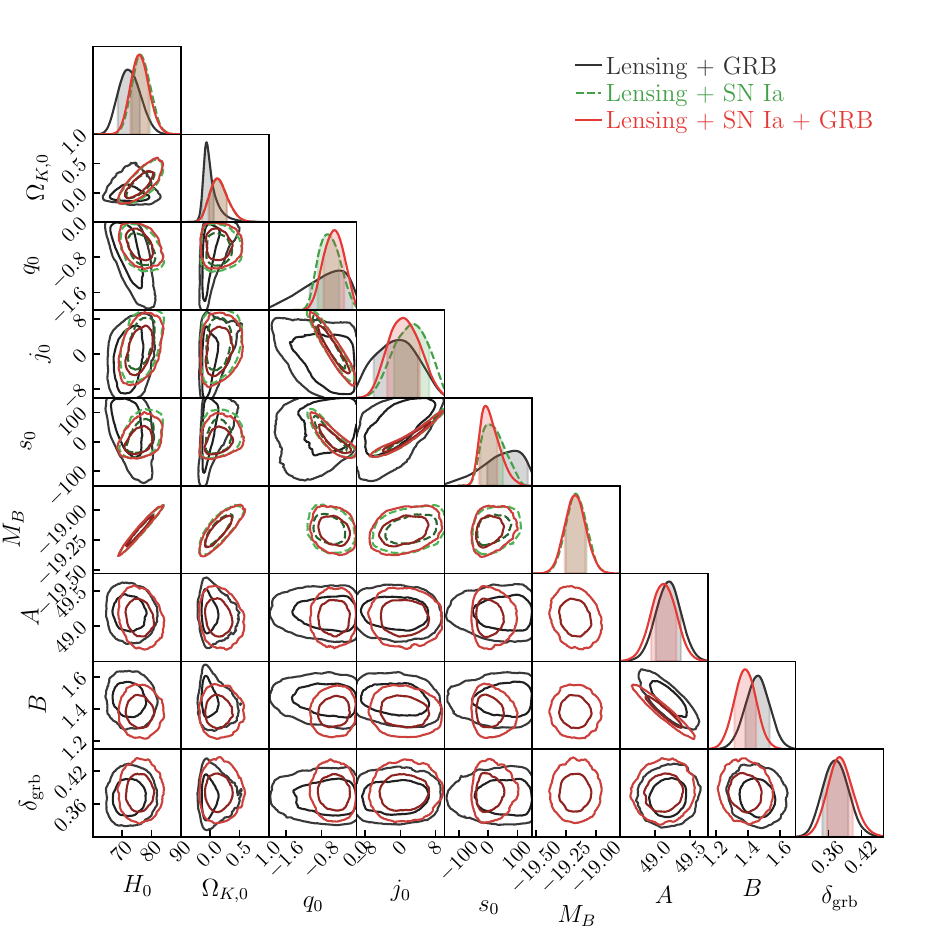}
  \\[1ex]
  \includegraphics[width=\textwidth,height=0.4\textheight,keepaspectratio,page=1]{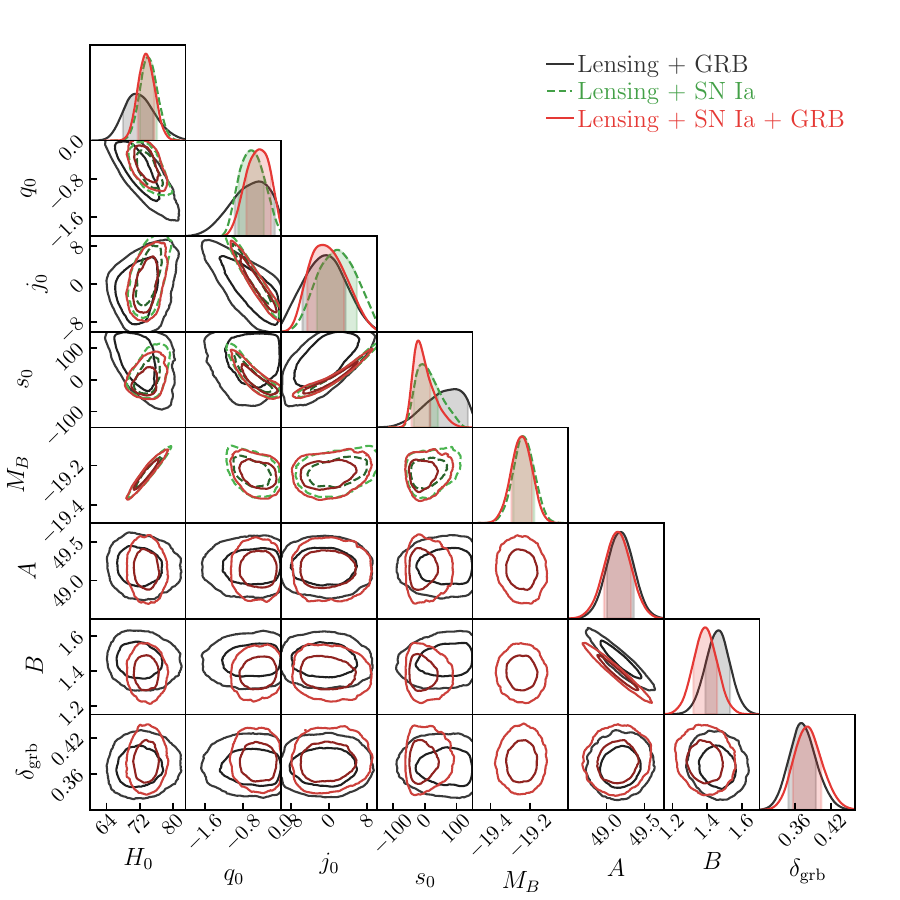}
  \caption{Marginalized posterior distributions from time-delay lenses combined with {GRBs (solid black), SNe Ia (dashed green), or both (red)}~\cite{ref55}. {The shaded areas under the diagonal curves show one-dimensional posterior densities. The off-diagonal contours enclose regions of joint posterior probability.}
 The upper panel allows spatial curvature to vary in FLRW cosmography. The lower panel fixes $\Omega_{k,0}=0$.}
  \label{fig:two_vertical}
\end{figure}

 
{Du et al.\ combined time-delay lenses with 193 long GRBs in FLRW cosmography. They evaluated the Amati likelihood using the observed burst quantities and the trial luminosity distance, allowing curvature to enter the distance sum rule~\cite{ref55}.} Their lensing+GRB fit with free curvature gave \(H_0=71.5^{+4.4}_{-3.0}\,\mathrm{km\,s^{-1}\,Mpc^{-1}}\)
and \(\Omega_{k,0}=-0.07^{+0.13}_{-0.06}\)~\cite{ref55}. Figure~\ref{fig:two_vertical} compares three combinations of lensing, GRB, and SN Ia data, with curvature free in the upper panel and fixed to zero in the lower panel.\par

{Shen and Zou (2025)} explored a novel method—using the dust scattering ring of GRB 221009A to measure cosmic curvature~\cite{ref53}. They derived the relationship between the scattering angle and time delay in a non-flat universe and attempted to constrain cosmological parameters by comparing predictions from a parametric model with observational data~\cite{ref53}. {The small geometric scale of this observed scattering system limits its sensitivity to cosmic curvature, as noted by the authors~\cite{ref53}.}\par

\subsubsection{Joint Constraints from GRBs, BAOs, and SNe Ia}
As mentioned earlier, GRB data alone are often insufficient for constraining non-flat cosmological models—a limitation stemming from the still-limited statistical sample size of GRBs and the fact that the intrinsic scatter of GRB correlations is far greater than that of more established standard candles such as Type Ia supernovae. Therefore, combining GRB data with probes such as BAOs and Type Ia supernovae has become an effective approach for obtaining meaningful curvature constraints.\par

{For the two-dimensional radio \(L\)--\(T\) relation in flat \(\Lambda\)CDM, Tian et al.\ obtained \(\Omega_{m,0}=0.527\pm0.280\) from GRBs alone, \(0.285\pm0.008\) from GRBs combined with SNe Ia, and \(0.297\pm0.006\) after also including the CMB shift parameter (Table 4 of Ref.~\cite{ref26}). This sequence shows how the constraint changes as external data are added to the radio GRB likelihood. Quantifying the gain from the GRBs would require the corresponding external-data-only fit under the same model and priors.}\par
{Luongo and Muccino fitted B\'ezier polynomials to measurements with uncertainties, reconstructing the expansion and distance information used to calibrate the Amati relation~\cite{ref44}. The fitted curves need not pass through each data point. Their subsequent fits compared fixed and free spatial curvature and examined how the BAO scale, $H_0$ and $d_L(z)$ enter the inference of $\Omega_{k,0}$~\cite{ref44}. The resulting curvature constraints are conditional on the OHD and BAO reconstruction. Across these studies, the geometric assumptions used to construct the distances and the curvature freedom of the final likelihood both matter for interpreting the posterior.}\par
{Cao and Ratra fitted six spatially flat and non-flat cosmological models to a compilation that included GRBs and multiple external probes. The combined compilation yielded at most mild evidence for non-zero spatial curvature~\cite{refCR}. The curvature inference therefore applies to the full data combination and the model used in each fit.}\par
{In the distance-sum-rule analysis of Du et al., GRB distances extend the redshift range of a joint fit with time-delay lenses and Type Ia supernovae. The potential gain in curvature precision from larger GRB samples depends on their distance uncertainties and on how the distances are calibrated~\cite{ref55}.}\par
{The curvature fits reviewed here differ in their calibration geometry and in the external observations entering the likelihood. Both choices affect how the resulting curvature constraints can be interpreted.} The differences in performance of various GRB correlations (the X-ray 3D Dainotti relation and the radio 2D Dainotti relation show different statistical performance) in non-flat models remind us that the choice of correlation and the quality of the sample have a significant impact on the reliability of curvature constraints. At the same time, the exploration of new methods, such as the dust scattering ring in GRB 221009A, {provides a different geometric observable, with little curvature sensitivity at the scale of the GRB 221009A observation~\cite{ref53}}. In the future, as the GRB sample continues to expand and correlation calibration methods are further optimized, GRBs are expected to play an increasingly important role in the precise determination of cosmic curvature—this is not only a crucial test of inflationary theory’s predictions but also an important basis for distinguishing between different dark energy models.\par
\subsection{Model Comparison and Information Criteria}
In the previous three sections, we examined the ability of GRB model-independent methods to constrain the fundamental parameters of the $\Lambda$CDM model, the dark energy equation of state, and cosmic curvature, respectively. However, parameter estimation is only one aspect of cosmological data analysis—another equally important question is: among multiple competing models, which one is best supported by the data? For example, the $w$CDM model (with three free parameters) always yields a smaller $\chi^2$ value than the $\Lambda$CDM model (with two free parameters), because more free parameters grant the model greater flexibility in fitting the data. But does this improvement in goodness of fit stem from the model actually providing a better description of physical reality, or is it merely the result of “overfitting”-- that is, using additional parameters to fit the noise in the data? This is precisely the question that model comparison seeks to answer.\par
Information criteria provide a systematic solution to this problem. By imposing a “penalty term” on the model’s goodness of fit, they balance model complexity with fitting ability, thereby seeking the optimal trade-off between “good fit” and “model parsimony.” In GRB cosmology, the three most commonly used information criteria are:\par
Akaike Information Criterion (AIC), proposed by Akaike, is defined as
\begin{equation}
    \mathrm{AIC}=\chi^2+2k,
\end{equation}
{Here $k$ is the number of fitted parameters. The general definition is $\mathrm{AIC}=2k-2\ln\mathcal{L}_{\max}$; the equation above applies to a Gaussian likelihood with fixed covariance, up to a common additive constant~\cite{refAkaike1974}.} Based on information theory, the AIC aims to select the model that performs best in predicting future data. It imposes a relatively mild penalty on model complexity (the AIC increases by 2 for each additional parameter).\par
The Bayesian Information Criterion (BIC), proposed by Schwarz, is defined as
\begin{equation}
\mathrm{BIC}=k\ln N-2\ln{L},
\end{equation}
{Here $N$ is the number of data points and $L$ is the maximized likelihood~\cite{refSchwarz1978}.} The BIC imposes a stricter penalty for model complexity (the penalty term grows logarithmically with the sample size $N$); therefore, for large sample sizes, the BIC tends to select more parsimonious models.\par
The Deviance Information Criterion (DIC), proposed by Spiegelhalter et al., is a Bayesian generalization of the AIC and is particularly suitable for MCMC-based hierarchical model analysis~\cite{refDIC2002}. It is defined as
\begin{equation}
\mathrm{DIC}=\overline{D(\theta)}+p_{\mathrm{eff}},\qquad p_{\mathrm{eff}}=\overline{D(\theta)}-D(\overline{\theta}),
\end{equation}
{Here $D(\theta)=-2\ln\mathcal{L}(\theta)$ up to a common constant, the overbar denotes a posterior average, and $p_{\mathrm{eff}}$ is the effective number of parameters~\cite{refDIC2002}.} The DIC naturally accounts for parameter uncertainty within a Bayesian framework and is therefore widely used in MCMC-based cosmological analyses.\par
{In practical applications, each information criterion is compared across models fitted to the same observations. Here $\Delta\mathrm{IC}=\mathrm{IC}_{\rm model}-\mathrm{IC}_{\rm baseline}$.} {For BIC differences, approximate interpretations of the evidence strength are commonly associated with thresholds of 2, 6 and 10, under the assumptions relating the BIC difference to a log Bayes factor~\cite{refKassRaftery1995}. Other criteria have their own interpretation.}\par
\subsubsection{Application of Various Criteria in Model Selection}
In GRB cosmological research, information criteria have been widely applied across multiple levels, ranging from correlation selection to cosmological model comparisons.\par
Model comparisons for correlation selection. Cao et al. (2022) systematically compared the performance of 2D and 3D Dainotti fundamental plane relations across different GRB datasets~\cite{ref58}. Using the Platinum sample (50 GRBs) and two long-duration burst samples (LGRB95 and LGRB145), they simultaneously fitted correlation parameters and cosmological parameters in flat and non-flat $\Lambda$CDM models and calculated the AIC, BIC, and DIC values for each model~\cite{ref58}. Taking the flat $\Lambda$CDM model as an example, the AIC, BIC, and DIC values for the 3D Platinum sample were 51.72, 61.28, and 51.88, respectively, while the corresponding values for the 2D Platinum sample were 77.58, 85.23, and 79.28~\cite{ref58}. The differences between the two models-- $\Delta AIC=25.86$, $\Delta BIC=23.95$, and $\Delta DIC=27.40$~\cite{ref58}-- all far exceed the threshold of 10. Based on this, Cao et al. concluded that the 3D Dainotti correlation is “strongly favored” by the data, providing statistical support for using three-dimensional fundamental plane relations to constrain cosmology~\cite{ref58}.\par
Comparison of cosmological models. {Luongo and Muccino review applications of model selection to GRB cosmology~\cite{ref59}.} {For each criterion, differences between non-flat and reference models can quantify the trade-off between goodness of fit and model complexity under the same data and likelihood.} Similarly, in comparisons of dark energy models, AIC and BIC have been widely used to {compare relative support for} models such as $w$CDM and CPL relative to $\Lambda$CDM~\cite{ref60}. {For example, an analysis of the Fermi GRB and DESI DR2 BAO combination compared flat $\Lambda$CDM with dynamical and interacting dark-energy models using information criteria~\cite{ref60}.}\par
Comparison of Sample Selection and Form of the Correlation. For the Amati correlation itself, comparisons across different samples and calibration sources have also yielded interesting conclusions. {In an empirical comparison of relation forms, the model-selection result depends on the sampled bursts, low-redshift calibrator, and additional evolution parameters.} {Liu et al. (2022) proposed improved Amati relations using a Gaussian copula, and their BIC comparison mildly favored the simpler standard Amati relation in the configurations studied~\cite{refLiuCopula}.} This result reminds us that when introducing additional parameters to improve a correlation, we must use information criteria to test whether such improvements are truly statistically significant.\par
Other Applications. The application of information criteria extends far beyond the comparison of cosmological models. {Information criteria can also be applied to statistical descriptions of GRB populations and emission models. Such comparisons require the same observations and likelihood under each candidate model.} {This makes the methods useful in GRB astrophysics as well as cosmological model comparison.}\par
\subsubsection{Comparison of the \texorpdfstring{$\Lambda$}{Lambda}CDM Model with Other Models}
Based on a synthesis of multiple GRB cosmological studies, the $\Lambda$CDM model has consistently performed well in model comparisons, although there are subtle differences in the conclusions drawn by different information criteria.\par
{BIC comparisons of GRB cosmological fits.} {The BIC uses a penalty of $k\ln N$, so the balance of fit quality and complexity can depend on the size of the fitted sample.} {For a specific example, Alfano et al. compared cosmological models using GRB correlations with DESI BAO data~\cite{ref54}.} {Xie et al. (2025) found that the BIC favored flat $\Lambda$CDM over flat $w$CDM and CPL in their reported GRB + OHD comparison~\cite{ref14}.}\par
The results for AIC and DIC are more varied. For certain data combinations, the AIC may favor models with additional parameters. {For example, the results of the AIC and BIC can differ when a more flexible parameterization yields a modest improvement in the maximum likelihood.} {Their penalties differ, with $2k$ for AIC and $k\ln N$ for BIC; the preferred model depends on fit quality, parameter count and sample size.}\par
The impact of different GRB datasets. The results of model comparisons are also influenced by the choice of GRB dataset. {Khadka et al. found that the A118 sample yielded matter-density constraints compatible with $H(z)$ + BAO in the tested models, while the combined A220 sample yielded discrepant constraints in some models~\cite{ref34}.} This discrepancy implies that, in model comparisons, the quality and selection of datasets have a significant impact on the final conclusions—a model that is favored in one dataset may not hold true in another.\par
The Status of Dynamical Dark Energy Models. {Joint samples have been used to compare dynamical dark-energy models with $\Lambda$CDM.} {Zhu et al. compared models using Fermi GRBs and DESI DR2 BAO, with $\Lambda$CDM as a reference for the information criteria~\cite{ref60}.} {For the CPL model in their reported joint fit, the marginal interval of $w_a$ includes zero within the quoted $1\sigma$ uncertainty~\cite{ref60}.} {The corresponding $w$CDM marginal interval includes $w=-1$~\cite{ref60}.} {These parameter intervals and the information-criterion results characterize the tested models and data combination.}\par
In summary, information criteria provide an objective, quantitative framework for model selection in GRB cosmology. The AIC, BIC, and DIC evaluate models from different perspectives (predictive power, parsimony, and Bayesian posterior probability), and synthesizing their conclusions can provide a more comprehensive assessment of model preferences. The currently published analyses do not provide statistically decisive evidence against $\Lambda$CDM, but this conclusion depends on sample selection, calibration assumptions, and the external datasets included. However, the differences among various information criteria, inconsistencies across different datasets, and the potential dynamical dark energy signal implied by the DESI BAO data all remind us that the final confirmation (or falsification) of the $\Lambda$CDM model still requires larger, more precise future GRB samples and more refined statistical methods.\par

\section{GRB Rates and Star Formation as Tests of Calibration Assumptions}\label{section 5}

The unique advantages of GRBs as high-redshift probes have been detailed in \mbox{Section~\ref{section 1.2}} of this paper. {Building on this foundation, this section focuses on the application of GRBs to star formation rate (SFR) research. Early work proposed that long GRBs associated with massive-star collapse could trace cosmic star formation~\cite{ref61}, motivating observational estimates of their occurrence rate at different redshifts.} However, this relationship is far from a simple one-to-one correspondence. {Observations of the Swift satellite have motivated investigations of the apparent excess of long GRBs at high redshifts relative to the numbers expected for some SFR histories~\cite{ref62,ref63}.} {The efficiency of GRB production per unit of star formation can depend on the metallicity distribution of the host population~\cite{ref65}. For calibration, this raises a practical question. If the host population changes with redshift, does a low-redshift training sample represent the high-redshift bursts to which the relation is applied?}\par
{The association of some long GRBs with broad-lined Type Ic supernovae~\cite{ref99,ref100,ref5} links the burst rate to short-lived massive progenitors~\cite{ref61}. The observable rate depends both on the fraction of stars that produce bursts in a given metallicity environment~\cite{ref65} and on the probability that those bursts enter the sample. Petrosian et al. treated observational truncation in a Swift sample and found an excess at low redshift, with the inferred rate declining at high redshift in a manner similar to the SFR~\cite{ref126}. Their result illustrates the importance of specifying the selection function when comparing rate histories. GRB detections can reveal star formation in galaxies too faint for direct identification in a flux-limited survey~\cite{ref61}. Robertson and Ellis used GRBs and galaxy observations to study how the ratio of the burst rate to the SFR density evolves~\cite{ref63}.}\par
However, a growing body of observational evidence suggests that the GRB rate does not unbiasedly trace the SFR. {Kistler et al. (2008) constructed a sample of 36 luminous Swift GRBs in the redshift range $z=0$--4. In their comparison with the SFR they found approximately four times as many GRBs near $z=4$ as expected from the adopted SFR measurements~\cite{ref62}.} {This enhanced high-redshift GRB rate was subsequently investigated in other samples.} Robertson and Ellis (2012) compared the cumulative redshift distribution of GRBs with the SFR density of UV-selected galaxies using a sample of 112 GRBs {drawn from the Second Swift BAT GRB Catalog with a luminosity cut, including events with upper limits on redshift}. {They reported that the stronger evolutionary form $\Psi(z)\propto(1+z)^{1.5}$ was disfavored by their {redshift-distribution test}
 ($p<0.07$), whereas $\Psi(z)\propto(1+z)^{0.5}$ was compatible with their data~\cite{ref63}.} {The inferred high-redshift SFR depends on the adopted GRB efficiency and the UV luminosity-integration limit~\cite{ref63}. Evolution of jet opening angles can also influence the SFR inferred from the GRB rate~\cite{ref64}.} {Wei et al. (2014) studied the evolution of the Swift GRB rate relative to the SFR in the $\Lambda$CDM and $R_{\rm h}=ct$ models under the assumptions of their rate analysis~\cite{ref56}.} The physical origin of the discrepancy between the GRB rate and the SFR remains one of the most controversial issues in the field. The scientific community has proposed various mechanisms, but no consensus has yet been reached.\par
The evolution of metallicity is the most widely discussed explanation. Theoretical predictions suggest that long bursts tend to occur in low-metallicity environments-- low metallicity reduces mass loss by stars via stellar winds, thereby allowing massive stars to retain more angular momentum during collapse, and high angular momentum is considered a key condition for the production of relativistic jets and high-luminosity GRBs. Trenti et al. (2013) conducted a systematic study of the redshift evolution of the ratio of the GRB rate to the star formation rate (SFR) by combining a model of the evolution of the galactic luminosity function with a metal-abundance-dependent GRB formation efficiency~\cite{ref65}. They found that for $z\lesssim4$, $\epsilon(z)$ is primarily dominated by the metal-abundance evolution effect in the GRB formation efficiency~\cite{ref65}. {In their best-fitting model, the GRB rate} per unit stellar mass is approximately four times higher when $\log(Z/Z_{\odot})<-3$ than when $\log(Z/Z_{\odot})>0$~\cite{ref65}. {Wei et al. (2014) considered the relationship between the SFR and GRB rate in the presence of metallicity evolution when comparing the assumed cosmological models~\cite{ref56}.} {In their review, Chary et al. (2016) considered several possible explanations for the apparent enhancement of the GRB rate per unit SFR at high redshift. These included a preference for low-metallicity progenitors, a possible evolution of the stellar initial mass function, and incompleteness of galaxy surveys due to flux and surface-brightness limits or cosmic variance~\cite{ref66}.}\par
The evolution of the initial mass function (IMF) is another important theoretical explanation. {A top-heavy IMF would increase the fraction of high-mass stars per unit stellar mass and could contribute to an enhanced GRB rate per unit SFR~\cite{ref66}.} {An evolving IMF is one of the population assumptions that can be considered when modeling the GRB-to-SFR ratio.} {Other effects, including metal abundance and the coverage of galaxy surveys, can contribute to the same observed pattern~\cite{ref66}.} {In the model of Trenti et al., at $z>4$ most star formation takes place in low-metallicity hosts and the GRB production efficiency per unit stellar mass approaches saturation~\cite{ref65}.}\par
It is worth noting that the discrepancy between the GRB rate and the SFR may also stem in part from observational effects rather than intrinsic physics. {Robertson and Ellis (2012) examined the consistency of GRB-inferred high-redshift star formation with reionization constraints and stellar mass-density measurements. In their framework, the assumed GRB production efficiency and the integration limit of the galaxy ultraviolet luminosity function affect the SFR inferred from the redshift distribution of bursts~\cite{ref63}.} {This comparison motivates population models in which the GRB rate depends on the cosmic star formation history and possibly other redshift-dependent factors, including metallicity and progenitor formation efficiency~\cite{ref63,ref65}.} {Chary et al. reviewed further constraints from reionization observations, including the role of the escape fraction of ionizing photons and the effective clumping of the IGM. These quantities enter the conversion from an inferred star formation history to the ionization history and CMB optical depth~\cite{ref66}.} These constraints suggest that the consistency between GRB-inferred SFRs and reionization observations still requires more refined models to reconcile.\par
In summary, an in-depth exploration of the evolution of star formation rates and metallicity is not separate from the core issues of GRB cosmology, but is directly related to the reliability of model-independent methods. First, the preference of long bursts for low-metallicity environments implies that the intrinsic properties of high-redshift GRB populations may undergo systematic shifts due to cosmochemical evolution. This evolution, driven by the star-forming environment, is one of the primary physical sources of the “luminous-redshift evolution” discussed in Section \ref{section 2.3}. For model-independent methods that rely on low-redshift calibrations extrapolated to high redshifts, ignoring this evolutionary effect may lead to the misattribution of environmental biases as systematic errors in cosmological parameters, directly affecting the reliability of the normalization of the Amati and Dainotti relations at high redshifts.\par
Second, the quantitative characterization of the high-redshift GRB rate excess provides independent physical constraints for evaluating sample selection effects and the evolution of the luminosity function. This helps to more reasonably separate intrinsic evolution from observational biases in Efron-Petrosian et al. correction methods, thereby enhancing the purity of model-independent calibration.\par
{The star formation history supplies a population test of calibration at high redshift. A useful comparison predicts which bursts a survey would detect for an assumed star formation history, metallicity distribution and jet population. Applying the same flux, redshift and light-curve selection criteria to those predictions and the observed sample can help separate changes in burst incidence from shifts in the fitted correlation. The comparison is especially informative when a change in the redshift distribution is accompanied by a change in the distribution of plateau times or spectral peak energies. Those observables enter the calibration directly. This connection gives rate studies a specific role in assessing the transfer of low-redshift relations to the early Universe.}\par

\section{Recent Advances and Performance Comparisons of Model-Independent Methods}\label{section 6}
\subsection{Systematic Comparison of Different Calibration Methods}\label{section 6.1}
In Section \ref{section 3}, we introduced three conventional calibration routes plus Machine Learning as a flexible fourth toolkit. Over the past few years, each route has made significant progress while also revealing its own limitations. At the same time, emerging technologies such as Machine Learning are opening up new avenues for model-free calibration. A systematic comparison of these methods not only helps us understand the applicability limits of different calibration strategies but also points the way toward future methodological optimization. Building upon the technical framework introduced in Section \ref{section 3}, this section focuses on the differences in statistical performance of various methods when applied to real data, with a particular emphasis on how calibration sources (SNe Ia vs. OHD), fitting strategies (simultaneous vs. segmented), and data inputs (A118 vs. A220) lead to systematic discrepancies in the final cosmological constraints.\par
\subsubsection{Current Status of Each Method}
{Type Ia supernovae provide an empirical distance relation at redshifts shared with GRBs. Liang et al. (2008) used linear and cubic interpolation to calibrate seven GRB correlations and construct a Hubble diagram~\cite{ref45}. Liang et al. (2022) used a GP reconstruction of Pantheon distances in an application to the Amati relation~\cite{ref46}. A GP also supplies a conditional covariance matrix for the reconstructed values under the selected kernel and hyperparameters~\cite{ref140}. How that covariance enters a cosmological fit depends on the likelihood. Xie et al. calibrated J221 using Pantheon+ SNe Ia and combined 182 GRBs at $z\geq0.8$ with OHD to constrain cosmological models~\cite{ref14}.}\par
{GRB distances calibrated using SNe Ia share calibration information with those supernova observations.} {This dependence should be propagated in joint analyses through the covariance or a consistent calibration likelihood.} {The calibrated bursts extend the redshift range of the Hubble diagram; quantifying their contribution to the joint fit requires comparing with the external-data-only result under matched assumptions.}\par
OHD/CCH calibration has emerged as a rapidly developing alternative approach in recent years. {OHD/CCH calibration uses expansion-rate measurements obtained from galaxy differential ages~\cite{ref146,ref144,ref145}, as in the GRB analyses of Li et al.~\cite{ref139}.} {The OHD reconstruction can avoid specifying a dark-energy parameterization, although stellar-population models, galaxy-age estimates and correlated systematics affect the input measurements.} {Conversion from $H(z)$ to $d_L(z)$ additionally requires a geometric prescription.} Wang and Liang (2024) used GP to calibrate the Amati relation for the Fermi long-duration burst sample based on {the OHD compilation adopted in that analysis}~\cite{ref68}. {The GOLD compilation contains 123 GRBs ($z\leq5.6$) and the FULL compilation 151 GRBs ($z\leq8.2$). For high-redshift GOLD bursts ($z\geq1.4$) combined with Pantheon+ SNe Ia, Wang and Liang report $\Omega_{m,0}=0.354\pm0.018$ and $H_0=73.05\pm0.2~\mathrm{km\,s^{-1}\,Mpc^{-1}}$ in flat $\Lambda$CDM~\cite{ref68}.} {This precision pertains to the stated joint dataset and its calibration.}\par
Furthermore, the Bézier parameterization method has also been applied to model-independent reconstruction of OHD. {Amati et al. introduced GRB calibration using a B\'ezier representation of OHD~\cite{ref41}; subsequent applications include Luongo and Muccino and Alfano et al.~\cite{ref44,ref54}.} {Favale et al. selected 20 of the 50 Platinum GRBs within the chronometer calibration redshift range and applied GP-based reconstruction~\cite{ref71}.}\par
{Simultaneous fitting treats both parameter sets within a single likelihood.} {The correlation and cosmological parameters are inferred jointly, as in the examples of Li et al. and Khadka and Ratra~\cite{ref40,ref43}.} Cao and Ratra (2024) used the updated J220 GRB data (220 bursts) to simultaneously constrain the Amati correlation parameters and cosmological parameters across six flat and non-flat dark energy cosmological models~\cite{ref36}. {Their J220-only matter-density constraints differed from $H(z)$ + BAO by more than $2\sigma$ for flat and non-flat $\Lambda$CDM and $\phi$CDM~\cite{ref36}.} {This result distinguishes the stability of the relation coefficients from the external-data compatibility of the cosmological fit.}\par
In recent years, Machine Learning methods have increasingly been incorporated into these calibration strategies as flexible reconstruction tools. Artificial neural networks (ANNs) have been used to calibrate the Dainotti relation from the Pantheon+ SNe Ia sample~\cite{ref69}. {For ANN calibration, the choice of architecture, regularization and possible overfitting should be assessed.} Algorithms such as K-nearest neighbors (KNN) and random forests (RF) have also been used to model-independently calibrate the Amati relation using the Pantheon+ sample~\cite{ref15}. {These alternatives broaden the reconstruction tools available to GRB calibration.}\par
\subsubsection{Advantages, Disadvantages, and Scope of Application for Each Method}
{Supernova distances provide a densely sampled calibration over the low-redshift portion of the GRB Hubble diagram. Pantheon contains 1048 SNe Ia at $0.01<z<2.3$~\cite{refScolnic2018}. Pantheon+ contains 1701 light curves of 1550 distinct SNe Ia over $0.001\leq z\leq2.26$~\cite{refBrout2022}. A relation calibrated by interpolation within this range can be applied at higher burst redshifts~\cite{ref45}. The extrapolation may be biased if the relation evolves and that evolution is omitted from the fit. When supernovae are reused in the joint analysis, the shared calibration must also be accounted for~\cite{LiangShared}. Matched fits with and without the GRBs then indicate how much cosmological information is added by the extended redshift coverage.}\par
{An advantage of the OHD/CCH calibration is that the chronometer measurement does not require adopting a particular dark-energy parameterization or a supernova distance ladder~\cite{ref144,ref146,ref147}.} {The redshift range of the available OHD provides overlapping coverage with subsets of nearby GRBs; the actual calibration range and number of events depend on the dataset and study.} {CCH measurements estimate $H(z)$ directly from differential ages, with an additional geometric distance conversion required for GRB calibration.} {However, the limited number of OHD measurements in many studies (approximately 30--40 data points) can lead to substantial reconstruction uncertainties in sparsely populated regions. Stellar population synthesis models and correlated systematics contribute to the uncertainty in differential galaxy ages and the inferred expansion rate~\cite{refMoresco2020}.} {This calibration route is thus relevant for analyses that use expansion-rate information as the external calibrator and account for its measurement systematics and distance-conversion assumptions.}\par
{Simultaneous fitting avoids fixing the relation parameters before the cosmological fit and can infer both parameter sets in one likelihood~\cite{ref40,ref43}.} {Stability of the parameters can be assessed across the cosmological models tested, as illustrated by the J220 analysis~\cite{ref36}.} {GRB-only simultaneous fits can yield broad or one-sided constraints on cosmological parameters. External observations, such as $H(z)$ and BAO, can be used to compare or complement GRB-only estimates, as in Khadka and Ratra~\cite{ref43}.} Furthermore, this method implicitly assumes that the chosen form of the correlation (such as the linear form of the Amati relation) is correct-- if the correlation itself exhibits unmodeled redshift evolution or nonlinear features, the results of the simultaneous fitting may be biased.\par
{Machine-learning models provide flexible representations of nonlinear functions, with the reconstruction conditional on the adopted architecture and training data~\cite{ref69}.} {ANNs provide a reconstruction without specifying a GP kernel, while their hyperparameters and architecture affect the result.} However, Machine Learning methods also face interpretability issues due to their “black-box” nature and are relatively sensitive to the quality and quantity of training data. {Their usefulness depends on the training coverage, uncertainty calibration and independent validation.}\par
It is worth noting that the applicability of the above methods is also influenced by the type of GRB correlation. {The Amati and Dainotti relations have different observables and scatter definitions. Cao et al. compared two- and three-parameter plateau relations for matched samples~\cite{ref58}, while the distance-scatter conversion also depends on the fitted coefficients.} {Sample selection (for example A118 versus A220 or the selected Platinum compilation) influences the inferred correlation parameters and cosmological constraints~\cite{ref34,ref25}.}\par
In summary, the three mainstream calibration methods each have their own applicable scenarios and irreplaceable value; there is no simple hierarchy of superiority or inferiority among them, but rather they complement one another under different research objectives. SNe Ia calibration provides the highest precision but sacrifices independence; OHD calibration offers complete model-independence but is limited by sample size; meanwhile, simultaneous fitting provides the most self-consistent logical framework but is highly demanding in terms of data quality;Machine Learning methods represent the future direction of research. In practical research, researchers need to select the most appropriate calibration strategy based on the specific problem—whether the goal is precision, independence, or robustness to calibration assumptions—or enhance the reliability of results through cross-validation using multiple methods.\par
To provide a clear and intuitive overview, the core principles, primary advantages, and major limitations of these four mainstream model-independent calibration methods (simultaneous fitting, low-redshift SNe Ia calibration, OHD/CCH calibration, and Machine Learning) are systematically summarized and compared in Table~\ref{tab:grb_methods}.\par

\subsection{Comparison of Different GRB Samples}\label{section 6.2}
In the previous section, we compared the methodological differences among the three mainstream calibration methods. However, the choice of method is only one factor influencing the results of GRB cosmological constraints. Another equally critical factor is the quality and composition of the GRB sample itself. Over the past few years, with the continuous accumulation of data from satellites such as Swift and Fermi, researchers have constructed multiple GRB datasets based on different selection strategies. These samples exhibit significant differences in sample size, redshift coverage, data quality, and intrinsic scatter, which profoundly affect the reliability of cosmological constraints. Understanding these differences is not only a prerequisite for correctly interpreting different research results but also the foundation for constructing higher-quality GRB samples in the future.\par

\begin{table}[htbp]\centering\footnotesize\setlength{\tabcolsep}{3pt}

\caption{Calibration methods.}
\label{tab:grb_methods}

\begin{tabularx}{\linewidth}{LlLLL}
			\toprule

\textbf{Strategy or Tool} & \textbf{Data Requirements} & \textbf{Assumed \newline Cosmological \newline Model?} & \textbf{Main Advantages} & \textbf{Main Limitations} \\
\midrule
{Joint fitting} &
GRBs +  other probes &
{Specified cosmological model in each fit} &
Internally \newline consistent; \newline enables tests of \newline standardizability &
{Weak GRB-only constraints and many free parameters} \\\midrule
Low-redshift SNe Ia calibration &
SNe Ia +  GRBs &
{Inherits the SN distance scale and calibration assumptions} &
High precision; well-established calibrators &
{Shared SN data and extrapolation to higher redshift} \\\midrule
OHD/CCH calibration &
OHD +  GRBs &
{FLRW geometry and curvature \newline prescription for distance \newline conversion} &
{Reconstructs \(H(z)\) without a \newline specified dark-energy parameterization} &
{Limited OHD \newline redshift coverage} \\\midrule
Machine Learning &
{Training data} &
{Depends on training targets and distance reconstruction} &
Flexible; \newline accommodates nonlinearity &
Black-box nature; requires large samples \\
\bottomrule
\end{tabularx}

\end{table}

\subsubsection{A118 vs. A220 vs. J220 vs. Platinum Samples}
The labels A118, A220, and J220 refer to different catalogue definitions. The quoted event numbers may differ between studies because of redshift cuts, quality cuts, detector coverage, and the removal of bursts with incomplete spectral information.
{The A118 sample was identified in comparisons of Amati-correlated GRB datasets as a selected compilation suitable for the cosmological analysis considered by Khadka et al.} {It comprises 118 GRBs spanning $0.3399\leq z\leq8.2$~\cite{ref34}.} {The authors excluded GRB~020127 because of its unreliable redshift. In the Fermi subset they excluded GRB~090510 on the basis of its short-burst classification}~\cite{ref34}. {It includes 25 Fermi GRBs with spectral fits identified as multicomponent models; for the remaining 93 bursts the fitting-model information was not specified in that comparison. For the A102 events the reported spectral parameters came from Band fits~\cite{ref34}.} {The fitted Amati relation for A118 exhibits smaller intrinsic scatter than the relations fitted to A102 and their union, A220, under the model configurations studied~\cite{ref34}.} {This is a sample-specific comparison that also considers how the GRB-only cosmological fits compare to the external $H(z)$ + BAO constraints.}\par
The A102 sample, together with A118, constitutes the larger A220 sample. A102 contains 102 long bursts with redshifts ranging from $0.0331\le z\le6.32$. These GRBs were compiled from bursts in the prior literature that were not included in the A118 sample~\cite{ref34}. {All spectral parameters in A102 were obtained using Band-model fits, whereas A118 contains 25 explicitly identified multicomponent fits and 93 events without specified spectral-model information in that analysis~\cite{ref34}.} {The different fitting procedures and sample composition may affect the inferred correlations and cosmological constraints.}\par
The A220 sample is the union of A118 and A102, comprising 220 long-duration GRBs with redshifts ranging from 0.0331 to 8.2~\cite{ref34}. {A220 has been used as one of the Amati-correlated GRB compilations in cosmological calibration analyses, including the GP study of Liang et al.~\cite{ref46}.} However, the “mixed” nature of A220 whose spectral parameters are derived from different fitting procedures and quality tiers—poses challenges regarding its intrinsic consistency in practical applications. {Khadka et al. (2021) discuss the different fitting procedures and sample quality information available for the two constituent datasets~\cite{ref34}.}\par
{The J221 and J220 samples are distinct Amati compilations.} {Jia et al.\ compiled the J221 sample, consisting of 221 long GRBs with redshifts ranging from 0.03 to 8.20~\cite{ref152}.} {J221 includes 49 GRBs added from the Fermi catalog~\cite{ref152}.} {J220 contains nearly twice as many events as A118~\cite{ref36}.} {In their redshift-partition analysis of J221, Jia et al. did not find statistically significant evidence for Amati-relation evolution~\cite{ref152}.} {Cao and Ratra (2024) constructed the J220 sample by removing GRB 020127 from the original J221 compilation because of its unreliable redshift and updating the data for eight GRBs. They found that J220 was standardizable through the Amati relation, while its GRB-only constraints on \(\Omega_{m,0}\) differed by more than \(2\sigma\) from those obtained using \(H(z)+\mathrm{BAO}\) data in four of the six cosmological models considered: flat and non-flat \(\Lambda\)CDM and \(\phi\)CDM~\cite{ref36}.}\par
The Platinum sample differs fundamentally from the first four samples. A118, A102, A220, and J220 are all based on the Amati relation (i.e., the $E_\mathrm{iso}-E_\mathrm{p,i}$ correlation in the prompt emission phase), whereas the Platinum sample is based on the Dainotti relation (i.e., the $L_X-T^*_X-L_{\mathrm{peak}}$ three-dimensional fundamental plane relationship). {The Platinum sample defined by Dainotti et al. (2020) comprises 50 selected long GRBs with X-ray plateau phases, spanning $0.553\leq z\leq5.0$~\cite{ref25,refCaoPlatinum2022}.} {The selection criteria include (a) an X-ray plateau angle below $41^\circ$; (b) absence of strong flares during or near the end of the plateau; (c) sufficiently dense coverage near the plateau start; (d) a plateau-end time $T_X^*$ well determined by the observed light curve rather than falling within an observational gap; and (e) exclusion of plateaus shorter than 500 s when followed by an observational gap~\cite{ref25}.} {These requirements select bursts with well-characterized afterglow light curves. Dainotti et al. reported a vertical scatter of $\sigma_{\rm int}\simeq0.18$ dex for the evolution-corrected 3D X-ray Platinum fit~\cite{ref51}.} {The resulting compilation provides a basis for comparing plateau relations and testing the sensitivity of their cosmological fits to the adopted relation and selection criteria.}\par
\subsubsection{The Impact of Sample Selection on Results}
Differences in the quality of different GRB samples directly translate into systematic differences in cosmological constraints. These differences manifest at multiple levels.\par
First is the difference in intrinsic scatter. The A118 sample has the smallest intrinsic scatter among the three Amati correlation datasets~\cite{ref34}. {A102 has fitted intrinsic scatter of approximately 0.52, larger than the value for A118~\cite{ref34}.} {The union A220 has fitted intrinsic scatter of approximately 0.46~\cite{ref34}.} {Adding A102 changes the fitted relation and its scatter; the impact on cosmological constraints should be assessed by comparing matched analyses.} {Khadka et al. compared the compatibility of these samples with the $H(z)$ + BAO constraints~\cite{ref34}.} {For the X-ray Platinum sample, the evolution-corrected 3D plane has reported vertical scatter of approximately $0.18$ dex~\cite{ref51}. Comparing this scatter with other correlations requires attention to the dependent variable and distance propagation.}\par
Second is the difference in consistency of cosmological constraint results. The cosmological constraints provided by the A118 sample are consistent with BAO and $H(z)$ data within the margin of error~\cite{ref34}. {Khadka et al. reported GRB-only 95\% lower bounds of $\Omega_{m,0}>0.230$ for A118 and $>0.455$ for A220 in flat $\Lambda$CDM~\cite{ref34}. These are one-sided bounds, and the A220 fit favors a higher matter density in this comparison; the external-data comparison must be made within each cosmological model.} {The combined A220 sample yielded matter-density constraints discrepant with $H(z)$ + BAO in some of the models considered, including comparisons in $\Lambda$CDM and $\phi$CDM~\cite{ref34}.} {Khadka et al. found that the A118 and A102 fits were separately compatible with $H(z)$ + BAO in their analysis, while the A220 union showed discrepancies~\cite{ref34}.} This strongly suggests that there may be systematic biases or quality differences between different data subsets that are not yet fully understood, and that simply combining samples does not automatically improve the constraining power.\par
Furthermore, there are differences in the standardized tests of correlation. A systematic analysis of the J220 sample by Cao and Ratra (2024) further highlights the importance of sample selection. {In flat $\Lambda$CDM, the differences between J220 and A118 reached $2.07\sigma$ for the slope and $2.51\sigma$ for the intercept, where the reported significance uses the quadrature sum of the corresponding uncertainties (Table 4 of Ref.~\cite{ref36}).} {J220 has a fitted scatter near 0.39, comparable to A118, but yields $\Omega_{m,0}$ estimates in tension with $H(z)$ + BAO in four of the six cosmological models tested~\cite{ref36}.} This implies that even with similar intrinsic scatter, different samples may perform quite differently in terms of cosmological constraints.\par
Finally, there are differences between various types of correlations. A comparison between the Amati correlation samples (A118, A220, J220) and the Dainotti Platinum sample reveals another important dimension. The Platinum sample is based on the physical characteristics of the afterglow plateau phase, whereas the Amati sample is based on the spectral characteristics of the prompt emission. {The plateau relation may reflect energy injection from a central engine such as a spinning-down magnetar~\cite{ref114}, whereas the Amati relation concerns the prompt spectral-energy correlation.} {For the full X-ray Platinum sample plus SNe Ia, Dainotti et al. obtained $\Omega_{m,0}=0.299\pm0.009$ in flat $\Lambda$CDM~\cite{ref48}. A220 gives different compatibility with external $H(z)$ + BAO data in some models~\cite{ref34}; the two cases have different data combinations.}\par
Taken together, the selection of GRB samples including the type of correlation (Amati vs. Dainotti), data quality (A118 vs. A102), sample source (Fermi multi-component fitting vs. Band model fitting), and selection criteria (plateau morphology, exclusion of flares, etc.)—has a decisive impact on the final cosmological constraints. The value of A118 as a “high-quality core” subset lies in its minimal intrinsic scatter and consistency with external data; although A220 has a larger sample size, it mixes data of varying quality, resulting in cosmological constraints that are, in some cases, less reliable than those from A118; J220, as the latest Amati sample, provides larger statistical sample, but its standardized cosmological consistency still requires further verification;The Platinum sample, meanwhile, represents another independent approach based on afterglow plateau physics. These findings provide clear guidance for the construction of future GRB samples: while pursuing sample size, equal emphasis must be placed on the intrinsic consistency of data quality, rather than simply aggregating all available data.\par
{Table~\ref{tab:grb_data} summarizes the GRB compilations, the redshift range of each sample and the scatter of the fitted relation. The final column identifies the external comparison or joint fit for each sample. Section \ref{section 6.4} discusses how the fitted slopes enter the conversion from vertical scatter to distance uncertainty.}\par

\subsection{Systematic Comparison of Model-Independent Constraints}
The preceding subsections have shown that the cosmological constraints from model-independent GRB analyses depend not only on the calibration strategy but also on the GRB sample and the correlation used. To make these systematic differences explicit, {Table \ref{tab:constraints_summary} lists the calibration inputs and the data entering each final fit separately. Fits from the same study and cosmological model are listed together to show how the reported constraints change when the data combination changes.}\par

\begin{table}[htbp]\centering\footnotesize\setlength{\tabcolsep}{3pt}

\caption{Data
 samples and their properties.}
\label{tab:grb_data}
\small\setlength{\tabcolsep}{6.3pt}\renewcommand{\arraystretch}{1.17}\begin{tabular}{@{}p{1.65cm}p{1.15cm}p{2.15cm}p{1.85cm}p{5.25cm}@{}}
\toprule
\textbf{Sample} & \textbf{Size} & \textbf{Redshift Range} & \boldmath{$\sigma_{\rm int}$} \textbf{(dex)} & {\textbf{External Comparison or Joint Fit}} \\
\midrule
A118 & 118 & {0.3399--8.2} & {$\sim0.39$} & {Compatible with $H(z)$ + BAO~\cite{ref34}} \\\midrule
A102 & 102 & {0.0331--6.32} & {$\sim0.52$} & {Compatible with $H(z)$ + BAO when fitted separately~\cite{ref34}} \\\midrule
A220 & 220 & {0.0331--8.2} & {$\sim0.46$} & {Tension with $H(z)$ + BAO in some models~\cite{ref34}} \\\midrule
J220 & 220 & {0.034--8.2} & {$\sim0.39$} & {$>$2$\sigma$ tension with $H(z)$ + BAO in four of six models~\cite{ref36}} \\\midrule
Platinum & 50 & {0.553--5.0~\cite{refCaoPlatinum2022}} & {$\sim0.18$} & {Evolution-corrected plane~\cite{ref51}. Joint SNe Ia fit in Table~\ref{tab:constraints_summary}~\cite{ref48}} \\
\bottomrule
\end{tabular}
\noindent{\footnotesize{The Amati fits tabulated here use $\log_{10}E_{\rm iso}$ as the dependent variable. The Platinum value refers to scatter in $\log_{10}L_X$ at fixed $T_X^*$ and $L_{\rm peak}$. The scatter in dex must be propagated through the fitted relation to obtain a distance-modulus uncertainty.}}

\end{table}

\begin{table}[htbp]\centering\footnotesize\setlength{\tabcolsep}{3pt}

\caption{Representative cosmological constraints from GRB-only,
external-data-only, and joint fits. Calibration inputs are listed
separately from the data entering the final fit.}
\label{tab:constraints_summary}
\small
\setlength{\tabcolsep}{4pt}
\renewcommand{\arraystretch}{1.15}

\begin{tabular}{@{}p{0.16\linewidth}
                 p{0.17\linewidth}
                 p{0.21\linewidth}
                 p{0.14\linewidth}
                 p{0.23\linewidth}@{}}
\toprule
\textbf{Source} &
\textbf{Calibration Input} &
\textbf{Data in Final Fit} &
\textbf{Model} &
\textbf{Constraint} \\
\midrule

Khadka et al.\ \cite{ref34} &
Simultaneous fit &
A118 GRBs &
Flat \(\Lambda\)CDM &
\(\Omega_{m,0}>0.230\) (\(2\sigma\)) \\\midrule

Khadka et al.\ \cite{ref34} &
--- &
BAO + \(H(z)\) &
Flat \(\Lambda\)CDM &
\(\Omega_{m,0}=0.299^{+0.015}_{-0.017}\) \\\midrule

Khadka et al.\ \cite{ref34} &
Simultaneous fit &
A118 GRBs + BAO + \(H(z)\) &
Flat \(\Lambda\)CDM &
\(\Omega_{m,0}=0.300^{+0.015}_{-0.017}\) \\
\midrule
\addlinespace
Liu et al.\ \cite{ref35} &
Pantheon SNe Ia &
Calibrated A220 GRBs, improved Amati relation &
Flat \(\Lambda\)CDM &
\(\Omega_{m,0}=0.308^{+0.066}_{-0.230}\) \\\midrule

Xie et al.\ \cite{ref14} &
Pantheon+ SNe Ia &
182 GRBs from J221 + 32 \(H(z)\) measurements &
Flat \(\Lambda\)CDM &
\(\Omega_{m,0}=0.348^{+0.048}_{-0.066}\) \\\midrule

\addlinespace
Dainotti et al.\ \cite{ref48} &
--- &
SNe Ia &
Flat \(\Lambda\)CDM &
\(\Omega_{m,0}=0.299\pm0.008\) \\\midrule

Dainotti et al.\ \cite{ref48} &
Simultaneous fit &
Full X-ray Platinum sample + SNe Ia &
Flat \(\Lambda\)CDM &
\(\Omega_{m,0}=0.299\pm0.009\) \\\midrule

\addlinespace
Tian et al.\ \cite{ref26} &
OHD, flat distance conversion &
Radio \(L\)--\(T\) GRBs &
Flat \(\Lambda\)CDM &
\(\Omega_{m,0}=0.527\pm0.280\) \\\midrule

Tian et al.\ \cite{ref26} &
OHD, flat distance conversion &
Radio \(L\)--\(T\) GRBs + SNe Ia &
Flat \(\Lambda\)CDM &
\(\Omega_{m,0}=0.285\pm0.008\) \\\midrule

Tian et al.\ \cite{ref26} &
OHD, flat distance conversion &
Radio \(L\)--\(T\) GRBs + SNe Ia + CMB shift parameter &
Flat \(\Lambda\)CDM &
\(\Omega_{m,0}=0.297\pm0.006\) \\\midrule

\addlinespace
Du et al.\ \cite{ref55} &
{Amati likelihood for 193 long GRBs in FLRW cosmography} &
Time-delay galaxy lenses + GRBs &
FLRW cosmography, free curvature &
\(H_0=71.5^{+4.4}_{-3.0}\)\newline
\(\Omega_{k,0}=-0.07^{+0.13}_{-0.06}\) \\

\bottomrule
\end{tabular}

\noindent{\footnotesize{\(H_0\) is in \(\mathrm{km\,s^{-1}\,Mpc^{-1}}\).
``Simultaneous fit'' indicates that the GRB relation coefficients
and cosmological parameters were estimated together.
For the full X-ray Platinum sample combined with SNe Ia, the
quoted \(\Omega_{m,0}\) is the same at the reported precision
before and after the selection and redshift-evolution corrections
(Tables~2 and~4 of Ref.~\cite{ref48}).}}

\end{table}
\subsection{Comparison of Different Correlations}\label{section 6.4}
In Section \ref{section 6.1}, we compared the methodological differences among three mainstream calibration methods; in Section \ref{section 6.2}, we examined the quality differences among various GRB samples and their impact on cosmological constraints. However, there is another equally important dimension that has not yet been discussed-- the selection of the correlation itself. GRB luminosity correlations come in various forms, ranging from the Amati and Yonetoku relations for prompt emission to the Dainotti relation (including 2D and 3D forms) for the afterglow plateau phase. These different correlations exhibit significant differences in terms of their physical foundations, intrinsic scatter, sample requirements, and ability to provide cosmological constraints. The choice of correlation type largely determines the attainable precision for GRB cosmological analysis even with optimal calibration methods and the highest-quality samples, if the correlation itself exhibits excessive intrinsic scatter or an unclear physical origin, the precision of the final cosmological constraints will still be fundamentally limited.\par
\subsubsection{The Amati Relation and the Dainotti Relation}
The Amati relation and the Dainotti relation are the two most widely used correlations in current GRB cosmology, but they differ fundamentally in their physical basis, data requirements, and cosmological constraint capabilities.\par
{{Differences in physical origins.} The Amati relation connects the prompt spectral peak energy $E_{\mathrm{p,i}}$ to isotropic-equivalent radiated energy $E_{\mathrm{iso}}$~\cite{ref19}. Both are derived from the prompt emission.} The physical origin of this correlation remains controversial; although synchrotron mechanisms and photospheric emission models can both provide some explanation, no single theory has yet been able to derive the specific observed form in a fully self-consistent manner. In contrast, the Dainotti relation is based on the afterglow plateau phase—that is, the approximately flat phase in the X-ray afterglow light curve lasting from several hours to several days after the prompt emission has ceased. {A possible physical interpretation of the plateau is sustained energy injection, including a magnetar spin-down scenario~\cite{ref114}. The relation also allows alternative interpretations of the central engine~\cite{ref73}.}\par
{Differences in the samples.} {The Amati relation requires a measured redshift, a rest-frame spectral peak energy and a bandpass-corrected energy fluence from which $E_{\rm iso}$ can be inferred for a trial distance. A118 includes 118 bursts~\cite{ref34,ref70}, while J220 contains 220~\cite{ref36}. Detector coverage and spectral modeling affect both the spectral peak and the integrated fluence. The Dainotti relation instead requires sufficient X-ray coverage to locate the end of the plateau and measure the corresponding flux. The three-dimensional relation also requires a prompt peak flux. Both luminosities depend on distance and the adopted spectral corrections. The selected X-ray Platinum sample contains 50 events~\cite{ref25,refCaoPlatinum2022}.}\par
{{Differences in cosmological constraint capabilities.} Their relative constraining power depends on the selected samples, redshift coverage, likelihood and external data.} {Cao et al. jointly analyzed the Platinum compilation and the A118 sample, removing duplicates to form a combination of 50 plateau-correlated and 101 Amati-correlated GRBs~\cite{refCaoPlatinum2022}.} {Comparisons of the individual and combined GRB fits in that study illustrate the effect of sample composition; the corresponding $H(z)$ + BAO results provide an external-data benchmark~\cite{refCaoPlatinum2022}.} {The 17 events common to the parent Platinum and A118 samples need to be accounted for when constructing a joint likelihood~\cite{refCaoPlatinum2022}.}\par
{\textbf{Robustness of normalization.} Cao et al. tested the fitted three-dimensional Dainotti relation for the Platinum sample across six cosmological models~\cite{refCaoPlatinum2022}.} {The Amati A118 and A220 compilations were tested by Khadka et al., while Cao and Ratra analyzed J220. These comparisons indicate different levels of compatibility with $H(z)$ + BAO depending on data composition and cosmology~\cite{ref34,ref36}.} {Both the fitted scatter and external-data comparison are useful for characterizing each sample.}\par
\subsubsection{2D and 3D Forms of the Dainotti Relationship}
The Dainotti relation itself exists in both two-dimensional (2D) and three-dimensional (3D) forms, and the choice between the two has a decisive impact on the precision of cosmological constraints.\par
{Definition and evolution.} The two-dimensional Dainotti relation links the rest-frame plateau-end time $T_X^*$ to the X-ray luminosity $L_X$ at that time~\cite{ref22}. {The three-dimensional relation adds the prompt peak luminosity} $L_{\mathrm{peak}}$~\cite{ref23}, giving
\begin{equation}
    \log L_X=C_0+a\log T^*_X+b\log L_{\mathrm{peak}},
\end{equation}
where $b=0$ recovers the two-dimensional relation.\par
{{Model comparison.} Cao et al. found that the information criteria favor the three-parameter plateau relation for the samples examined~\cite{ref58}.} {They compared AIC, BIC and DIC differences within matched data configurations and six cosmological models~\cite{ref58}.} {Smaller fitted vertical scatter can favor the three-dimensional relation under such comparisons. The effect on the cosmological fit also depends on the coefficients and \mbox{distance~uncertainties}.}\par
{{Differences in intrinsic scatter.} The two- and three-dimensional Dainotti relations should be compared using matched data and the same scatter convention~\cite{ref58}.} {For an evolution-corrected three-dimensional X-ray Platinum fit, Dainotti et al. reported   $\sigma_{\rm int}\simeq0.18$ dex~\cite{ref51}.} {For a 20-GRB Platinum subset, Favale et al. reported scatter around 0.21 dex in their baseline fits and about 0.20 dex when evolution parameters were allowed to vary~\cite{ref71}.}\par
{Differences in applicability.} The advantage of the 2D relation lies in its fewer parameters and lower data requirements—it requires only light curve data from the X-ray plateau phase and does not require peak luminosity measurements of the transient emission. This allows the 2D relation to be applied to a broader sample of GRBs. {The three-dimensional relation uses additional prompt peak-flux measurements to reduce the scatter in matched plateau-relation fits~\cite{ref58}.} {Its applicability depends on the availability of the extra observable and the resulting distance uncertainty.}\par
{{Distance dependence of the fundamental plane.} Both $L_X$ and $L_{\rm peak}$ scale as $d_L^2$. In the relation $\log_{10}L_X=C_0+a\log_{10}T_X^*+b\log_{10}L_{\rm peak}$, a uniform change $d_L\rightarrow k d_L$ adds $2\log_{10}k$ to each logarithmic luminosity. The shift can be absorbed by setting   $C'_0=C_0+2(1-b)\log_{10}k$ with the slopes unchanged. This explains why the absolute scale can be degenerate with the fitted intercept. A change in the shape of $d_L(z)$ may instead introduce redshift-dependent residuals. Its effect on the coefficients can be tested by fitting the relation jointly with the cosmology~\cite{ref58,refCaoPlatinum2022}. To assess the distance precision of the fitted plane, the common dependence of both luminosities on distance must be included in the error propagation.}\par
\subsubsection{Comparison of Intrinsic Scatter}\label{section 6.4.3}
Intrinsic scatter ($\sigma_{int}$) is a key metric for measuring the “tightness” of GRB correlations and directly determines the quality of the correlation as a standard candle. There are significant differences in intrinsic scatter among different correlations.\par
{{Intrinsic scatter of the Amati relation.} Reported scatter values depend on the GRB sample and the calibration and fitting method.} {The A118 compilation has fitted intrinsic scatter near 0.39, the smallest among A118, A102 and A220 in Khadka et al.~\cite{ref34}.} {The A102 scatter is approximately 0.52, larger than A118~\cite{ref34}.} A220, as the union of the two, has an overall intrinsic scatter of approximately 0.46~\cite{ref34}. {Cao and Ratra reported fitted scatter near 0.39 for J220~\cite{ref36}. Liu et al. also investigated scatter with an additional redshift term in the improved Amati relation~\cite{ref35}.} {GP calibrations based on $H(z)$ provide a further comparison in the adopted GRB sample and likelihood~\cite{ref139}.}\par
{{Intrinsic scatter of the Dainotti relation.} Dainotti et al.\ reported a vertical intrinsic scatter of approximately \(0.18\) dex for an evolution-corrected fit to the three-dimensional X-ray Platinum plane~\cite{ref51}. Favale et al.\ obtained \(0.20^{+0.03}_{-0.05}\) dex for a 20-event Platinum subsample within the cosmic-chronometer calibration range when allowing for redshift evolution~\cite{ref71}. These values describe the scatter about the fitted plane under the respective sample and calibration choices.}\par
{Physical and statistical sources of intrinsic scatter differences.} The differences in intrinsic scatter among various correlations stem from multiple factors. {First, the Dainotti relation is based on afterglow plateau observables, for which sustained energy injection from a magnetar provides one possible physical interpretation~\cite{ref114}.} In contrast, the Amati relation is based on prompt emission, whose physical mechanisms are more complex and variable. {Second, matched three-dimensional fits can use the additional observed prompt peak luminosity to account for variation about the two-dimensional plateau relation~\cite{ref58}.} {Sample selection and data completeness can also influence the fitted intrinsic scatter.} {The Platinum selection includes a shallow plateau (angle below $41^\circ$), the absence of strong flares and the exclusion of plateaus shorter than 500 s followed by a gap in the observations~\cite{ref25}. The measured scatter is conditional on that selection.}\par
{{Selection and redshift evolution.} For the full X-ray Platinum sample combined with Type Ia supernovae in flat \(\Lambda\)CDM, Dainotti et al.\ reported \(\Omega_{m,0}=0.299\pm0.009\) both before and after accounting for selection and redshift evolution (Tables~2 and~4 of Ref.~\cite{ref48}). The two estimates agree at the reported precision. This comparison applies to the full Platinum sample and its supernova combination. To assess the change attributable to an evolution correction, the GRB sample, external data, cosmological model, and priors should be held~fixed.}\par
{{Distance-modulus scatter.} In the three-dimensional Dainotti relation, \(\log_{10}L_X=C_0+a\log_{10}T_X^*+b\log_{10}L_{\mathrm{peak}}\), both luminosities scale as \(d_L^2\)~\cite{ref23}. At fixed observed fluxes, rest-frame plateau time, and calibration coefficients, the
coefficient of \(\log_{10}d_L\) in the residual is \(2(1-b)\). A vertical intrinsic scatter \(s\) in dex therefore contributes
\[
  \sigma_{\mu,\mathrm{int}}=\frac{5s}{2|1-b|}
\]
magnitudes to the distance-modulus scatter, for \(b\ne1\). For illustration, \(s=0.18\) dex and \(b=0.40\) give an intrinsic contribution of \(0.75\) mag. To compare GRB and supernova distance precision, the uncertainties should be expressed in distance-modulus units and include the relevant measurement and calibration uncertainties.}\par
Beyond observational errors and selection effects, the large scatter in the global Dainotti relation may also stem from the ``composite effect'' arising from the physical mixture of different central engines (e.g., magnetars vs. black hole accretion) or different progenitor channels. Although morphological filtering (e.g., the Platinum sample) can effectively reduce the scatter, it may introduce selection bias. A more physically motivated approach is to purify the sample based on multidimensional parameter clustering, which fundamentally targets the dispersion by isolating physically homogeneous sub-populations.\par
{The choice of relation depends on the available measurements and the intended distance analysis. The Amati relation can be applied to large prompt-emission samples with measured redshifts. Plateau-based analyses require well-sampled afterglows, and the three-dimensional plane also uses the prompt peak measurement. The gain from a smaller vertical scatter depends on the fitted peak-luminosity slope and on uncertainties in both fluxes. A useful comparison converts the scatter into distance-modulus units and evaluates the relations on a common sample over the same redshift range. Combining Amati and plateau data~\cite{ref70} can extend the coverage when the overlap between samples and the shared measurement errors are accounted for.}\par

\section{Challenges and Outlook}\label{section 7}

\subsection{Major Current Challenges}\label{section 7.1}
{The precision of GRB cosmology depends on how well the measured sample represents the burst population and how accurately the calibration can be transferred across redshift. The same selection can affect several stages of the analysis. For example, a flux threshold changes the observed energy distribution, while the availability of spectroscopy determines which detected bursts enter the Hubble diagram. The following discussion separates these effects from uncertainties in the physical interpretation and intrinsic scatter of the~correlations.}\par
{The distance precision of a calibrated GRB sample depends on how the intrinsic scatter of its relation propagates into the distance modulus. For the 3D Dainotti relation, this propagation depends on the peak-luminosity slope, as described in Section~\ref{section 6.4.3}. Comparisons with Type Ia supernovae use the same distance units and account for measurement and calibration uncertainties.}\par
{Nearby GRBs with the necessary prompt and afterglow measurements are rare~\cite{ref10}. A local calibration therefore has to balance the precision of each distance against the number and redshift coverage of the available calibrators. Increasing the maximum calibration redshift adds objects, but it also increases the range over which evolution and the external distance reconstruction can affect the fitted relation.}\par
{Liang et al. addressed the scarcity of nearby calibrators by interpolating supernova distances at GRB redshifts~\cite{ref45}. The alternative of fitting the relation jointly with cosmological parameters retains the dependence of the source-frame luminosities on the trial distance scale~\cite{ref40,ref43}. These approaches offer complementary tests of the sensitivity to the adopted calibration~\cite{ref10}.}\par
The implications of this obstacle are far-reaching: it not only limits the reliability of GRBs as independent cosmological probes but also makes it difficult to directly compare results across different studies since different researchers may use different fiducial cosmological models to calibrate correlations, and the resulting parameters and subsequent constraints may lack a unified frame of reference. {The main approaches include simultaneous fitting~\cite{ref36,ref43}, SNe Ia interpolation~\cite{ref45}, and OHD/CCH calibration~\cite{ref71}. The scope of each approach is set by its calibration data, assumptions about relation evolution, and~likelihood.}\par
Selection effects and observational biases impose additional limitations on GRB cosmology. Both GRB detection and redshift measurement are strongly influenced by instrument sensitivity, trigger thresholds, and observation strategies; these effects manifest differently at various redshifts and may artificially alter the apparent parameters of correlations or even fabricate correlations that do not actually exist.\par
{Dainotti et al. examined the effects of selection and redshift evolution in radio afterglow GRB data~\cite{ref75}.} {Using the Efron--Petrosian method for truncated data~\cite{ref127}, they studied $E_{\mathrm{iso}}$ and $T_{90}^*$ for 80 GRBs and $L_{a,\mathrm{radio}}$ and $T_{a,\mathrm{radio}}^*$ for a subset of 18 GRBs with radio plateau phases~\cite{ref75}.} {Their analysis illustrates the effects of selection and inferred redshift evolution on those specific observables.}\par
{Collazzi et al. examined the role of detector thresholds in producing the observed Amati correlation, questioning its use as a distance indicator~\cite{ref151}.} {Their comparison of detector-selected samples showed that the fraction violating the Amati limit depends on the detector-selected sample~\cite{ref151}.} {Shahmoradi and Nemiroff found that detector thresholds can strongly influence apparent prompt-emission correlations~\cite{refShahmoradi2011}.} {Population-level correlations and time-resolved spectral relations address different observables and should be distinguished when evaluating the physical interpretation.}\par
Even so, the influence of selection effects cannot be ignored. {{Li (2007)}~\cite{ref76} grouped 48 long GRBs into four redshift bins and fitted the Amati relation. In their Monte Carlo analysis, the reported probability of obtaining the observed variation from a fluence-limited selection effect was about 4\%.} {This probability is conditional on the simulated selection and population.} {Selection should be evaluated in GRB cosmological analyses, with corrections matched to the observables and sample-selection function~\cite{ref75}.}\par
{{Instrumental selection.} Comparisons of BATSE and Fermi/GBM spectra show how the selected samples differ in their measured spectral properties~\cite{refNava2011}. The BATSE 5B catalog provides a reference for the BATSE spectral fits~\cite{ref132}. Swift/BAT images the 15--150 keV band~\cite{refBarthelmy2005}, whereas the Fermi/GBM detectors together span approximately 8 keV--40 MeV~\cite{refMeegan2009}. The Konus-Wind triggered catalog supplies a further sample with known redshifts~\cite{refTsvetkova2017}. Lin (2011) found differences among BATSE, Swift and Fermi in the number of bursts with measured redshifts, the fraction of long bursts and the photon-flux distribution. The duration distributions showed no significant difference in that comparison~\cite{ref77}. A change in the fraction above a duration threshold and a test of the full distribution address distinct statistical questions.}\par
{Tsvetkova et al. compared Konus-Wind, BATSE and GBM samples, noting a tendency toward higher peak energies for Konus-Wind while the mean and median estimates were compatible within the reported 68\% intervals~\cite{refTsvetkova2017}.} {Such instrumental and sample differences can propagate into relation parameters and should be assessed for the adopted GRB~compilation.}\par
Differences among data compilations can also affect the inferred correlation parameters. {Cao and Ratra (2024) found differences between the J220 and A118 slope and intercept reaching $2.07\sigma$ and $2.51\sigma$, respectively, for the flat $\Lambda$CDM fits~\cite{ref36}.} {In a separate comparison, A118 and A102 individually yielded matter-density constraints compatible with \mbox{$H(z)$ + BAO}, whereas the A220 combination yielded discrepant constraints in some models~\cite{ref34}.} This finding suggests that there may be systematic biases or quality differences between different data subsets that have not yet been fully understood; simply combining samples does not automatically improve constraint capabilities but may instead introduce new inconsistencies. {These examples motivate assessing sample compatibility before combining GRB datasets.}\par
{Supernova interpolation supplies distances for low-redshift GRBs~\cite{ref45}. If the same supernovae enter the subsequent cosmological fit, the shared measurements introduce statistical dependence. Liang et al. addressed this issue by excluding the calibrating supernovae from the supernova sample used in the joint fit~\cite{LiangShared}. Separately, a detection threshold truncates the observable population. The Efron--Petrosian independence test accounts for truncation~\cite{ref127}, and related methods have been developed for truncated GRB data~\cite{ref128}. The relevant selection boundary depends on the variables entering \mbox{the~correlation}.}\par
In summary, the main challenges currently facing GRB cosmology can be summarized as four interrelated aspects: the inherently high intrinsic scatter of correlations limits the intrinsic precision of GRBs as standard candles; the scarcity of low-redshift GRB samples leads to a fundamental methodological dilemma known as the “circularity problem”; selection effects and observational biases may distort the apparent parameters of correlations or even generate non-physical correlations;systematic differences between detectors and samples further exacerbate the incomparability and uncertainty of results. These four challenges compound one another, making it difficult for GRBs to achieve the cosmological precision of Type Ia supernovae in the short term. {The calibration and selection issues motivate different tools, such as GP and ANN distance reconstruction for calibration and the Efron--Petrosian method for testing truncation and evolution~\cite{ref46,ref88,ref127}.} Larger and more homogeneous samples, together with improved calibration and selection corrections, may strengthen GRB cosmological constraints~\cite{ref10}. The attainable precision will depend on how effectively these systematic uncertainties are controlled.\par
\subsection{Future and Opportunities}\label{section 7.2}
\begin{figure}[htbp]
    \centering
    \includegraphics[width=0.90\linewidth,height=0.67\textheight,keepaspectratio]{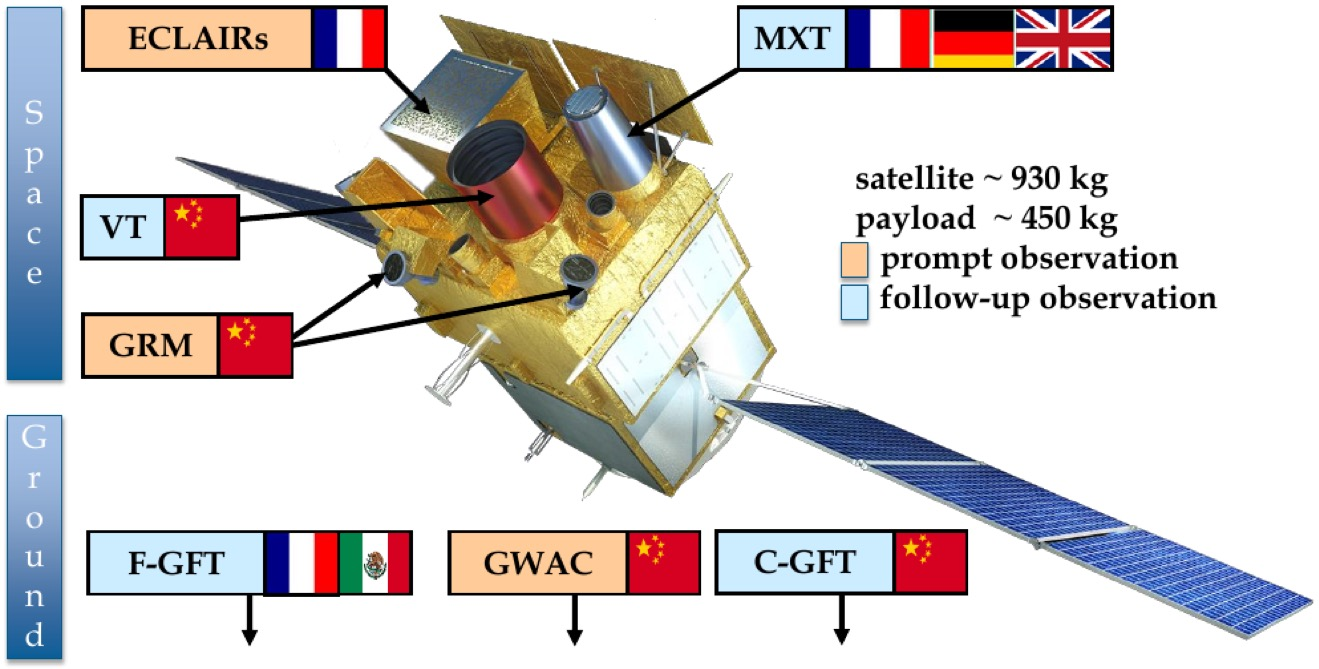}
    \caption{{Layout of the space-based and ground-based instruments of SVOM}~\cite{ref8}. {The nominal observing bands reported by Cordier et al.\ (2026) are ECLAIRs (4--150 keV), GRM (15--5000 keV), MXT (0.2--10 keV), and VT (400--650 nm and 650--1000 nm)~\cite{ref78}.}}
    \label{fig:SVOM}
\end{figure}

As a landmark project of in-depth cooperation between China and France in the field of space science, SVOM’s scientific objectives align closely with the core requirements of GRB cosmology. {SVOM carries four scientific instruments: the ECLAIRs wide-field camera (4--150 keV) and the Gamma-ray Monitor (GRM, 15--5000 keV) provide imaging localization and complementary high-energy monitoring, respectively, while the Microchannel X-ray Telescope (MXT, 0.2--10 keV) and the Visible Telescope (VT, 400--650 nm and \mbox{650--1000 nm}) provide rapid afterglow follow-up~\cite{ref78}.} This multiband, space-ground integrated design {supports rapid multiwavelength follow-up after a GRB trigger}, which is crucial for redshift measurements and studies of afterglow physics. Figure \ref{fig:SVOM} shows the configuration of the four scientific instruments aboard SVOM—ECLAIRs, GRM, MXT, and VT—together with the coordinated observing network of ground-based telescopes. It illustrates SVOM’s multiband GRB observing capabilities through coordinated space and \mbox{ground-based observations}.\par
{SVOM began scientific operations in April 2025. By 12 June 2026, the mission had detected 318 GRBs, including 270 detected by GRM and 107 detected and localized by ECLAIRs. Of the 107 ECLAIRs localizations, 79 had soft X-ray follow-up, 66 had optical observations and 40 yielded redshifts~\cite{SVOMyearTwo}. These overlapping counts illustrate the successive observational requirements for assembling a sample with measured redshifts.}\par
{GRB~250314A illustrates the value of coordinated follow-up. Following the SVOM detection on 14 March 2025, VLT/X-shooter spectroscopy of the near-infrared counterpart placed the burst at $z\simeq7.3$~\cite{GCN39732}. Late-time JWST photometry, interpreted together with the host and transient emission, supports a supernova contribution~\cite{ref79}. Together these observations connect a prompt high-energy detection to the study of stellar explosions during the reionization era.}\par
{For cosmological calibration, the useful sample depends on the overlap between bursts with secure redshifts and those with the spectral or plateau measurements required by the chosen relation. Recording the follow-up depth and timing alongside each trigger would help quantify that selection.}\par
{The THESEUS mission concept proposed to combine wide-field X-ray and gamma-ray monitoring with rapid near-infrared follow-up. Its science goals included identifying high-redshift GRBs and characterizing electromagnetic counterparts to gravitational-wave sources~\cite{refTHESEUSConcept}. This design illustrates how rapid localization and near-infrared spectroscopy could improve redshift completeness in future GRB surveys.}\par
{JWST extends GRB follow-up through near-infrared spectroscopy of afterglows and host galaxies. Rapid localization enables observations while an afterglow is bright enough for spectroscopy. The prospects for obtaining a spectrum depend on the afterglow brightness, the observing delay, and the instrument configuration.}\par
{Integral-field spectroscopy with JWST/NIRSpec resolved multiple star-forming components in the host environments of GRB~150403A ($z=2.0563$) and GRB~050820A ($z=2.6131$)~\cite{ref80}. Spatially resolved emission lines trace the distribution of star formation and the gas kinematics. Depending on the detected transitions, the line ratios yield metallicity estimates or upper limits. This spatial information helps relate the environment sampled by a burst to the integrated properties of its host.}\par
{Afterglow absorption and host-galaxy emission probe different gas phases. For GRB~050505 at $z=4.28$, Inkenhaag et al. compared an absorption abundance from earlier optical afterglow spectroscopy with an emission-line abundance derived from JWST/NIRSpec observations~\cite{refGRB050505Metallicity}. The temperature-sensitive [O~III] $\lambda4363$ auroral line enabled an electron-temperature estimate for the ionized gas. The agreement in this system provides a way to test how closely a single afterglow sightline represents the host environment. Such comparisons complement late-time searches for supernova light in distant hosts, as in GRB~250314A~\cite{ref79}.}\par
JWST’s contributions extend beyond high-redshift observations. In the intermediate-redshift range, JWST also plays an irreplaceable role for example, NIRSpec spectral observations of GRB 250702B (z=1.036) revealed that the burst occurred in “a dust-rich, massive galaxy.” These observations are systematically building a systematic characterization of high-redshift GRB host galaxies, providing key data for understanding the environmental dependence and metal abundance thresholds of GRB progenitor stars.\par
Joint observations of gravitational-wave standard siren and GRB counterparts provide a complementary cosmological probe. Gravitational waves constrain luminosity distance, while spectroscopy of the counterpart or an identified host galaxy provides redshift~\cite{ref81}. This approach does not require calibration through the traditional distance ladder.\par
The joint detection of GW170817 and GRB 170817A in 2017 has already demonstrated the feasibility of this method. Current research is focused on expanding this approach from an isolated case to a systematic cosmological tool. Cozzumbo et al. (2025) constructed a large dataset of simulated multi-messenger data using GRB catalogs from Fermi and Swift, systematically exploring the detection capabilities of current and future generations of gravitational wave observatory combinations for GW signals under different cosmological models. {In their best-case simulation, Cozzumbo et al. reported GP constraints on dark-energy evolution around 1.5 times more precise than those from the classical parameterizations used in that comparison. They forecast that fewer than 40 joint GW--GRB detections, combined with their assumed forthcoming cosmological survey data, could improve constraints on $H_0$ and $\Omega_{m,0}$~\cite{ref81}.}\par
{Future third-generation gravitational-wave detectors combined with suitable high-energy monitoring facilities could increase the number of joint detections under the adopted population and sensitivity assumptions~\cite{ref81}.} {For bright standard sirens, localization of an electromagnetic counterpart allows a redshift to be obtained from the counterpart or host. The gravitational-wave distance and redshift then provide a distance-ladder-independent probe, as illustrated by GW170817, for which the analysis used the recession velocity of NGC~4993 with a correction for peculiar motion~\cite{ref150}.}\par
{SVOM provides GRB detections and localizations for follow-up, while JWST can characterize selected high-redshift afterglows and host galaxies. In joint gravitational-wave and GRB observations, the gravitational-wave signal provides a luminosity-distance estimate, and spectroscopy of an identified counterpart or host galaxy can provide the redshift. These observations connect burst detection and localization to the distance and redshift measurements used in cosmological analyses.}\par
\subsection{Future Applications of Machine Learning}\label{section 7.3}
In Section \ref{section 7.1}, we systematically reviewed the major challenges currently facing GRB cosmology—including large intrinsic scatter in the correlations, a scarcity of low-redshift GRB samples, the difficulty of fully correcting for selection effects, and systematic differences among detectors and samples. The existence of these challenges means that traditional parametric methods—whether simultaneous fitting, low-redshift calibration, or OHD/CCH calibration—all face their own limitations. It is precisely against this backdrop that the introduction of Machine Learning (ML) methods is particularly timely. Unlike traditional fitting methods based on fixed functional forms, Machine Learning can automatically learn complex nonlinear relationships from data without relying on predefined model forms, and its performance can continue to improve as the volume of data increases. In recent years, the application of Machine Learning in GRB cosmology has evolved from “preliminary exploration” to “substantial contributions,” achieving remarkable progress in areas such as light curve reconstruction, redshift estimation, and automatic \mbox{correlation~calibration}.\par
Regarding light curve reconstruction, data gaps—common in GRB afterglow observations and stemming from various factors such as satellite orbital occultations, Earth occultations, insufficient fast response, and instrument status—have long been a major bottleneck limiting the precise determination of plateau-phase parameters. To address this issue, Zhou et al. (2025) developed a stochastic reconstruction technique based on a magnetar model function~\cite{ref83}. {They selected 35 GRBs with X-ray plateau characteristics and fitted each light curve using the magnetar spin-down model ($L=L_0(1+t/t_b)^{-2}$). For each curve, 50 reconstructed points were generated on the basis of the distribution of the logarithmic-flux residuals, $\log_{10}F_{\rm obs}-\log_{10}f(t)$, which were modeled as Gaussian in their stochastic reconstruction~\cite{ref83}.} {The simulated points describe the interpolation conditional on the fitted light curve and residual model. They share information with the original observations and cannot be counted as 50 additional independent measurements. The reconstructed light curves were used} to calibrate three luminosity correlations: the two-dimensional $L_0-t_b$ relationship, the three-dimensional $L_0-t_b-E_\mathrm{p,i}$ relationship, and the three-dimensional $L_0-t_b-E_{\gamma,iso}$ relationship. {The slope of the two-dimensional relation changed from $b=-0.983\pm0.137$ before reconstruction to $b=-0.961^{+0.153}_{-0.147}$ after reconstruction, and the intrinsic scatter from $0.380^{+0.086}_{-0.063}$ to $0.406^{+0.093}_{-0.067}$. The slope and scatter estimates overlap within the quoted intervals~\cite{ref83}.} {The authors reported that the effect of reconstruction on the inferred relation parameters was modest for this sample and suggested that enlarging samples of GRBs with comparable physical origins could be important for improving subsequent cosmological analyses~\cite{ref83}.}\par
{Zhou et al. used a physical model to reconstruct X-ray afterglow light curves~\cite{ref83}.} {In recent years, a complementary approach based on statistical and machine-learning reconstruction has been investigated, using flexible regression models to estimate points within gaps in the observed light curves.} {Gupta et al. considered additional reconstruction models for a GRB afterglow sample, including cubic smoothing splines, kernel ridge regression, artificial neural networks, and symbolic regression~\cite{refn3}.} {Kaushal et al. applied seven additional reconstruction models to an existing sample of 521 GRBs, including Deep Gaussian Process (DGP), Temporal Convolutional Network (TCN), Hybrid CNN-Bidirectional LSTM (CNN-BiLSTM), Bayesian Neural Network (BNN), polynomial curve fitting, isotonic regression, and quartic smoothing splines (QSS)~\cite{ref82}.} {For that comparison QSS reduced parameter uncertainties by 43.5\%, 43.2\%, and 48.3\% for $\log T_a$, $\log F_a$, and $\alpha$, respectively~\cite{ref82}.} {The comparisons illustrate the influence of the reconstruction method on recovered light-curve parameters and their uncertainty estimates.} {Figure~\ref{fig:curves} shows examples of the X-ray afterglow reconstruction discussed by Zhou et al.~\cite{ref83}.} {In the reconstructed light curves, the observed measurements and fitted model are used to estimate the light-curve evolution in gaps in the observations.} {For calibration purposes, the estimated plateau-end time, flux and their associated uncertainties should be checked against the physical model and independent observational information.}\par

\begin{figure}[htbp]
  \centering
  \includegraphics[width=.232\linewidth,page=1]{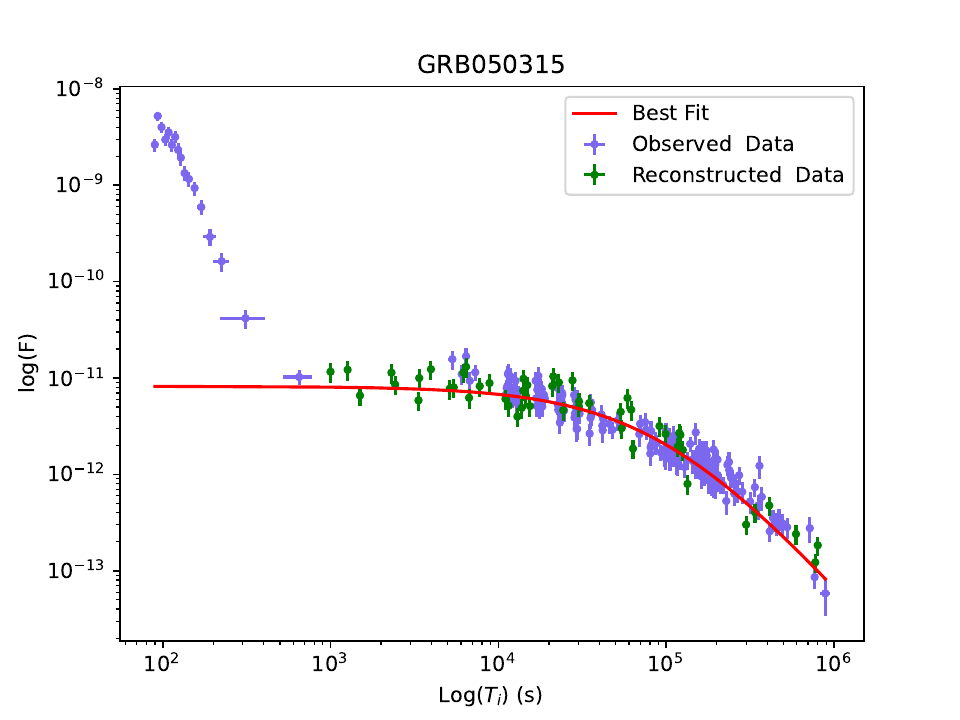}\hfill
\includegraphics[width=.232\linewidth,page=1]{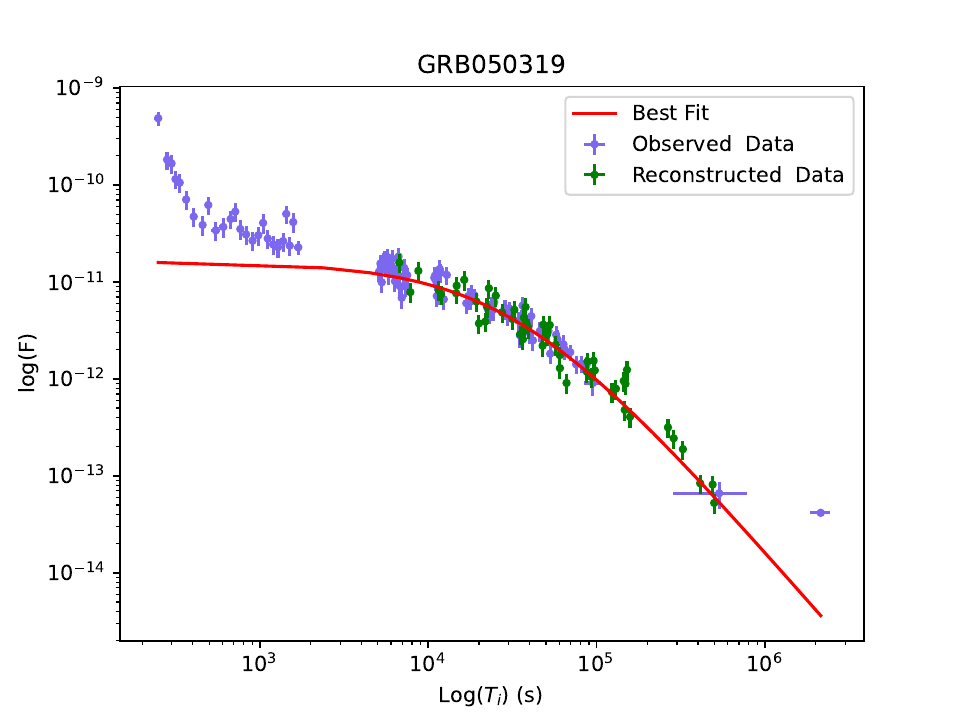}\hfill
\includegraphics[width=.232\linewidth,page=1]{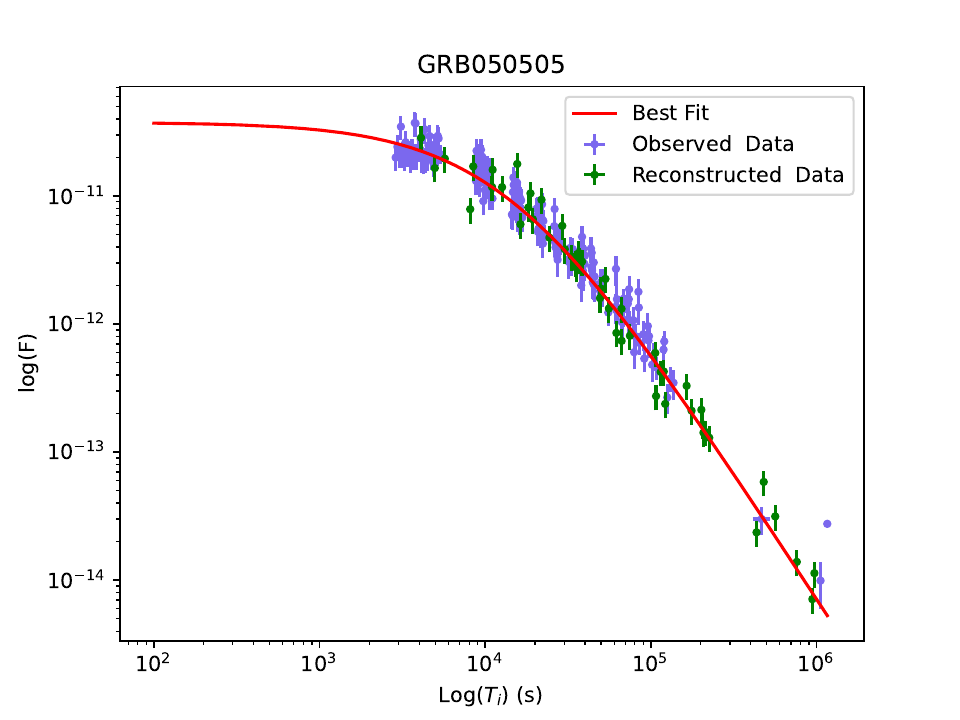}\hfill
\includegraphics[width=.232\linewidth,page=1]{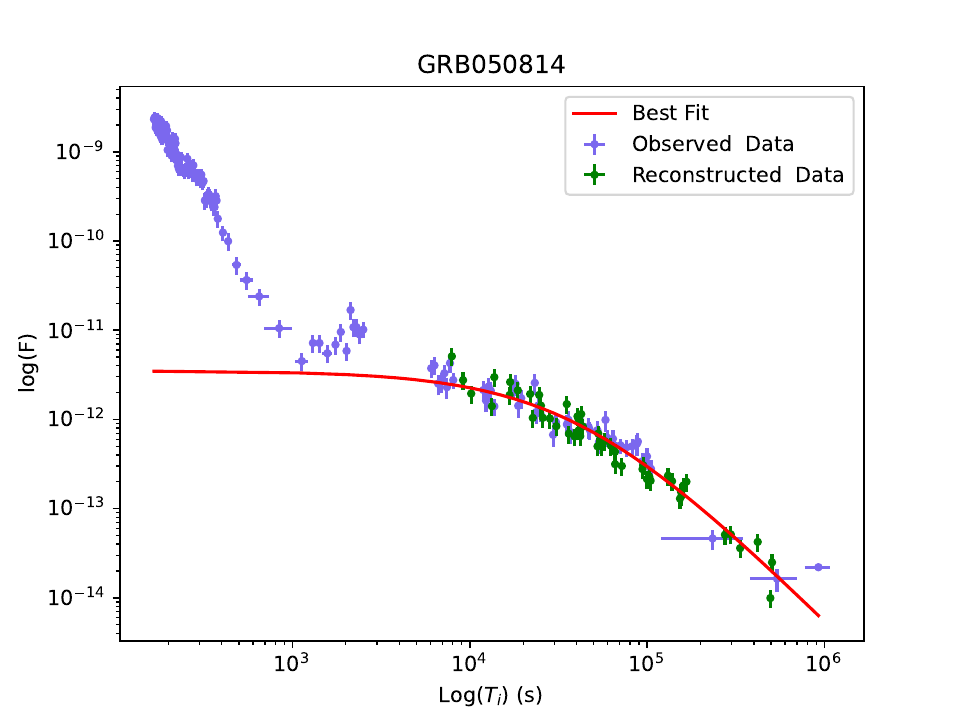}\par\smallskip
\includegraphics[width=.232\linewidth,page=1]{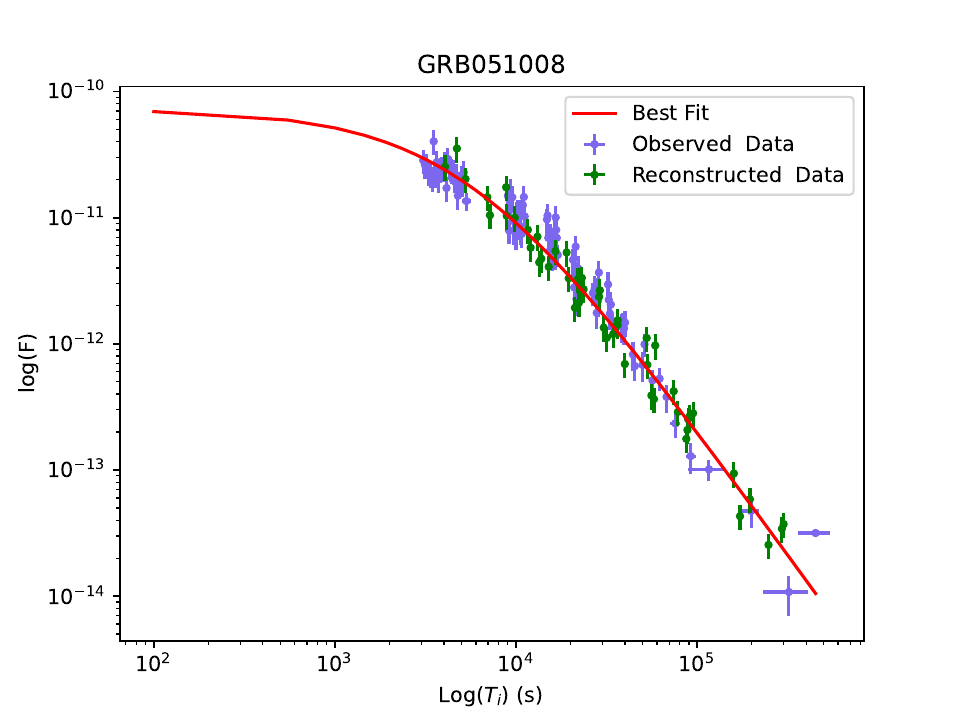}\hfill
\includegraphics[width=.232\linewidth,page=1]{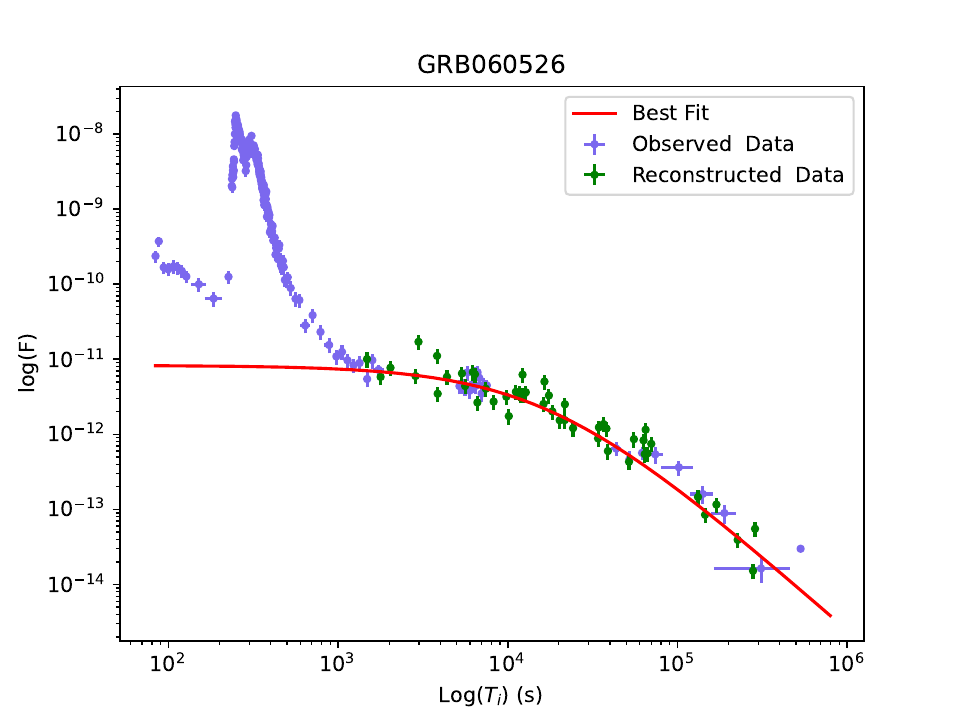}\hfill
\includegraphics[width=.232\linewidth,page=1]{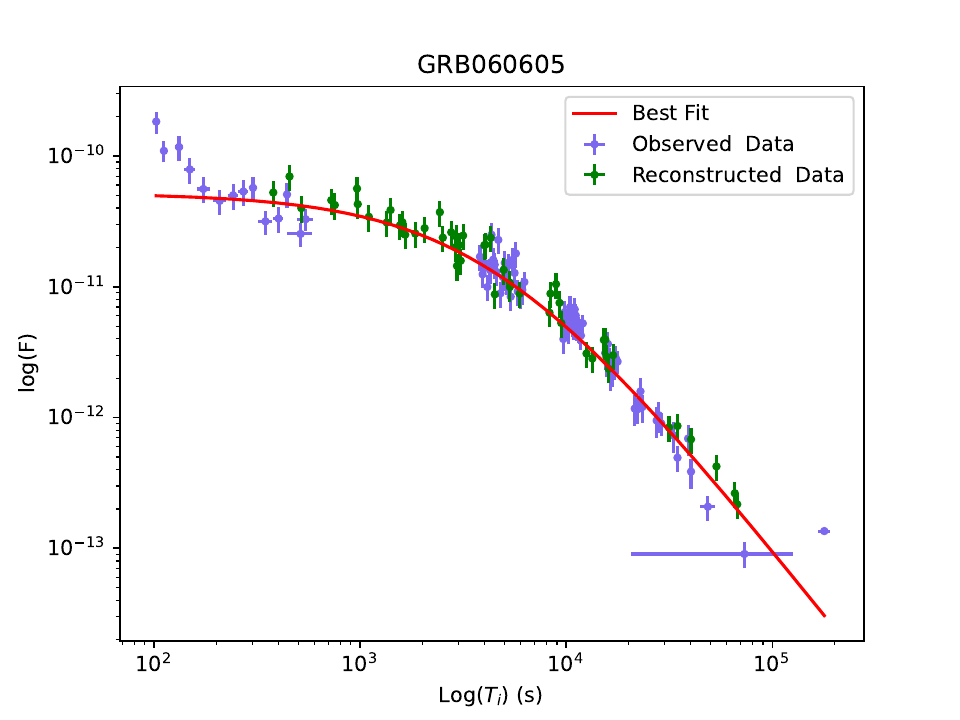}\hfill
\includegraphics[width=.232\linewidth,page=1]{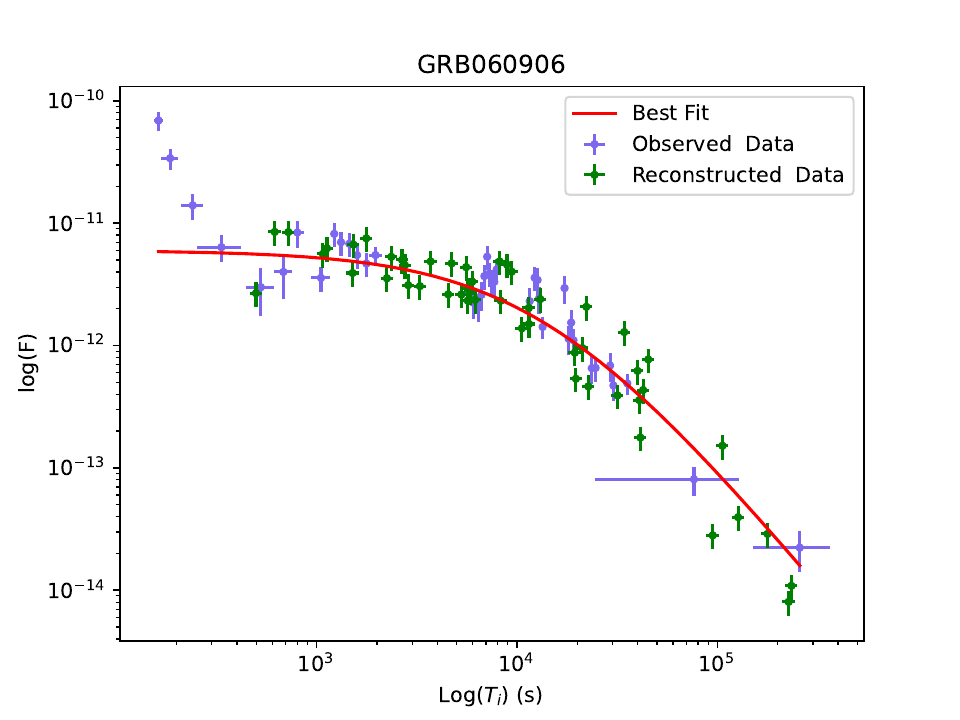}\par\smallskip
\includegraphics[width=.232\linewidth,page=1]{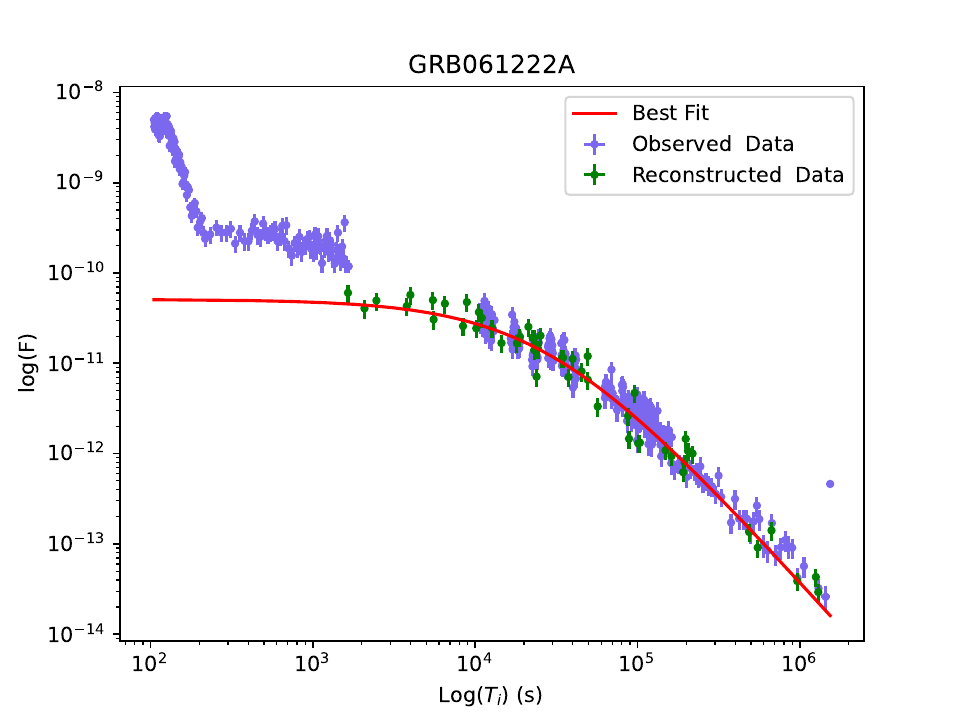}\hfill
\includegraphics[width=.232\linewidth,page=1]{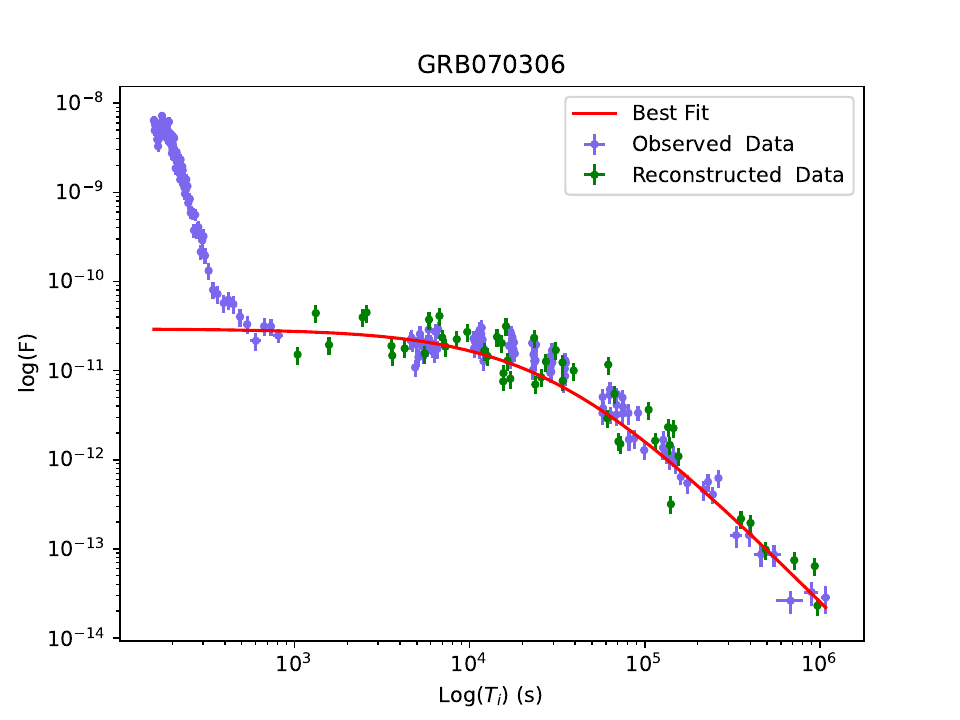}\hfill
\includegraphics[width=.232\linewidth,page=1]{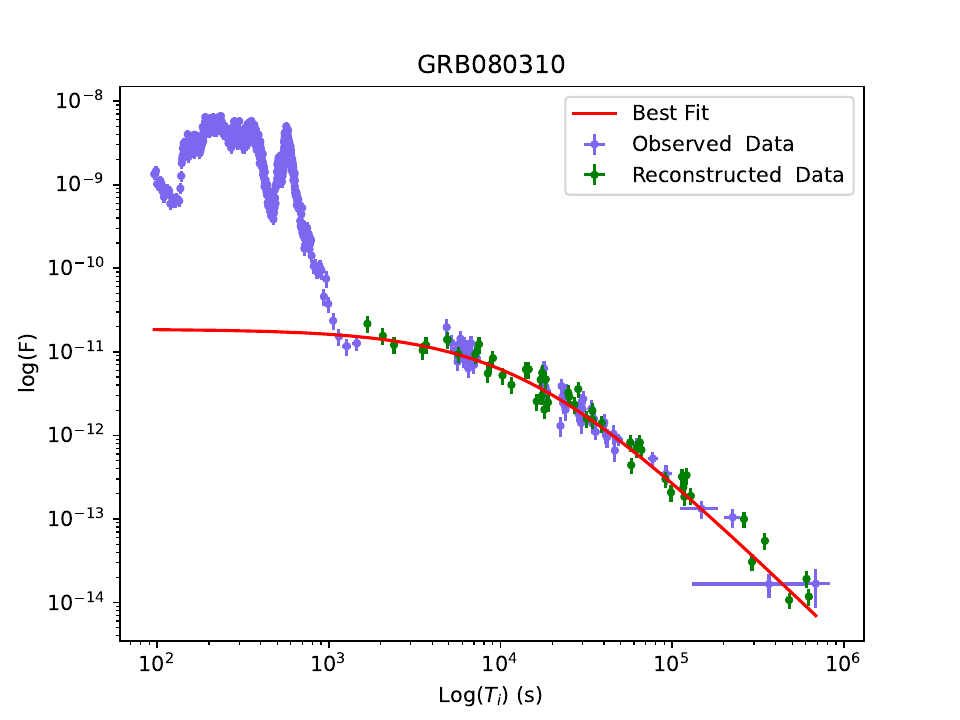}\hfill
\includegraphics[width=.232\linewidth,page=1]{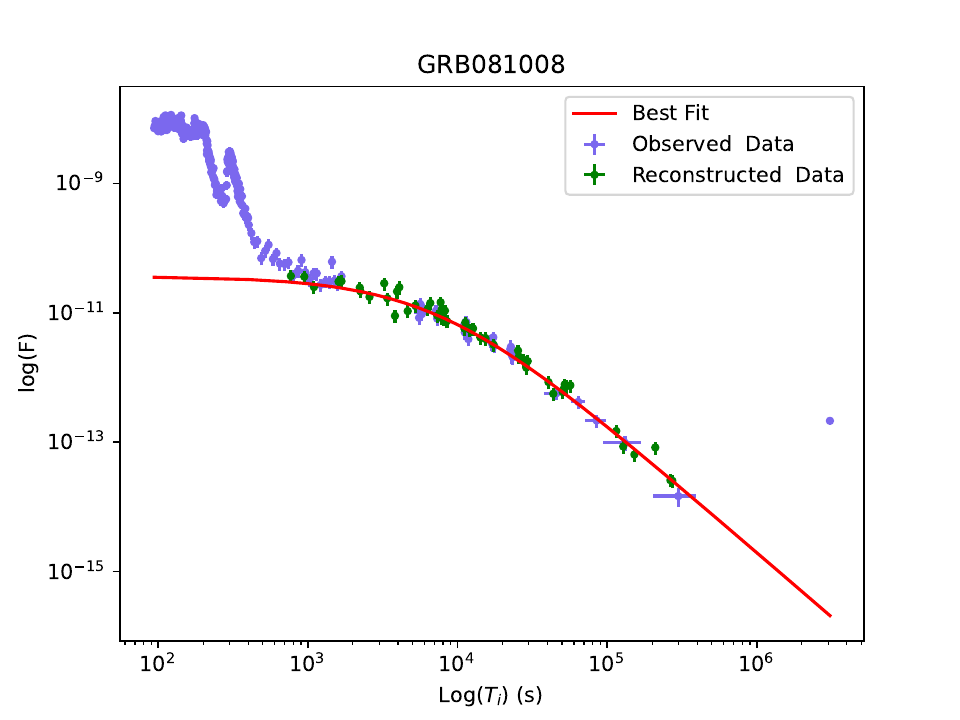}\par\smallskip\par\smallskip{(\textbf{a})\par}

  \centering
  \includegraphics[width=.232\linewidth,page=1]{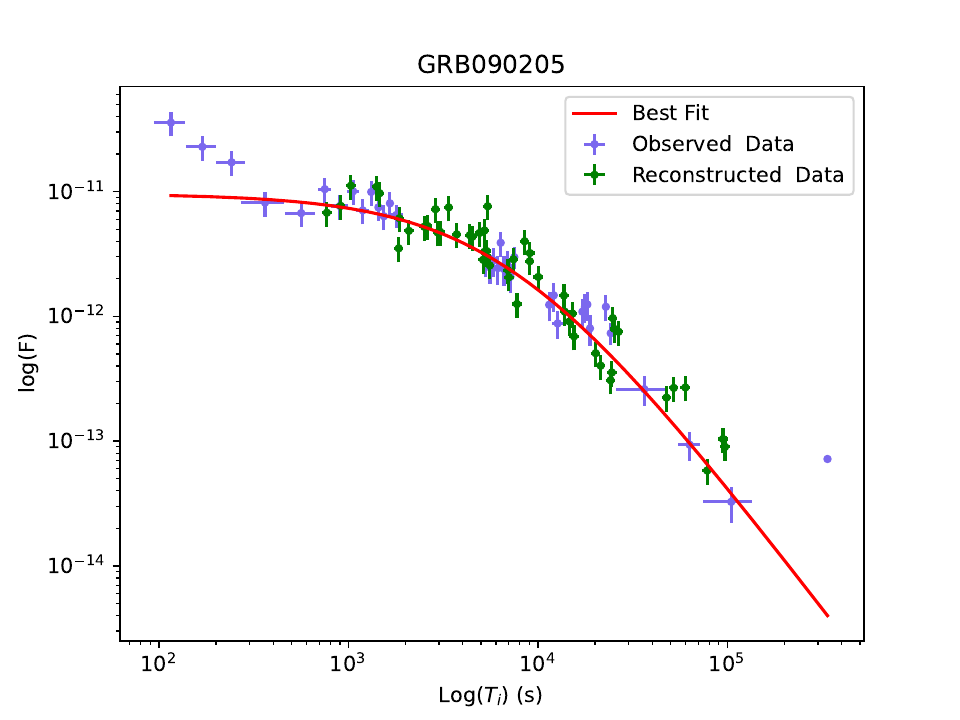}\hfill
\includegraphics[width=.232\linewidth,page=1]{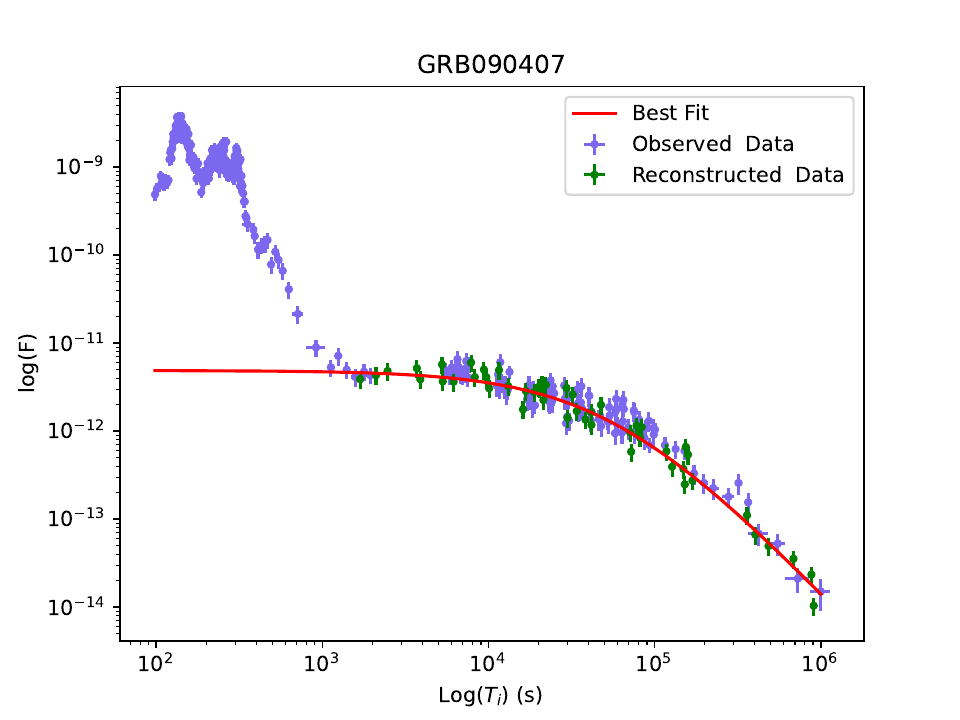}\hfill
\includegraphics[width=.232\linewidth,page=1]{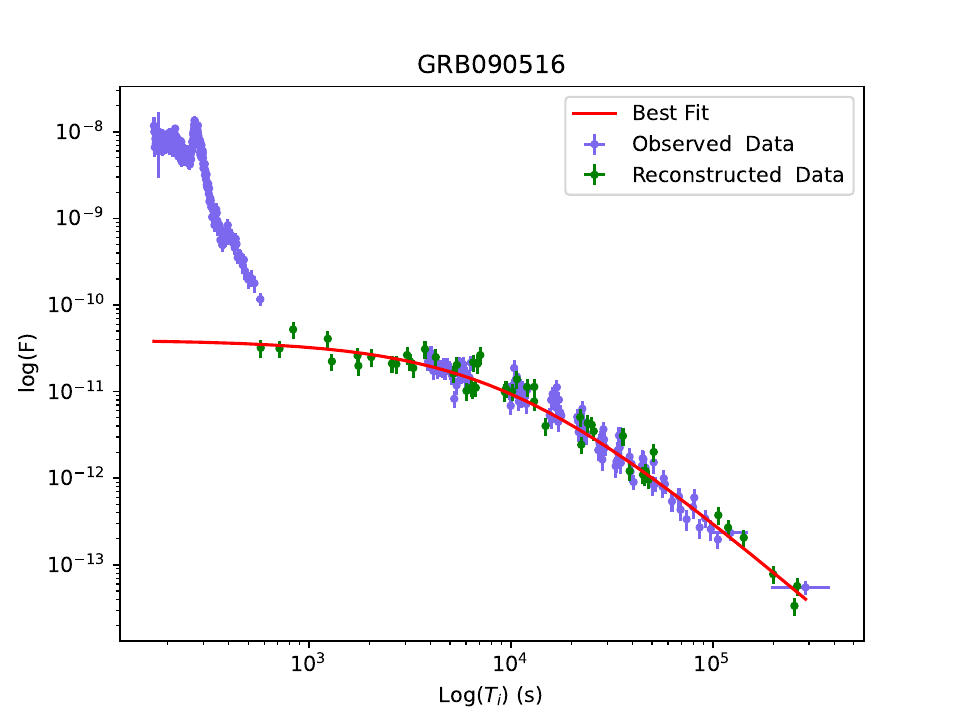}\hfill
\includegraphics[width=.232\linewidth,page=1]{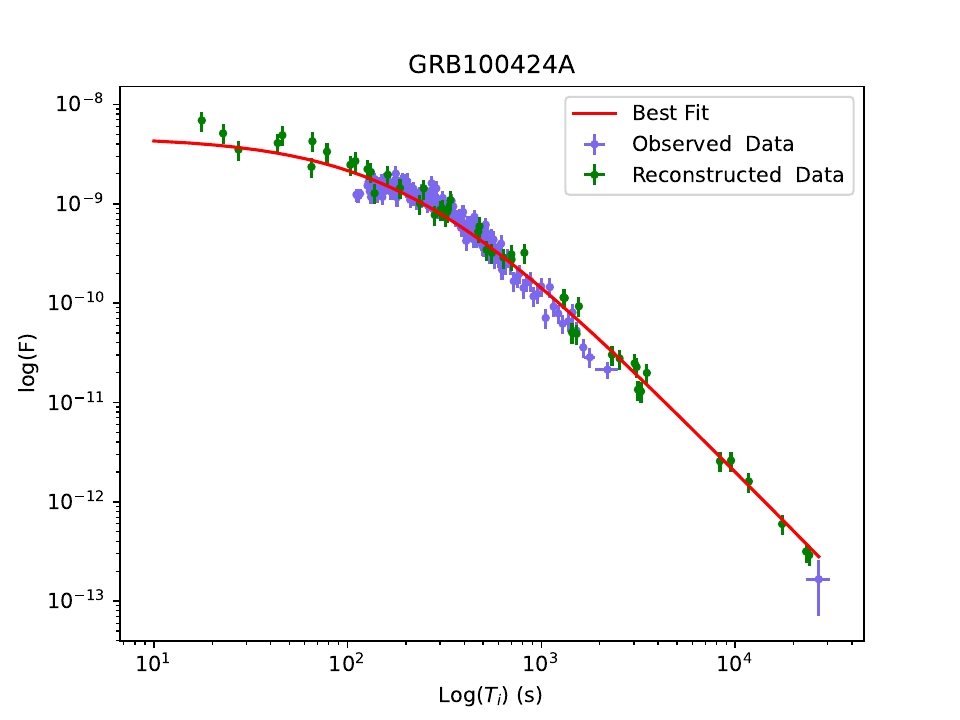}\par\smallskip
\includegraphics[width=.232\linewidth,page=1]{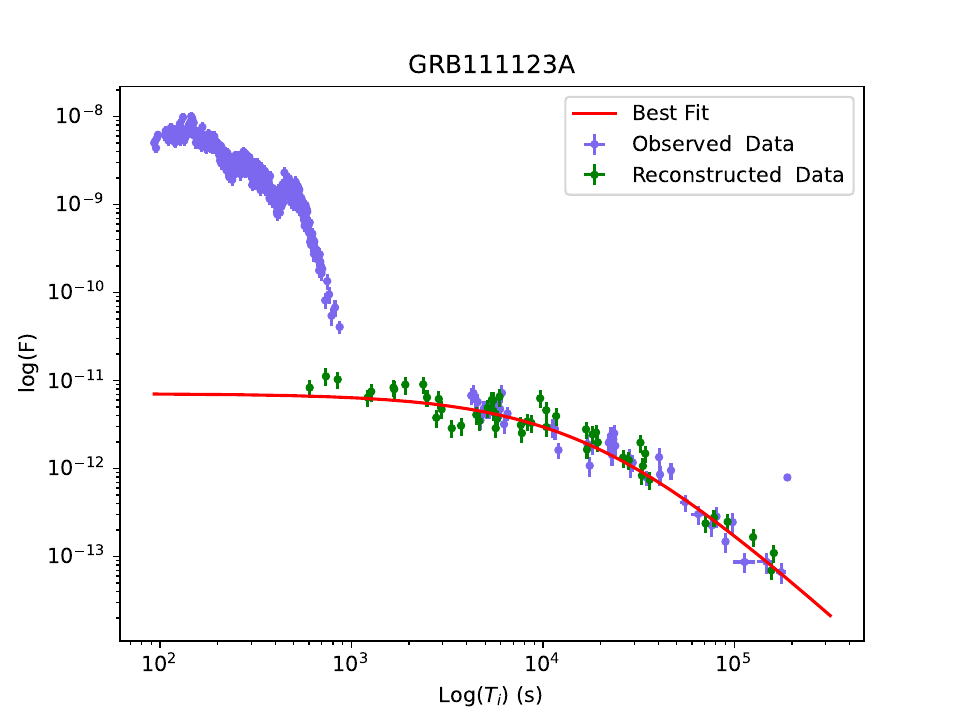}\hfill
\includegraphics[width=.232\linewidth,page=1]{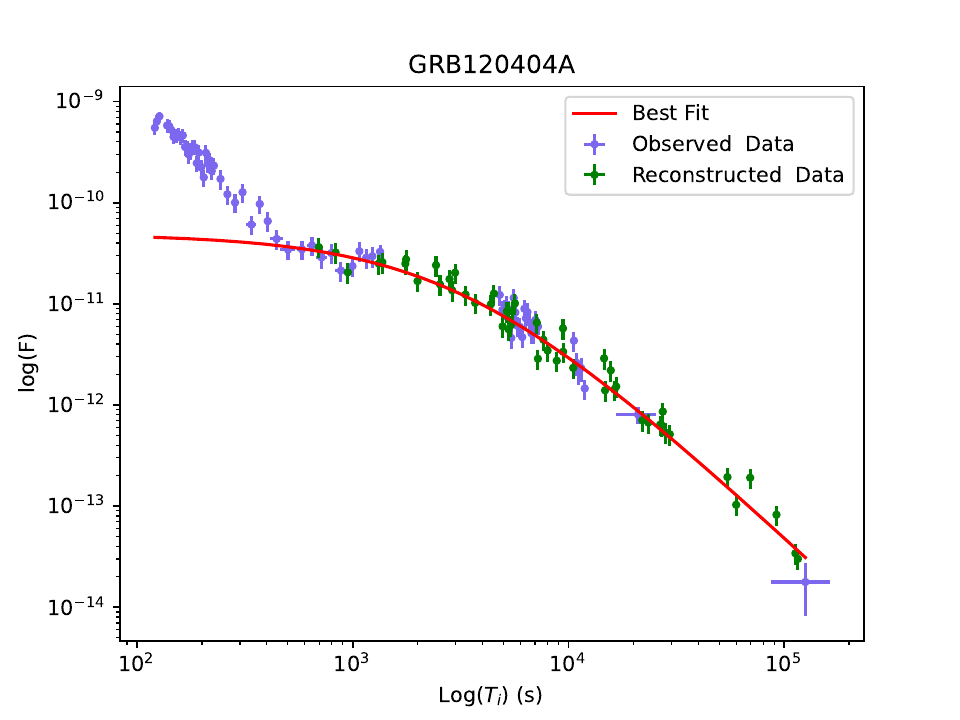}\hfill
\includegraphics[width=.232\linewidth,page=1]{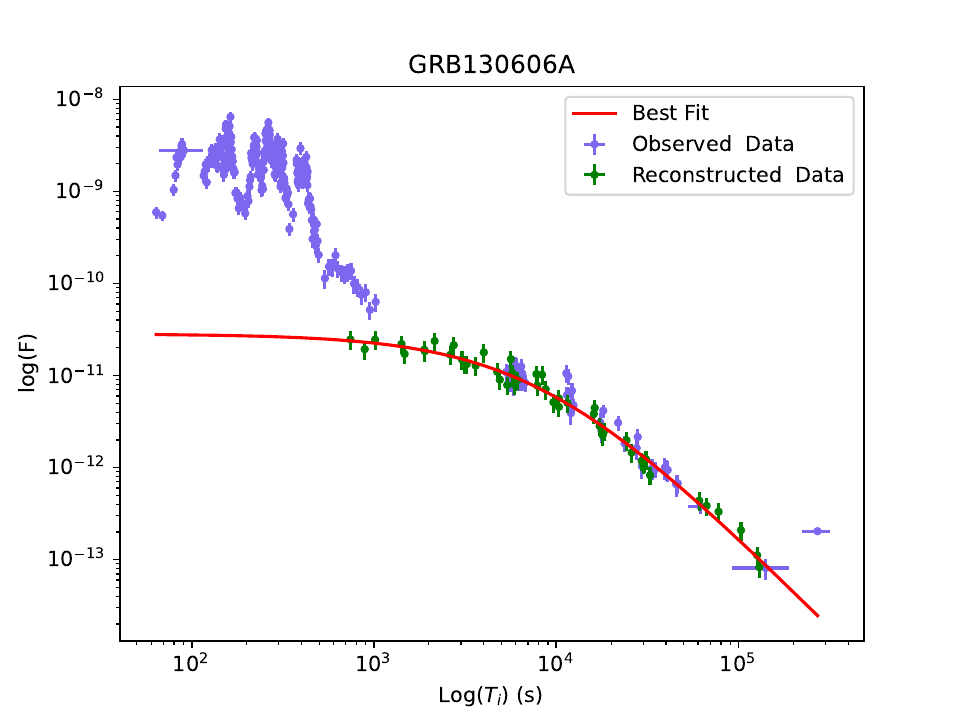}\hfill
\includegraphics[width=.232\linewidth,page=1]{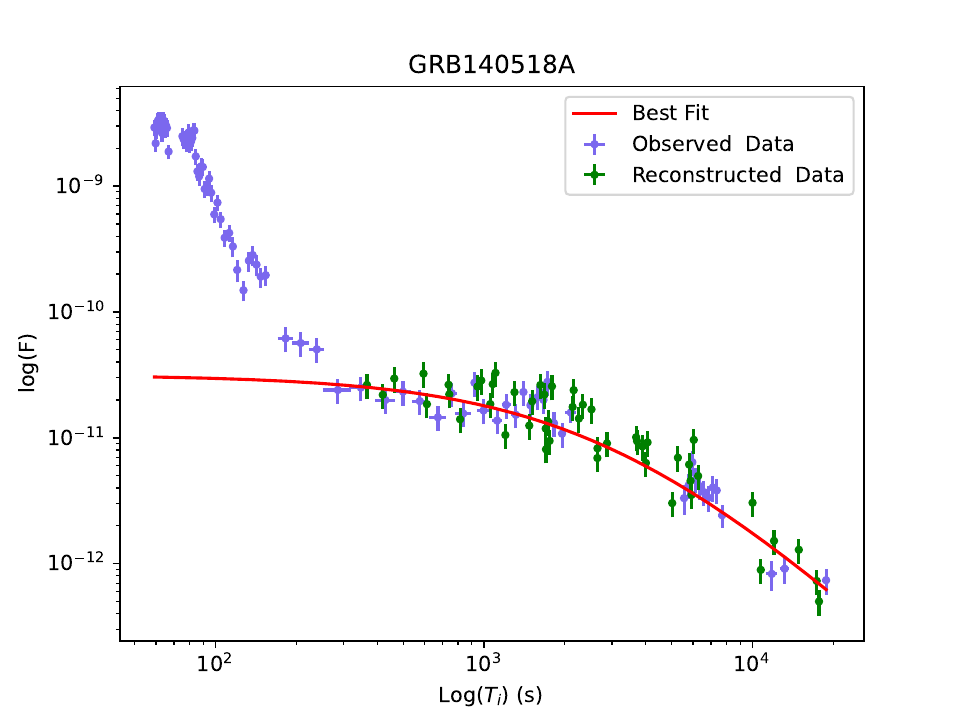}\par\smallskip
\includegraphics[width=.232\linewidth,page=1]{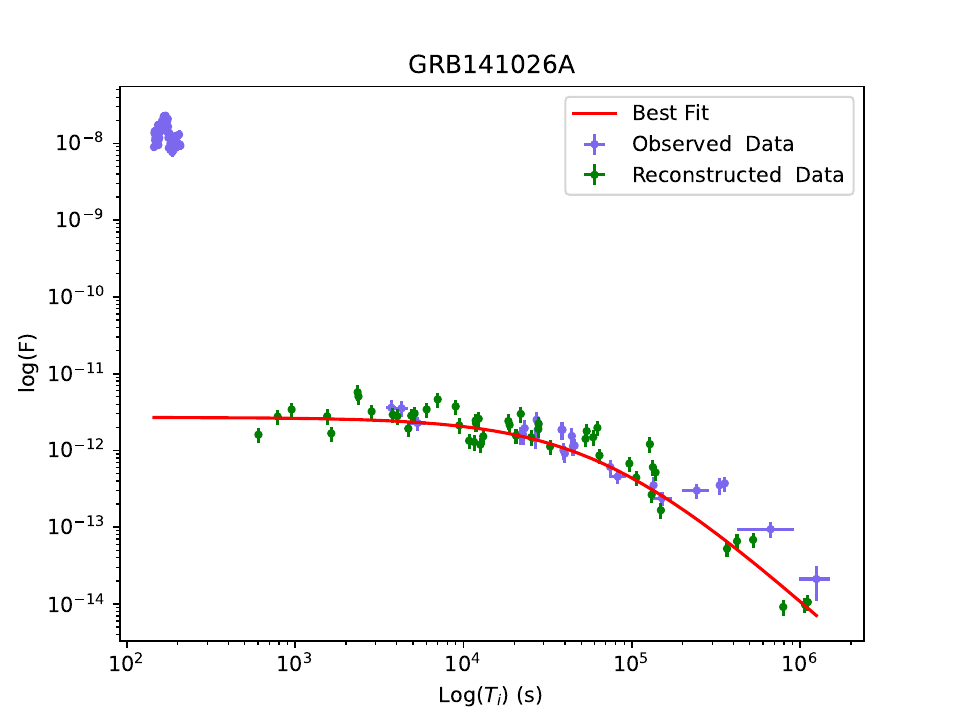}\hfill
\includegraphics[width=.232\linewidth,page=1]{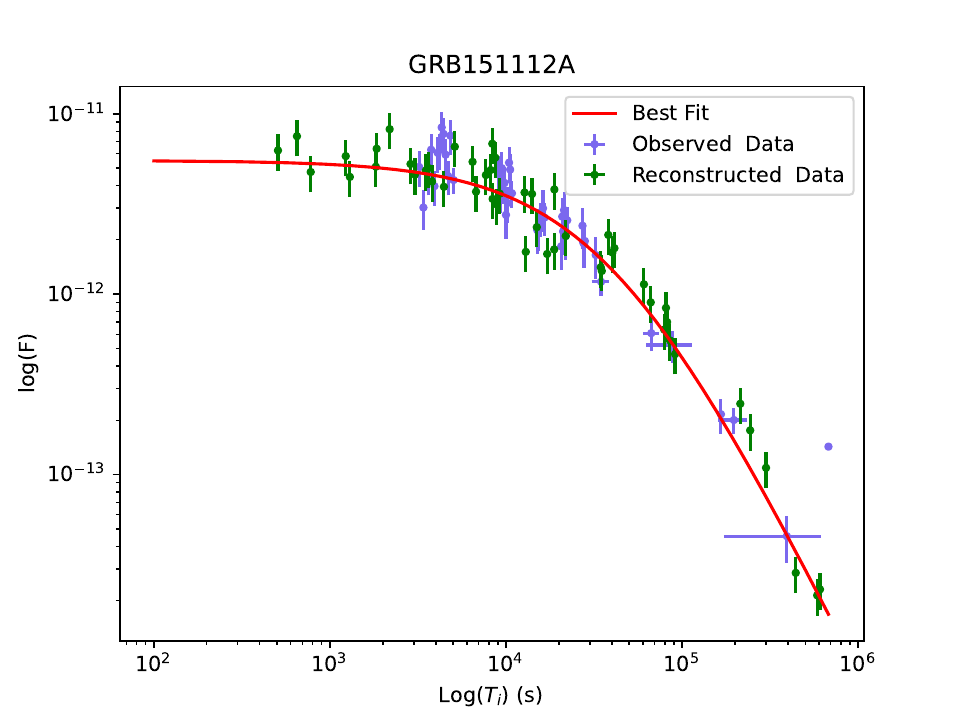}\hfill
\includegraphics[width=.232\linewidth,page=1]{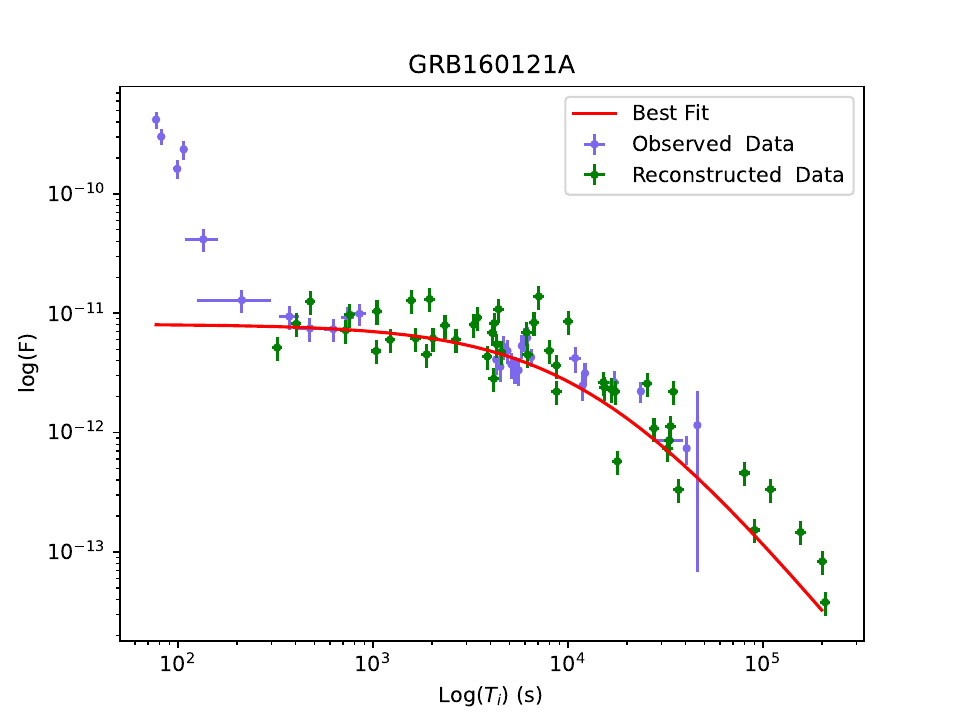}\hfill
\includegraphics[width=.232\linewidth,page=1]{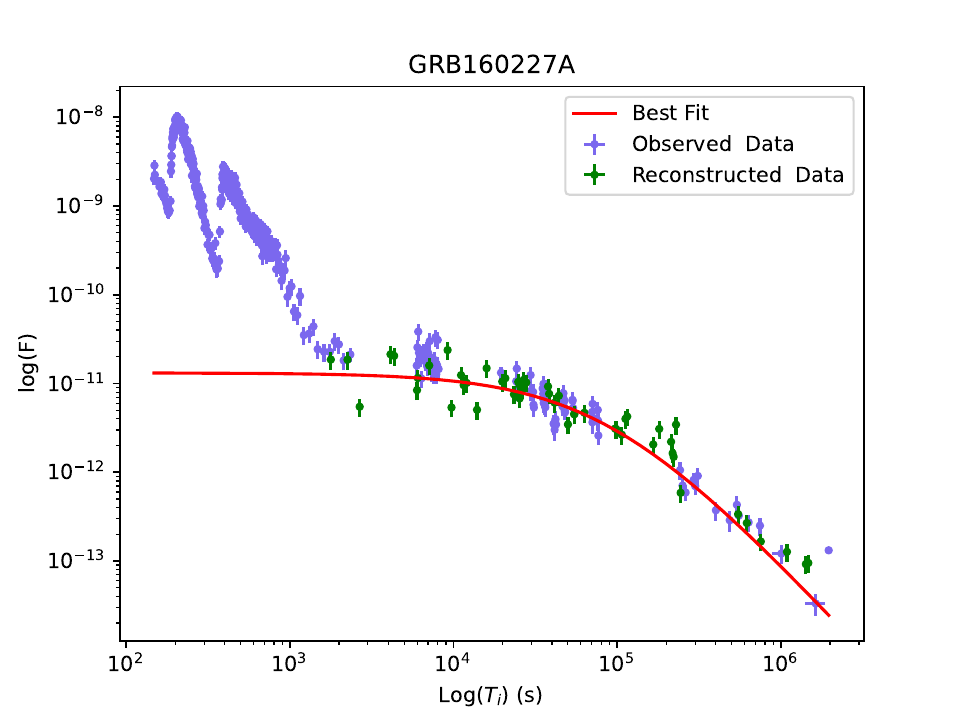}\par\smallskip\par\smallskip{(\textbf{b})\par}
\caption{X-ray afterglow light-curve reconstructions, panels (a) and (b). Continued on the next page.}
\end{figure}

\begin{figure}[htbp]\ContinuedFloat
  \centering
  \includegraphics[width=.232\linewidth,page=1]{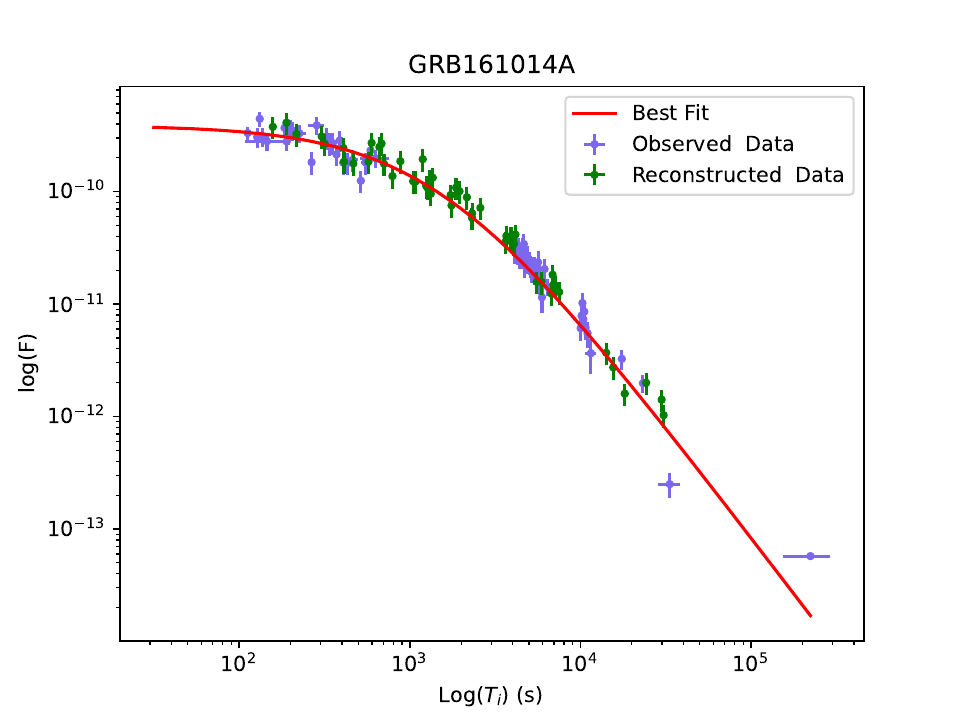}\hfill
\includegraphics[width=.232\linewidth,page=1]{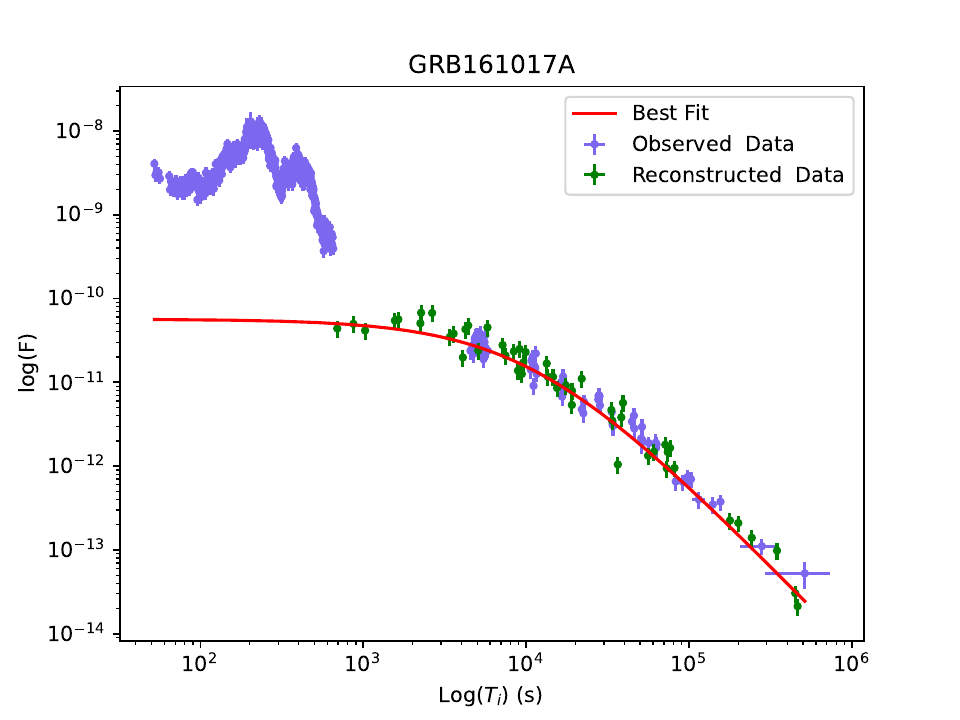}\hfill
\includegraphics[width=.232\linewidth,page=1]{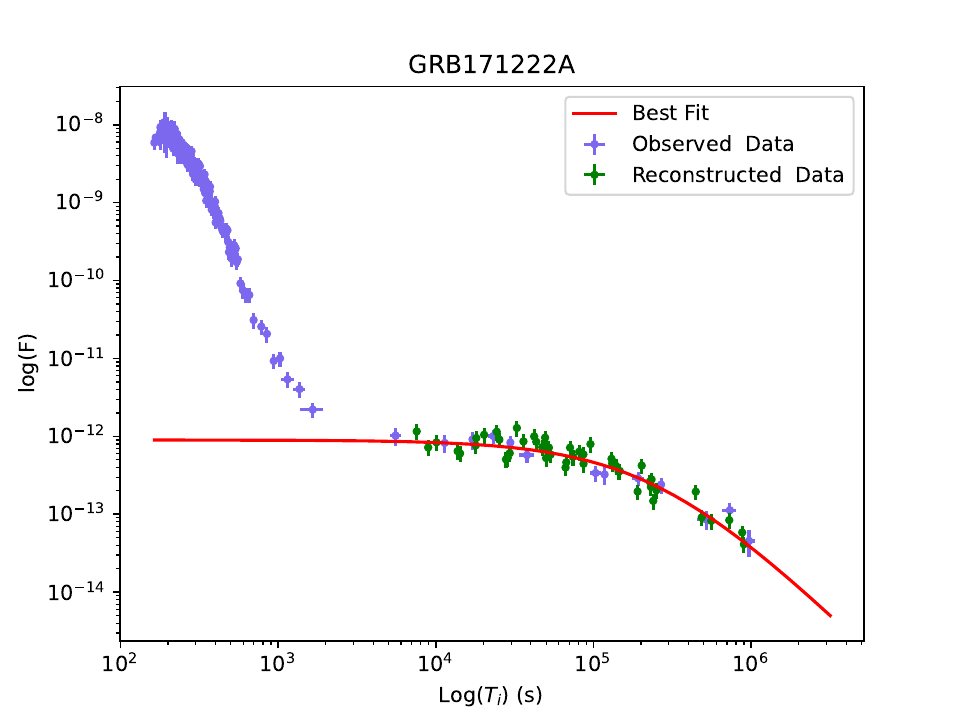}\hfill
\includegraphics[width=.232\linewidth,page=1]{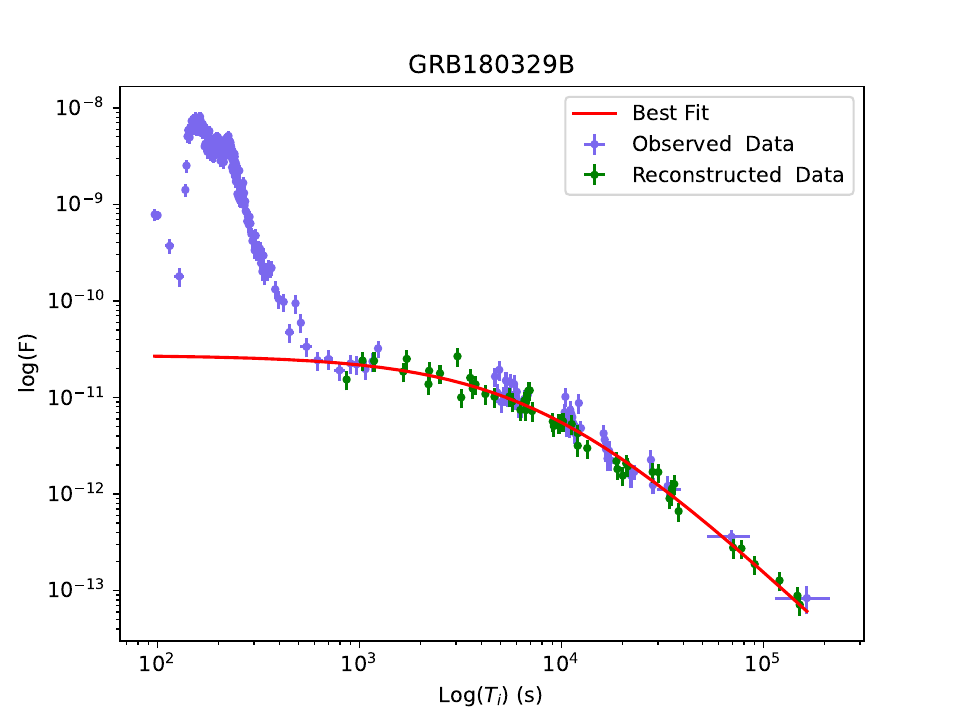}\par\smallskip
\includegraphics[width=.232\linewidth,page=1]{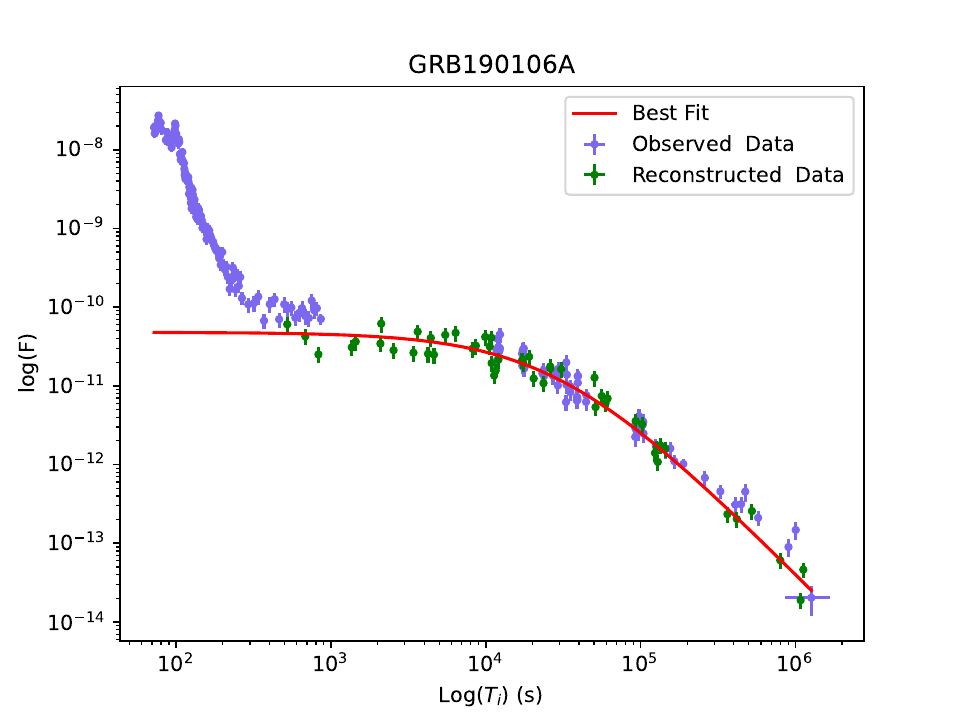}\hfill
\includegraphics[width=.232\linewidth,page=1]{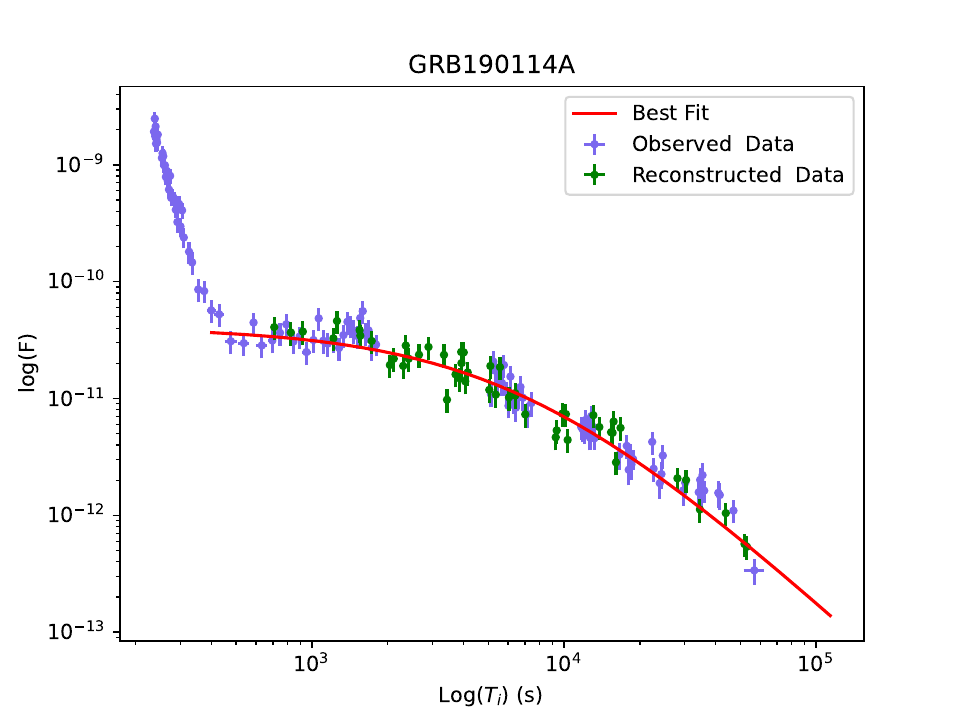}\hfill
\includegraphics[width=.232\linewidth,page=1]{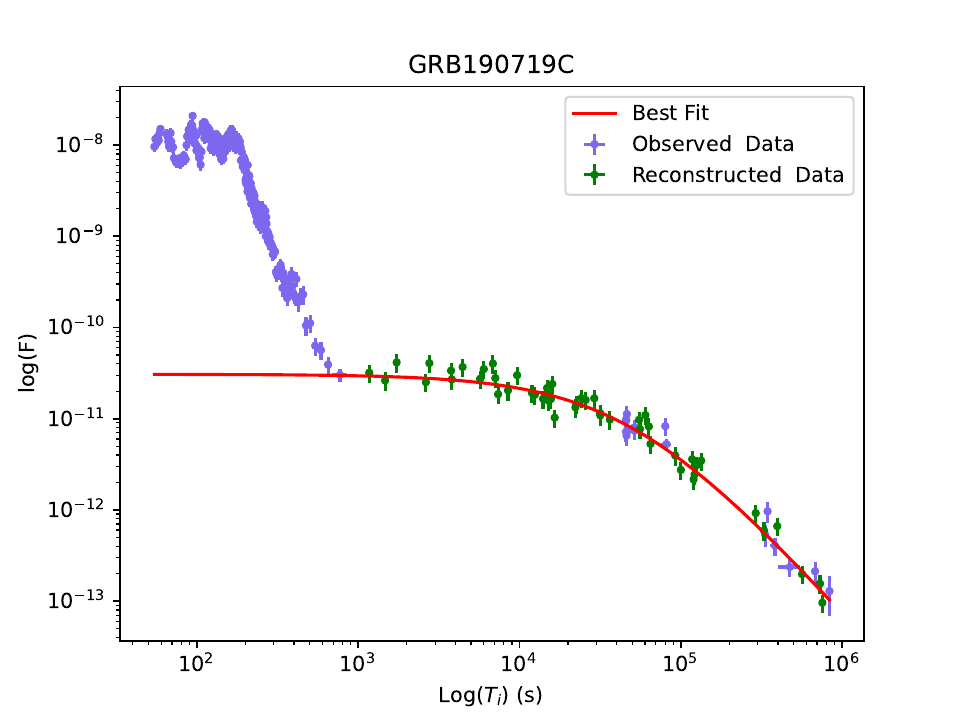}\hfill
\includegraphics[width=.232\linewidth,page=1]{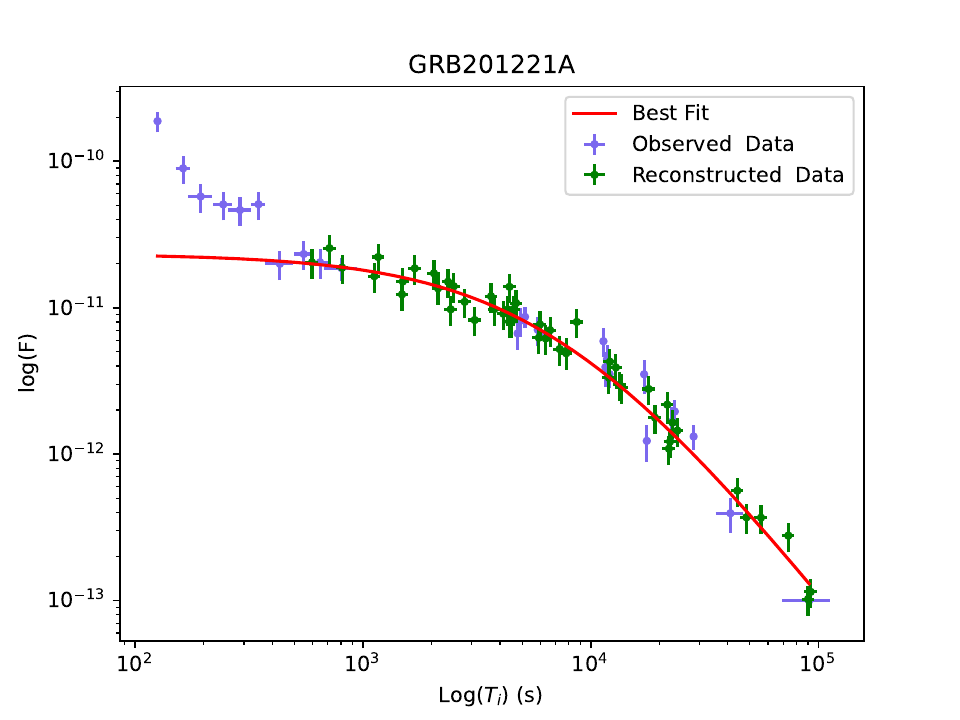}\par\smallskip
\includegraphics[width=.232\linewidth,page=1]{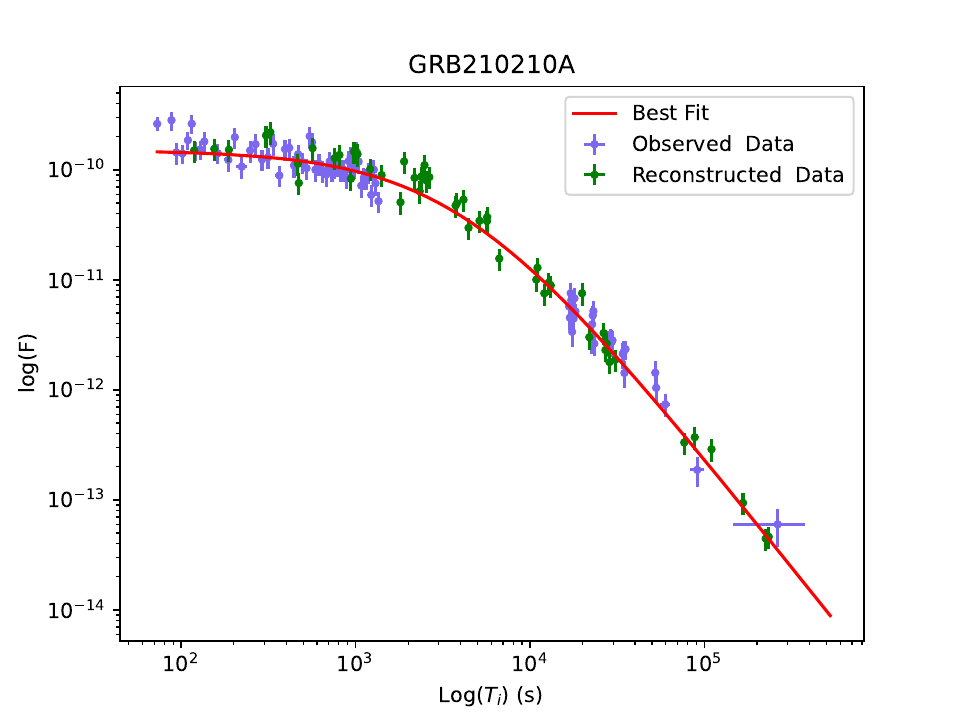}\hfill
\includegraphics[width=.232\linewidth,page=1]{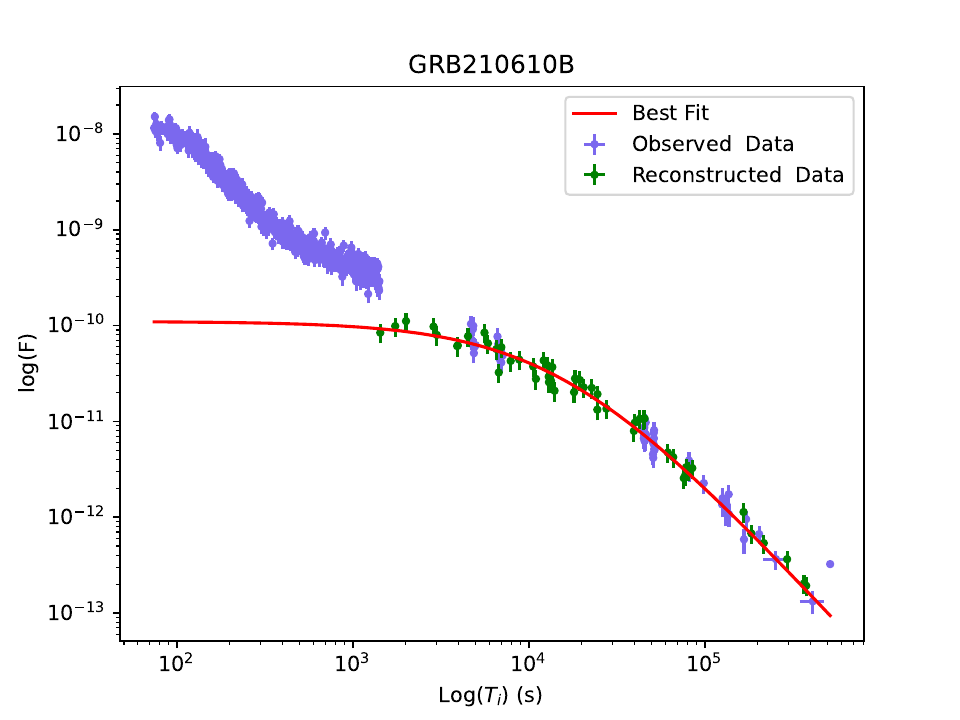}\hfill
\includegraphics[width=.232\linewidth,page=1]{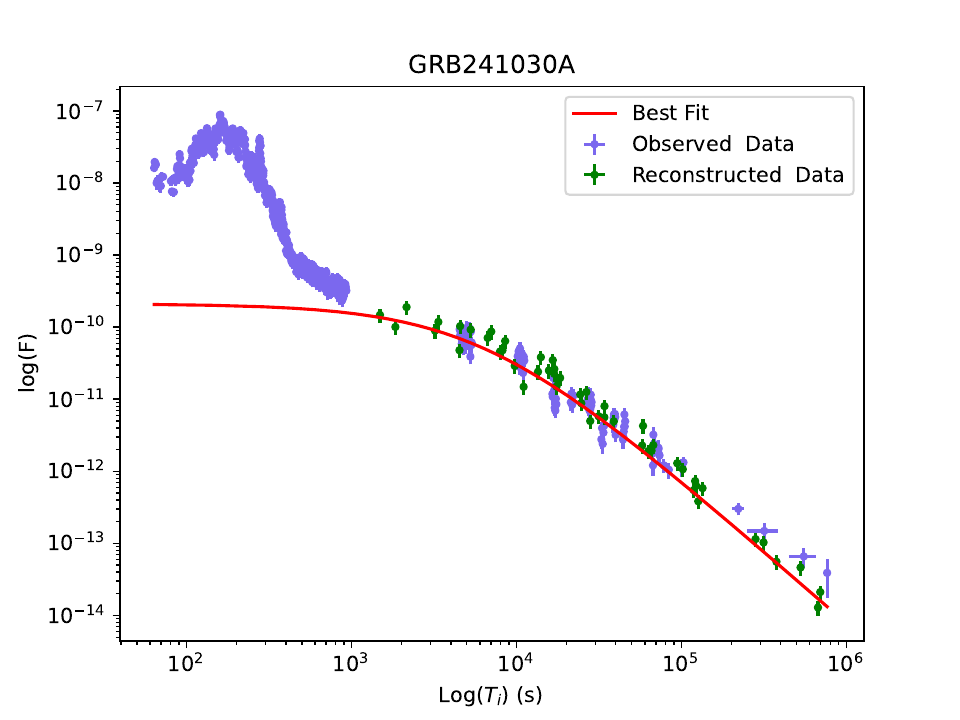}\par\smallskip{(\textbf{c})\par}
  \caption{X-ray afterglow light-curve reconstructions adapted from Zhou et al.~\cite{ref83}. {The three groups show the reconstructions in sequence.}
 (\textbf{a}) Panels 1--12. (\textbf{b}) Panels 13--24. (\textbf{c}) Panels 25--35.\label{fig:curves}}

\end{figure}
{Redshift inference addresses the scarcity of bursts with measured redshifts, complementing light-curve reconstruction in the construction of GRB samples. Narendra et al. (2025) reported that roughly 12\% of the Swift and Fermi GRBs in their discussion had measured spectroscopic redshifts~\cite{ref85}.} Dainotti et al. (2024) developed an ensemble supervised Machine Learning model that uses X-ray afterglow parameters from Swift satellite observations of long-duration bursts to predict redshifts~\cite{ref84}. {For bursts with known redshifts, the Pearson correlation and root-mean-square error were 0.719 and 0.91 before outlier removal, 0.762 and 0.83 after removal, and 0.932 and 0.46 after subsequent bias correction (their Figure~7)~\cite{ref84}.} {They subsequently inferred redshifts for 154 long GRBs with plateaus, providing a larger set of estimated redshifts for future population comparisons~\cite{ref84}.} {Narendra et al. (2025) further investigated supervised redshift estimation for long GRBs and developed a public web application for calculating redshift estimates from measured GRB parameters~\cite{ref85}.} {The predictions can help guide decisions about which bursts may be relevant to redshift follow-up and population studies, with their uncertainty considered in subsequent analysis.} {Bal et al. applied machine-learning-inferred redshifts to an investigation of the redshift evolution of long GRB properties in the context of cosmic star formation~\cite{refBal2025}.}\par
{Predicted redshifts can enlarge a sample for population studies. A forecast based on measured redshifts, such as the optical-plateau example in Section \ref{section 4.2}~\cite{ref49}, provides a useful reference for evaluating how prediction error affects the required sample size. For each burst, uncertainty in redshift enters both the distance and the transformation of observables to the source frame.}\par
{Validation should reflect the redshift range of the intended application. For example, one can withhold a high-redshift interval from the training set and compare the predictions with spectroscopic measurements in that interval. Reporting the residuals as functions of redshift, flux and follow-up coverage helps identify a change in performance close to the detection threshold. Predictions beyond the highest training redshift should be reported separately from interpolation within the observed range.}\par 
{A further issue is the propagation of correlated errors. The same training observations may contribute to reconstructed distances for several bursts. Resampling those observations and repeating the calibration allows such shared uncertainty to enter the final likelihood. When a redshift estimator uses a plateau flux or time that also enters the luminosity relation, the covariance between the estimated redshift and the fitted observables deserves particular~attention.}\par
{Beyond the applications of machine learning to empirical calibration and light-curve reconstruction, large language models (LLMs) have been investigated for extracting information from observational reports and coordinating multi-messenger observations.} Traditional data analysis workflows—from reading and cleaning raw observational data, to parameter extraction, and on to statistical analysis—can require substantial manual review. {LLM-driven tools offer the possibility of automating selected stages of data preparation, which can be useful when multiple instruments and follow-up facilities produce rapidly updated observational reports.} {Sharma et al. studied topic classification of GCN circulars and used language models to extract reported GRB redshifts without additional task-specific training~\cite{refSh}. Such extracted information can be checked against the original reports and observations.} {The GW-Eyes framework investigates the use of LLM-driven agents for the association of gravitational-wave events and candidate electromagnetic counterparts~\cite{ref86}. Applications to localizing and characterizing counterparts can support subsequent investigations of compact-object mergers and cosmology.} {For calibration studies the relevant outputs include measured redshifts, the time and energy intervals of observations, and the uncertainties associated with their reported values.} {These developments suggest that selected repetitive steps in GRB analysis, such as collecting reports, extracting parameters, and identifying candidate follow-up observations, could benefit from automation. The resulting datasets would still require physical consistency checks, verification of model assumptions, and statistical validation before they are used in cosmological likelihoods.}\par
{In addition to distance reconstruction and correlation calibration, unsupervised learning (such as Gaussian mixture models, GMM) offers a way to explore whether GRB samples contain distinct populations in multidimensional observable space. By clustering GRBs based on physical parameters, one can investigate whether the resulting groups display different luminosity-correlation properties. For cosmological calibration, both the group definition and the selection effects must be evaluated, since reducing a training-sample scatter does not by itself establish improved distance precision. Larger datasets from SVOM and future surveys could allow comparisons of the relations within physically comparable groups, with their performance evaluated on independent data.}\par
Machine Learning now supports light-curve reconstruction, redshift estimation, and correlation calibration. Its use in automated analysis pipelines is also being \mbox{explored~\cite{refSh,ref86}}. Further progress will require validated uncertainty estimates, independent tests, and checks on extrapolation to high redshift.\par

\section{Conclusions}\label{section 8}

GRB cosmology has undergone more than two decades of development. From the initial discovery by Amati et al. (2002) of the correlation between isotropic energy and spectral peak energy, to the present-day systematic use of GRBs as a complementary probe of the high-redshift universe, this field has undergone a profound transformation from empirical discovery to the establishment of a methodological framework. Looking back on this journey, the unique value of GRBs as cosmological probes, the continuous progress in model-independent methods, the advent of the multi-messenger era, and the opportunities presented by future observational facilities collectively form a well-structured and vibrant academic landscape.\par
{Calibrated GRBs extend the Hubble diagram to redshifts sparsely sampled by Type Ia supernovae~\cite{refn110}. Their afterglows also provide bright background continua for absorption spectroscopy of the host galaxy and the intervening medium. These observations complement galaxy surveys by providing measurements of neutral hydrogen along individual sightlines during the reionization era~\cite{ref12}.}\par
However, GRBs are not natural standard candles. Transforming their unique observational advantages into reliable cosmological constraints requires addressing a series of methodological challenges. {Three calibration strategies address the circularity problem.} {Simultaneous fitting infers correlation and cosmological parameters in a global fit~\cite{ref40,ref43}. The low-redshift SNe Ia route calibrates GRB correlations using empirical supernova distances, for example through interpolation~\cite{ref45}. Xie et al. used a GP reconstruction of Pantheon+ and included $H(z)$ in the subsequent cosmological fit~\cite{ref14}. OHD/CCH calibration instead uses the reconstructed expansion history and an adopted geometric distance conversion~\cite{ref139}.} Each of these methods has its own strengths and limitations. {Gaussian processes and artificial neural networks have been used to reconstruct calibration observables from SNe Ia and OHD~\cite{ref46,ref139,ref87,ref88}.} {At the same time, our understanding of the physical origins of GRBs continues to advance through the magnetar interpretation of the Dainotti relation and the investigation of synchrotron and photospheric emission models for the Amati relation~\cite{ref10}. The four-factor duration framework proposed by Zhang (2025), which considers the progenitor, central engine, emitter, and geometry, also provides insight into the physical origin of GRB durations~\cite{ref31}.}\par
\begin{figure}[htbp]
    \centering
    \includegraphics[width=0.90\linewidth,height=0.67\textheight,keepaspectratio]{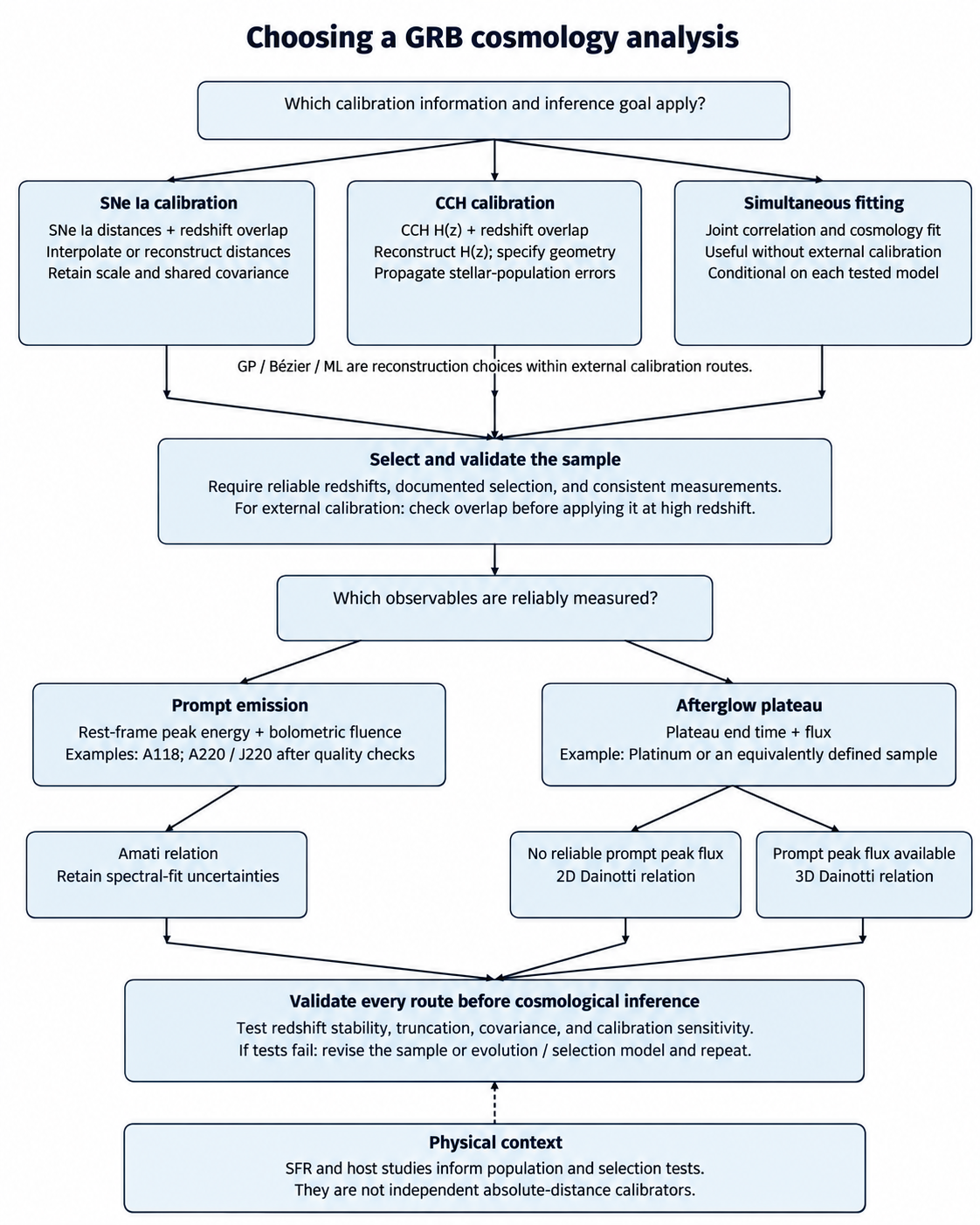}
    \caption{Decision workflow for choosing a calibration method, GRB sample, and luminosity or energy relation. The three inference routes are conditional alternatives, not a ranking of performance. Gaussian processes, Bézier reconstructions, and Machine Learning can be used within external-calibration routes. The final selection and redshift-evolution checks apply to all routes. SFR and host studies inform population tests but do not provide an absolute-distance calibration.}
    \label{fig:decision_workflow}
\end{figure}

Calibrated GRBs extend distance measurements to redshifts sparsely sampled by Type Ia supernovae. For the A118 and X-ray Platinum examples reviewed here, adding GRBs extends the redshift coverage of the joint analyses and yields similar matter-density constraints to those from the corresponding external-data-only fits~\cite{ref34,ref48}. The calibration workflow in Figure~\ref{fig:decision_workflow} connects the choice of observable relation and burst sample to the data and geometry used to infer distances. These choices define how selection corrections can be compared and how curvature constraints can be interpreted.\par
{Following SVOM's detection of GRB~250314A, VLT/X-shooter spectroscopy indicated $z\simeq7.3$~\cite{GCN39732}. JWST photometry subsequently provided evidence for an accompanying supernova~\cite{ref79}. Joint gravitational-wave and GRB observations offer a complementary route when the gravitational-wave signal supplies a luminosity distance and spectroscopy of the counterpart or host galaxy supplies a redshift.}\par
{Larger GRB samples with well-characterized selection and redshift completeness will help test how sample construction affects luminosity-correlation calibration. Together with improved light-curve reconstruction and follow-up spectroscopy, these samples can extend the empirical distance measurements available at high redshift.}\par
Below is the decision flowchart for method-sample-relationship.

\vspace{6pt} 

\paragraph*{Author contributions}{Conceptualization, {Wen-Tao Jiang} and {Yan-Kun Qu}; writing---original draft preparation, {Wen-Tao Jiang}; writing---review and editing, {Wen-Tao Jiang}, {Yan-Kun Qu}, {Shuang-Xi Yi}, Yu-Peng Yang and {Xiu-Juan Li}; supervision, {Yan-Kun Qu}; funding acquisition, {Yan-Kun Qu} and {Xiu-Juan Li}. All authors have read and agreed to the published version of the manuscript.}

\paragraph*{Funding}{This work was supported by the Shandong Provincial Natural Science Foundation (grant Nos. ZR2025QC25, ZR2026MS0056, ZR2023MA049, {ZR2025MS47, and ZR2025MS16}), the China Postdoctoral Science Foundation (grant No. 2025M783226), {the National Natural Science Foundation of China (grant No. 12673051)}, {the Natural Science Foundation of Jiangxi Province of China (grant No. 20242BAB26012)}, and the Key R\&D Program of Jining City, Shandong Province, China (grant No. 2025ZDZP033).}

\paragraph*{Data availability}{{No new data were created or analyzed in this study. Data sharing is not applicable to this article.}}

\paragraph*{Conflicts of interest}{The authors declare no conflicts of interest.} 

\clearpage\section*{Abbreviations}

The following abbreviations are used in this manuscript:
\\

\noindent 
\begin{tabular}{@{}ll}
\textbf{Abbreviation} & \textbf{Full name} \\

GRB & Gamma-Ray Burst\\
SNe Ia & Type Ia Supernovae\\
XRF & X-Ray Flash\\
Pop III & Population III (stars)\\
SFR & Star Formation Rate\\
IMF & Initial Mass Function\\
ISM & Interstellar Medium\\
IGM & Intergalactic Medium\\
$Ly\alpha$ & Lyman-alpha\\
CMB & Cosmic Microwave Background\\
GW & Gravitational Wave\\
$\Lambda CDM$ & Lambda Cold Dark Matter\\
wCDM & w Cold Dark Matter\\
XCDM & X Cold Dark Matter\\
$\phi CDM$ & phi Cold Dark Matter\\
CPL & Chevallier-Polarski-Linder\\
IDE & Interacting Dark Energy\\
JBP & Jassal-Bagla-Padmanabhan\\
BAO & Baryon Acoustic Oscillations\\
OHD & Observational Hubble Data\\
CCH & Cosmic Chronometers\\
FLRW & Friedmann-Lemaître-Robertson-Walker\\
MAD & Magnetically Arrested Disk\\
PAge & Pade Approximation for the age of the universe\\
SH0ES & Supernovae, $H_0$, for the Equation of State of Dark Energy\\
DESI & Dark Energy Spectroscopic Instrument\\
DR2 & Data Release 2\\
GP & Gaussian Process\\
ANN & Artificial Neural Network\\
ML & Machine Learning\\
LLM & Large Language Model\\
MCMC & Markov Chain Monte Carlo\\
AIC & Akaike Information Criterion\\
BIC & Bayesian Information Criterion\\
DIC & Deviance Information Criterion\\
$\Delta IC$ & Difference in Information Criterion\\
EP & Efron-Petrosian\\
KS & Kolmogorov-Smirnov\\
KNN & K-Nearest Neighbors\\
RF & Random Forest\\
MLP & Multilayer Perceptron\\
DGP & Deep Gaussian Process\\
TCN & Temporal Convolutional Network\\
CNN-BiLSTM & Convolutional Neural Network - Bidirectional Long Short-Term Memory\\

\end{tabular}\clearpage  
\noindent
\begin{tabular}{@{}ll}

BNN & ~~~~~~Bayesian Neural Network\\
QSS & ~~~~~~Quartic Smoothing Spline\\
TDGLs & ~~~~~~Time-Delay Galaxy Lenses\\
SVOM & ~~~~~~Space-based multi-band astronomical Variable Objects Monitor\\
THESEUS & ~~~~~~Transient High Energy Sky and Early Universe Surveyor\\
JWST & ~~~~~~James Webb Space Telescope\\
NIRSpec & ~~~~~~Near-Infrared Spectrograph\\
IFU & ~~~~~~Integral Field Unit\\
ECLAIRs & ~~~~~~ECLAIRs\\
GRM & ~~~~~~Gamma-Ray Monitor\\
MXT & ~~~~~~Micro-channel X-ray Telescope\\
VT & ~~~~~~Visible Telescope\\
BATSE & ~~~~~~Burst and Transient Source Experiment\\
BeppoSAX & ~~~~~~Satellite per Astronomia X\\
HETE-2 & ~~~~~~High Energy Transient Explorer 2\\
Swift & ~~~~~~Swift Gamma-Ray Burst Mission\\
Fermi & ~~~~~~Fermi Gamma-ray Space Telescope\\
GBM & ~~~~~~Gamma-ray Burst Monitor\\
LAT & ~~~~~~Large Area Telescope\\
BAT & ~~~~~~Burst Alert Telescope\\
WMAP & ~~~~~~Wilkinson Microwave Anisotropy Probe\\
SDSS & ~~~~~~Sloan Digital Sky Survey\\
CGRO & ~~~~~~Compton Gamma Ray Observatory\\
ESA & ~~~~~~European Space Agency\\
M7 & ~~~~~~ESA Cosmic Vision Medium-class mission 7\\
LIGO & ~~~~~~Laser Interferometer Gravitational-Wave Observatory\\
Virgo & ~~~~~~Virgo interferometer\\
KAGRA & ~~~~~~Kamioka Gravitational Wave Detector\\
LISA & ~~~~~~Laser Interferometer Space Antenna\\
ET & ~~~~~~Einstein Telescope\\
GECAM & ~~~~~~Gravitational wave high-energy Electromagnetic Counterpart All-sky Monitor\\
GCN & ~~~~~~General Coordinates Network

\end{tabular}

\end{document}